\documentclass[aps,prd,10pt,twocolumn,superscriptaddress,nofootinbib,longbibliography,floatfix]{revtex4-2}
\usepackage[utf8]{inputenc}
\usepackage{amsmath,amsfonts,amssymb,bm,mathtools,mathrsfs}
\renewcommand{\thesection}{\arabic{section}}
\renewcommand{\thesubsection}{\thesection.\arabic{subsection}}

\numberwithin{equation}{section}

\usepackage{amsthm}
\usepackage{graphicx}
\pdftrailerid{}
\usepackage{multirow,booktabs,array}
\usepackage{orcidlink}
\usepackage{bookmark}

\hypersetup{colorlinks=true,linkcolor=blue,citecolor=blue,urlcolor=blue,pdftitle={Finite-distance overlap reduction functions for astrometry and pulsar timing in an isotropic gravitational-wave background},pdfauthor={Kun Zhou and Jin Li}}

\newcommand{\dd}{\mathrm{d}}
\newcommand{\ii}{\mathrm{i}}

\newcommand{\uu}{\hat{u}}
\newcommand{\vv}{\hat{v}}
\newcommand{\nn}{\hat{n}}

\usepackage{enumitem}

\theoremstyle{plain}
\newtheorem{lemma}{Lemma}[section]
\newtheorem{proposition}[lemma]{Proposition}
\newtheorem{theorem}[lemma]{Theorem}
\theoremstyle{definition}

\makeatletter

\def\localtabletype{\def\@captype{table}}
\def\localfiguretype{\def\@captype{figure}}
\def\p@subsection{}
\def\p@subsubsection{}
\makeatother

\newcommand{\av}[1]{\left\langle #1\right\rangle}

\newcommand{\re}{\operatorname{Re}}
\newcommand{\im}{\operatorname{Im}}
\newcommand{\sgn}{\operatorname{sgn}}

\newcommand{\eg}{\gamma_{\rm E}}
\newcommand{\BL}{\Gamma^{BL}}
\newcommand{\LB}{\Gamma^{LB}}

\newcommand{\e}{\mathrm{e}}

\newtheorem{corollary}[lemma]{Corollary}

\newcommand{\wvec}{\boldsymbol{\mathcal W}}
\newcommand{\WZ}{\mathcal Z_0}
\newcommand{\WC}{\mathcal Z_c}
\newcommand{\LI}{\mathcal I_u}
\newcommand{\MI}{\mathcal I_v}
\newcommand{\AB}{\alpha\beta}
\newcommand{\Za}{\mathcal Z_1}
\newcommand{\Zb}{\mathcal Z_2}
\newcommand{\Ju}{\mathcal J_u}
\newcommand{\Jv}{\mathcal J_v}
\newcommand{\hE}{\mathcal E}
\begin{document}
\newcommand{\Wc}{\mathcal W}
\newcommand{\Rc}{\mathcal R}
\newcommand{\tf}{\hat t}
\newcommand{\yf}{\hat y}
\newcommand{\Yg}{\Gamma_{\mathrm{yy}}}
\newcommand{\Zt}{\Gamma_{\mathrm{zt}}}
\newcommand{\Tg}{\Gamma_{\mathrm{tt}}}
\newcommand{\Zg}{\Gamma_{\mathrm{zz}}}
\newcommand{\cE}{\mathcal E}
\newcommand{\cH}{\mathcal H}
\newcommand{\sg}{s}
\newcommand{\p}{\partial}
\title{Finite-distance overlap reduction functions for astrometry and pulsar timing in an isotropic gravitational-wave background}
\author{Kun Zhou~\orcidlink{0009-0001-1099-8623}}
\affiliation{College of Physics, Chongqing University, Chongqing 401331, China}
\affiliation{Department of Physics and Chongqing Key Laboratory for Strongly Coupled Physics, Chongqing University, Chongqing 401331, China}

\author{Jin Li~\orcidlink{0000-0001-8538-3714}}
\email[Corresponding author: ]{cqujinli1983@cqu.edu.cn}
\affiliation{College of Physics, Chongqing University, Chongqing 401331, China}
\affiliation{Department of Physics and Chongqing Key Laboratory for Strongly Coupled Physics, Chongqing University, Chongqing 401331, China}

\date{December 30, 2026}
\begin{abstract}
We derive the first unified real-space closed forms for astrometric and timing--astrometric overlap reduction functions at arbitrary angles and finite distances, retaining all star and pulsar terms. For an isotropic, parity-even background of luminal waves, the 24 timing, astrometric, and mixed kernels reduce by symmetry to 21 expressions with five elementary and five exponential-integral terms.
Let $a_i=2\pi f L_i/c$. As sources recede at fixed $r=a_v/a_u>0$ and angle $0<\gamma<\pi$, the mixed scalar interference kernel grows logarithmically for a longitudinal redshift but tends to $\sin\gamma/(12\sqrt2)$ for a longitudinal deflection. At equal distances, emission coherence and overlap of enhanced longitudinal responses span angles of order $a_u^{-1}$ and $a_u^{-1/2}$, respectively. At fixed transverse phase $2\sqrt{a_u a_v}\sin(\gamma/2)>0$, reversing a finite radial phase difference $a_v-a_u$ preserves separation in wavelengths but conjugates the limiting tensor and breathing kernels for timing and for mixed correlations divided by $\sin\gamma$.
At fixed $r$ the longitudinal mixed peak grows as $\sqrt{a_u}$ while its normalized height vanishes. After linearizing at nonzero separation, let $a_u\to\infty$ with $a_u(1-\cos\gamma)\to\tau_0<\infty$. The normalized longitudinal astrometric correlation approaches unity, yet only this sector retains a positive great-circle deflection difference kernel for $(r,\tau_0)\ne(1,0)$. For equal distances and $0<\gamma=o(a_u^{-1})$, the fixed-angle approximation underestimates the nonzero breathing contribution to the separation-change spectrum by a fraction approaching $3/8$. Piecewise evaluation meets an absolute tolerance of $10^{-10}$ in all 182 tests. After setup the median single-thread speedup over sky quadrature is 6.49.
\end{abstract}
\maketitle
\section{Introduction}\label{sec:intro}
The spectrum of a nanohertz stochastic gravitational-wave background (SGWB) probes the population and evolution of supermassive black hole binaries and may also carry signatures of the early Universe~\cite{NGpop,NGcos}. Spatial correlations probe gravitational-wave polarizations~\cite{Chamberlin,Mih}. Pulsar timing arrays (PTAs) measure these correlations through the pulse arrival times of millisecond pulsars. NANOGrav, the European PTA in combination with the Indian PTA, and the Chinese PTA have reported evidence for correlations consistent with the Hellings--Downs curve~\cite{HD,NG,EPTA,CPTA}.

Gravitational waves also deflect the apparent directions of distant sources. For periods much longer than the observing span, correlations in proper motions extend the search to lower frequencies~\cite{Book}. Very long baseline interferometry and \textit{Gaia} have constrained the background through quasar proper motions~\cite{Gwinn,Darling,Jaraba}. Where the bands overlap, quasar proper motions and binary pulsar orbital period derivatives have been combined in a search for continuous waves~\cite{Filipello}. For a stochastic background, the joint covariance also requires cross spectra between the observables~\cite{Qin19,Jimenez}. We define redshift as the time derivative of the timing residual and refer to redshift--redshift, deflection--deflection, and redshift--deflection correlations as timing, astrometric, and mixed correlations, respectively. The geometric responses mapping polarization spectra to these correlations are the overlap reduction functions (ORFs).

At a given frequency and angular separation, the ORFs can depend on both source distances. In a search for nontensorial backgrounds with the NANOGrav 15 yr data set, Chen \textit{et al.}~\cite{Chen} included the two pulsar distances in the numerical evaluation of vector and scalar-longitudinal timing ORFs for each pair. A small angle on the sky can conceal a large spatial separation. Two sources at 1 and $4\,\mathrm{kpc}$, separated by $1^\circ$, lie about 309 gravitational wavelengths apart at $1\,\mathrm{nHz}$. The phase difference between their emission terms then varies rapidly with wave direction. Does averaging over the sky suppress these terms in all three correlations?

Timing provides a starting point. Redshift depends on the difference between metric perturbations at reception and emission. The latter contribution is the pulsar term. For an isotropic, nonchiral tensor background, the usual normalized correlation approaches the Hellings--Downs curve when the two distances from Earth and the distance between the pulsars all greatly exceed a wavelength~\cite{HD}. Even distant pulsars can retain coherent pulsar terms if they are close to each other~\cite{MS}.

Bo\^{i}tier \textit{et al.}~\cite{BoitierT,BoitierVS} retained pulsar terms in series solutions for timing ORFs. Line-of-sight and angular power spectrum methods also accommodate finite distances~\cite{Chu,Bernardo}. Hu \textit{et al.}~\cite{Hu} derived finite-distance closed forms for four polarization sectors, allowing direct comparison of their distance dependence. For aligned pulsars at equal distances, increasing the common distance at fixed frequency leaves tensor and breathing timing correlations bounded, while vector and longitudinal correlations grow logarithmically and linearly, respectively. Zhou and Li studied anisotropic timing responses~\cite{ZL}, coherence of close pairs for all four tensor Stokes parameters~\cite{ZLS}, and scalar interference for massive waves~\cite{MassPaper}.

Deflection and redshift share the same propagation phase, but the tangential projection changes the weight of each wave direction. Book and Flanagan~\cite{Book} derived the finite-distance astrometric response and obtained tensor correlations in the distant-source limit. Mihaylov \textit{et al.}~\cite{Mih} and O'Beirne and Cornish~\cite{OC} showed that neglecting star terms can affect longitudinal responses or angular derivatives at small separations. Perna \textit{et al.}~\cite{Perna} obtained angular power spectra depending on both distances in general relativity. Dimitrov and Mihaylov~\cite{Dim} studied anisotropic astrometric correlations for six polarizations, deriving closed forms where the distant-source approximation applies. For the longitudinal mode they retained the star terms, evaluated real correlations numerically at unequal distances, and derived complex two-distance expressions for the $m=0$ components at exact alignment, including the isotropic monopole.

Mixed correlations combine two different directional weights. Previous calculations used total angular momentum or spin-weighted spherical harmonics~\cite{Qin19,Golat,Inomata,Mentasti}. Fink \textit{et al.}~\cite{Fink} obtained the angular dependence of the mixed tensor correlation for a distant pulsar and a nearby astrometric source. Perna \textit{et al.}~\cite{Perna} used the long-arm approximation on the timing side of the angular cross spectrum, while Boddy \textit{et al.}~\cite{Boddy} neglected finite-distance corrections at both ends in constructing an optimal statistic. In the longitudinal sector, dropping emission terms can even render a sky integral divergent~\cite{Mih,Golat}.

The two responses may also project onto different polarizations. A scalar degree of freedom can excite both breathing ($B$) and longitudinal ($L$) polarizations~\cite{Gong,Qin21}. Gong \textit{et al.}~\cite{Gong} studied the resulting redshift and deflection correlations numerically. Isotropy allows a complex cross spectrum between these projections~\cite{Omiya}. With redshift measured first and deflection second, $BL$ places the longitudinal projection on the astrometric side and $LB$ on the timing side. The spectral weights are complex conjugates. Whether one geometric kernel can replace the other depends on the two responses.

Two obstacles complicate a direct assessment of the emission terms. First, the phases oscillate rapidly at large distances and some responses concentrate in small sky regions. Quadrature for each pair and frequency can be expensive. Even for a finite deflection, integrating the endpoint terms separately can expose nonintegrable second-order poles. Second, relative astrometry measures differences of the deflections along a great circle~\cite{Vaglio}. When auto and cross spectra nearly cancel, small corrections to individual kernels can determine the leading variation in angular separation.

Motivated by the finite-distance timing solutions, we seek real-space closed forms for all three correlations of an isotropic, parity-even background of luminal gravitational waves, retaining the emission terms at arbitrary finite positive distances and all angles. We use the solutions to study how polarization order and source distances affect coherence, test approximations for individual kernels and observable spectra, and compare evaluation times at a common accuracy.

Section~\ref{sec:response} defines the ORFs from the responses and cross spectra and establishes exchange and collinearity constraints. Section~\ref{sec:finite} derives the closed forms. Section~\ref{sec:physical} compares the angular profiles at equal and unequal distances. Section~\ref{sec:layer} examines coherence near collinear directions, deflection differences, and frequency dependence. Section~\ref{sec:test} compares computational costs and tests the approximations. Section~\ref{sec:end} discusses the results and their observational implications.
\section{Stochastic background, observables, and overlap reduction functions}\label{sec:response}
A common stochastic background correlates redshifts and angular deflections along two light paths. To separate the polarization spectra from the geometry in the observed cross spectra, we first identify the polarization pairs allowed by the symmetries of the background. We then derive the response to each plane wave along a finite light path.

\subsection{Random field and polarization spectra}\label{sec:wave}
We model the background as a stationary, homogeneous, statistically isotropic, parity-even superposition of plane gravitational waves. Waves from distinct directions are incoherent. In synchronous coordinates $(t,\bm x)$, the linearized line element and the Fourier expansion of the metric perturbation are
\begin{align}
 \dd s^2&=-c^2\dd t^2+(\delta_{ij}+h_{ij})\dd x^i\dd x^j,\nonumber\\
 h_{ij}(\bm x,t)&=\int_{\mathbb R}\dd f\int\dd\Omega_{\nn}\,
 \e^{\ii\omega(t-\nn\cdot\bm x/c)}
 \sum_p \tilde h_p(f,\nn)e^p_{ij}(\nn).
 \label{eq:wave}
\end{align}
Here $c$ is the speed of light, $\delta_{ij}$ is the Euclidean metric, and repeated spatial indices $i,j=1,2,3$ are summed. We write $\omega=2\pi f$ for frequency $f$ and take $\ii^2=-1$. The unit vector $\nn$ points along the direction of gravitational-wave propagation, with solid angle element $\dd\Omega_{\nn}$. All polarizations propagate at $c$, so for $f>0$ the wave number $k$ satisfies $\mu\equiv ck/\omega=1$.

Following the propagation convention of Ref.~\cite{MassPaper}, we use the right-handed spherical basis $(\nn,\hat\theta,\hat\phi)$, with any consistently oriented orthonormal transverse basis at the poles.
The polarization index $p$ runs over $+,\times$ (tensor), $X,Y$ (vector), $B$ (breathing), and $L$ (longitudinal). We denote the complex amplitudes by $\tilde h_p$ and adopt the real polarization tensors of Eq.~(2) of Ref.~\cite{ZL},
\begin{equation}
\begin{aligned}
 e^+_{ij}&=\hat\theta_i\hat\theta_j-\hat\phi_i\hat\phi_j,&
 e^\times_{ij}&=\hat\theta_i\hat\phi_j+\hat\phi_i\hat\theta_j,\\
 e^X_{ij}&=\hat\theta_i\nn_j+\nn_i\hat\theta_j,&
 e^Y_{ij}&=\hat\phi_i\nn_j+\nn_i\hat\phi_j,\\
 e^B_{ij}&=\hat\theta_i\hat\theta_j+\hat\phi_i\hat\phi_j,&
 e^L_{ij}&=\sqrt2\,\nn_i\nn_j .
\end{aligned}\label{eq:tensor}
\end{equation}
These satisfy $e^p_{ij}e^{p'ij}=2\delta_{pp'}$. Reference~\cite{ZL} sets $\hat k=-\nn$ below its Eq.~(1). Comparing the same wave across conventions requires consistent transformations of the polarization basis, endpoint phases, and order of complex conjugation. Individual theories may constrain the allowed polarizations and their relative amplitudes~\cite{Qin21,Zhu}.

Reality implies $\tilde h_p(-f,\nn)=\tilde h_p(f,\nn)^*$, where the asterisk denotes complex conjugation. For $f,f'>0$, the ensemble average defines the one-sided strain spectral matrix $\bm\Sigma=(\Sigma_{pp'})$ via
\begin{align}
 &\av{\tilde h_p(f,\nn)\tilde h_{p'}(f',\nn')^*}_{\rm ens}\nonumber\\
 &\qquad=\frac{\Sigma_{pp'}(f)}{8\pi}\,
 \delta(f-f')\delta^2(\nn,\nn').
 \label{eq:random}
\end{align}
The two Dirac delta functions are normalized with respect to $\dd f'$ and $\dd\Omega_{\nn'}$, respectively. The factor $1/(8\pi)$ combines the isotropic weight $1/(4\pi)$ with the factor $1/2$ converting a one-sided spectrum to a two-sided one.

Under rotations about $\nn$, the tensor, vector, and scalar sectors have absolute spin weights $2,1,0$, respectively. Averaging over the rotation angle eliminates cross spectra between sectors. Reflection $\hat\phi\mapsto-\hat\phi$ eliminates the off-diagonal entries of the tensor and vector blocks, and rotational invariance equates the diagonal entries within each block. Both scalar projections are invariant, allowing a complex cross spectrum.
\begin{figure}[t]
\centering\includegraphics[width=.98\columnwidth]{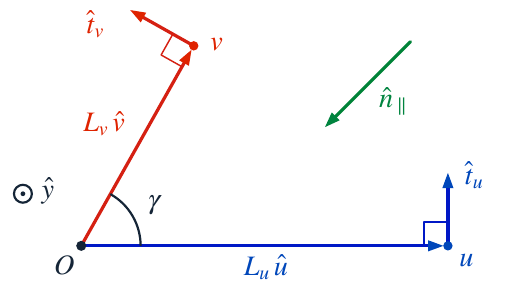}
\caption{Lines of sight and tangent bases. The blue and red arrows point from the observer $O$ to sources $u$ and $v$, respectively. The normal $\yf$ points out of the page. Both $\tf_u$ and $\tf_v$ follow the shorter great-circle arc from $\uu$ to $\vv$. The green arrow shows the in-plane projection $\nn_\parallel=\nn-(\nn\cdot\yf)\yf$ of the wave propagation direction.}\label{fig:geom}
\end{figure}

\subsection{Redshift and astrometric responses at finite distances}
We assume minimal coupling to the metric, so light follows null geodesics in geometric optics. The sources and the observer $O$ follow geodesics at fixed synchronous spatial coordinates. In Fig.~\ref{fig:geom}, $\uu$ and $\vv$ point from the origin $O$ toward the sources at unperturbed distances $L_u,L_v$ and angular separation $\gamma\in[0,\pi]$. We define the dimensionless path lengths and angular variables
\begin{equation}
\begin{aligned}
 a_u&=\omega L_u/c,& a_v&=\omega L_v/c,\\
 x&=\nn\cdot\uu,& y&=\nn\cdot\vv,\\
 U&=1+x,& W&=1+y,\\
 q&=\uu\cdot\vv=\cos\gamma,& s&=\sin\gamma,\\
 d&=2\sigma=1-q,& S&=s^2 .
\end{aligned}\label{eq:pair}
\end{equation}
For any vectors $\bm r,\bm r'$, write $e^p(\bm r,\bm r')=e^p_{ij}r^ir'^{j}$, and let $u^i,v^i$ denote the components of $\uu,\vv$. For a unit tangent vector $\bm l\perp\uu$, define
\begin{align}
 H_u&=e^p(\uu,\uu),\nonumber\\
 E_{\bm l}&=e^p(\bm l,\uu),\qquad \zeta_{\bm l}=\nn\cdot\bm l.
 \label{eq:proj}
\end{align}
We suppress $p$ in the single-wave responses and denote the distance ratio by $r=a_v/a_u=L_v/L_u$.

At fixed reception time $t_0$, trace the first ray backward from $O$ with a dimensionless affine parameter $\rho$ running from $0$ at reception to $1$ at emission. The unperturbed photon travels along $-\uu$ on the path
\[
 (ct,\bm x)=(ct_0-\rho L_u,\rho L_u\uu).
\]
Let $h_{uu}(\rho)$ be $u^iu^jh_{ij}$ evaluated on this path. Coordinate time $t$ measures proper time for both the emitter and the observer. With a gravitational-wave delay $\delta T$, the emission time is $t_{\rm e}=t_0-L_u/c-\delta T(t_0)$. If the emitted and received frequencies are $\nu_{\rm em}$ and $\nu_{\rm rec}$, successive wave crests satisfy $\nu_{\rm em}\dd t_{\rm e}=\nu_{\rm rec}\dd t_0$. Together with Eq.~\eqref{eq:null-detail} of Appendix~\ref{app:opt}, this gives
\begin{equation}
\begin{aligned}
 \delta T&=\frac{L_u}{2c}\int_0^1h_{uu}(\rho)\,\dd\rho,\\
 z_u&\equiv1-\frac{\nu_{\rm rec}}{\nu_{\rm em}}=1-\frac{\dd t_{\rm e}}{\dd t_0}=\frac{\dd\,\delta T}{\dd t_0}.
\end{aligned}\label{eq:delay}
\end{equation}
Positive $z_u$ denotes a redshift. Along the unperturbed path the phase in Eq.~\eqref{eq:wave} is $\omega t_0-a_uU\rho$. Factoring out $\mathcal B_p=\tilde h_p(f,\nn)\e^{\ii\omega t_0}$, we define
\begin{equation}
\begin{aligned}
 \mathscr F_{a_u}(U)&=\int_0^1\e^{-\ii a_uU\rho}\,\dd\rho
 =\frac{1-\e^{-\ii a_uU}}{\ii a_uU},\\
 K_{a_u}(U)&=\ii a_u\int_0^1(1-\rho)\e^{-\ii a_uU\rho}\,\dd\rho .
\end{aligned}\label{eq:path}
\end{equation}
At $a_uU=0$ the integrals give the continuous extensions. We abbreviate these functions as $\mathscr F_{a_u},K_{a_u}$.

In the observer's local nonrotating orthonormal frame the apparent source direction is opposite to the photon propagation direction~\cite{Book,Mih}. Let $\delta\uu$ be its first-order perturbation. For a single plane wave, write $z_u=\mathcal B_p Z_{a_u}$ and $\bm l\cdot\delta\uu=\mathcal B_p A_{\bm l,a_u}$. Then
\begin{align}
 Z_{a_u}&=\tfrac12\ii a_u\mathscr F_{a_u} H_u,\nonumber\\
 A_{\bm l,a_u}&=(\mathscr F_{a_u}-\tfrac12)E_{\bm l}
       +\tfrac12\zeta_{\bm l}H_u K_{a_u} .
 \label{eq:one}
\end{align}
The redshift follows by differentiating $\delta T=L_u\mathcal B_p H_u\mathscr F_{a_u}/(2c)$ with respect to $t_0$. The astrometric response follows from Eqs.~\eqref{eq:slope-detail} and~\eqref{eq:proj-detail} of Appendix~\ref{app:opt} and the identity $UK_{a_u}=1-\mathscr F_{a_u}$ obtained by integration by parts.
To isolate the emission phase, first take $U>0$. Then
\[
 Z_{a_u}=\frac{1-\e^{-\ii a_uU}}{2U}H_u,\qquad
 K_{a_u}=\frac{1-\mathscr F_{a_u}}{U}.
\]
The two terms in the redshift numerator arise at reception and emission, respectively. As $a_u\to0$, $\mathscr F_{a_u}\to1$ and $|K_{a_u}|\le a_u/2$. Thus $Z_{a_u}\to0$, while the deflection reduces to the local frame contribution $E_{\bm l}/2$.

When the wave and the incoming photon propagate together, $\nn=-\uu$ and $U=\zeta_{\bm l}=0$. Equation~\eqref{eq:path} gives
\[
 \begin{aligned}
 \mathscr F_{a_u}(0)&=1,& K_{a_u}(0)&=\ii a_u/2,\\
 Z_{a_u}&=\ii a_u H_u/2,& A_{\bm l,a_u}&=E_{\bm l}/2 .
 \end{aligned}
\]
At fixed $U>0$, $|\mathscr F_{a_u}|\le 2/(a_uU)$, whereas the emission phase factor in the redshift retains unit modulus. Since $\mathscr F_{a_u}(0)=1$, even in the astrometric response the decay of $\mathscr F_{a_u}$ with path length is nonuniform across the sky.

The second response follows by replacing $(\uu,L_u,a_u,U)$ with $(\vv,L_v,a_v,W)$ and choosing a tangent vector at $\vv$.

\subsection{From cross spectra to three classes of overlap reduction functions}
The two deflections lie in different tangent planes. For $0<\gamma<\pi$, parallel transport along the shorter great-circle arc from $\uu$ to $\vv$ relates the bases
\begin{equation}
 \yf=\frac{\uu\times\vv}s,\qquad
 \tf_u=\yf\times\uu,\qquad \tf_v=\yf\times\vv .
 \label{eq:frame}
\end{equation}
Since $\tf_u=(\vv-q\uu)/s$ and $\tf_v=(q\vv-\uu)/s$,
\[
 \tf_u\cdot\vv=s,\qquad \uu\cdot\tf_v=-s .
\]
Hence displacements along the great circle at the two endpoints enter the change in angular separation with opposite signs. Denote the projections of $\nn$ onto $\tf_u,\tf_v,\yf$ by $\zeta_{\mathrm t,u},\zeta_{\mathrm t,v},\zeta_{\mathrm y}$, respectively. The spherical directional derivatives along $\bm l$ and $\bm l'$ at the two endpoints are $D_u=\bm l\cdot\nabla_{\uu}$ and $D_v=\bm l'\cdot\nabla_{\vv}$. For example, $D_uH_u=2E_{\bm l}$.

Label the observables by $o,o'\in\{\mathrm z,\mathrm t,\mathrm y\}$. The first line of sight yields the time series
\[
 d_{\mathrm z,u}=z_u,\quad d_{\mathrm t,u}=\tf_u\cdot\delta\uu,\quad
 d_{\mathrm y,u}=\yf\cdot\delta\uu .
\]
The subscripts $\mathrm z,\mathrm t,\mathrm y$ denote redshift, in-plane deflection, and out-of-plane deflection, respectively.

The corresponding responses to a single wave are $(Z_{a_u},A_{\tf_u,a_u},A_{\yf,a_u})$. Write $R^p_{o,u}=\mathsf R^{ij}_{o,u}e^p_{ij}$. Replacing $H_u$ and $E_{\bm l}$ in Eq.~\eqref{eq:one} by $u^iu^j$ and $(l^iu^j+u^il^j)/2$, respectively, gives the polarization-independent response tensor $\mathsf R^{ij}_{o,u}$. The same construction applies to the second path.

Let $\tilde d_{o,u}$ denote the Fourier amplitude of $d_{o,u}$. Conjugating the second amplitude, we define the two-sided cross spectrum $\mathcal C_{oo',uv}$ by
\begin{align}
 \tilde d_{o,u}(f)&=\int\dd\Omega_{\nn}\sum_p R^p_{o,u}\tilde h_p(f,\nn),\nonumber\\
 \av{\tilde d_{o,u}(f)\tilde d_{o',v}(f')^*}_{\rm ens}
 &=\delta(f-f')\mathcal C_{oo',uv}(f).
 \label{eq:data}
\end{align}
Substituting Eq.~\eqref{eq:random} into Eq.~\eqref{eq:data} and writing $\av{g}=\int g\,\dd\Omega_{\nn}/(4\pi)$ for the normalized sky average, we obtain for positive frequencies
\begin{equation}
 \mathcal C_{oo',uv}=\tfrac12\sum_{p,p'}\Sigma_{pp'}
             \av{R^p_{o,u}(R^{p'}_{o',v})^*}.
 \label{eq:avg}
\end{equation}
The blocks in Sec.~\ref{sec:wave} group the ordered polarization pairs into $\mathcal K=\{T,V,B,L,BL,LB\}$. Here $T$ comprises $(+,+),(\times,\times)$ and $V$ comprises $(X,X),(Y,Y)$. The remaining groups consist of $(B,B),(L,L),(B,L),(L,B)$, respectively. Thus $BL$ and $LB$ distinguish the two orders of the scalar cross terms. With $w_T=1/4$ and all other $w_A=1/2$~\cite{MassPaper}, factoring out the common spectral element of each group in Eq.~\eqref{eq:avg} gives
\begin{align}
 \mathcal C_{oo',uv}&=\sum_{A\in\mathcal K}S_h^A\,\Gamma^A_{oo'},\qquad
 S_h^A=\frac{\Sigma_{pp'}}{4w_A}\quad ((p,p')\in A).
 \label{eq:psd}
\end{align}
The finite-distance ORF $\Gamma^A_{oo'}$ encodes the geometry and propagation along both paths. Defining $\mathsf C^A_{ijkl}=2w_A\sum_{(p,p')\in A} e^p_{ij}e^{p'\,*}_{kl}$, we can express the ORF as either a response product or a tensor contraction,
\begin{align}
 \Gamma^A_{oo'}(a_u,a_v;q)
 &=2w_A\sum_{(p,p')\in A}\av{R^p_{o,u}(R^{p'}_{o',v})^*}\nonumber\\
 &=\av{\mathsf R^{ij}_{o,u}\mathsf C^A_{ijkl}(\mathsf R^{kl}_{o',v})^*}.
 \label{eq:orf}
\end{align}
Thus $T$ averages over the two linear polarizations and $V$ sums over them. To compare the timing kernels with Eq.~(11) of Hu et al.~\cite{Hu}, divide our $\Zg^V$ by $2$. The other three diagonal kernels agree in normalization.

The four scalar weights are half the corresponding entries of $\bm\Sigma$. Write $S_h^{BB}=S_h^B$, $S_h^{LL}=S_h^L$, and $C_{BL}=S_h^{BL}=C_R+\ii C_I$ with $C_R,C_I$ real. Hermiticity of $\bm\Sigma$ and nonnegative power in every polarization combination imply $S_h^{LB}=C_{BL}^*$ and
\begin{align}
 \boldsymbol S_h&=
 \begin{pmatrix}S_h^{BB}&C_{BL}\\C_{BL}^*&S_h^{LL}\end{pmatrix}\succeq0,
 & |C_{BL}|^2&\le S_h^{BB}S_h^{LL}.
 \label{eq:scalar-detail}
\end{align}
The ordered cross terms therefore contribute
\begin{align}
 \mathcal C^{\rm coh}_{oo',uv}
 &= C_{BL}\Gamma^{BL}_{oo'}+C_{BL}^*\Gamma^{LB}_{oo'}\nonumber\\
 &= C_R\Gamma_{R,oo'}+C_I\Gamma_{I,oo'},\nonumber\\
 \Gamma_R&=\Gamma^{BL}+\Gamma^{LB},\qquad
 \Gamma_I=\ii(\Gamma^{BL}-\Gamma^{LB}).
 \label{eq:complex}
\end{align}
Reality requires $C_{BL}(-f)=C_{BL}(f)^*$, so $C_R$ is even and $C_I$ is odd in frequency.

For $f>0$, $P=2\mathcal C$ is the one-sided cross spectrum. Transfer functions on the two paths multiply the continuous cross spectrum by $G_uG_v^*$. Passing from redshift to a timing residual with $\dot{\mathfrak r}=z$, or from deflection to instantaneous proper motion, gives
\begin{equation}
 G_{\mathfrak r}=1/(\ii\omega),\quad G_{\dot{\mathrm t}}=\ii\omega,\quad
 \re P_{\mathfrak r\mathrm t,uv}=\im P_{\mathrm{zt},uv}/\omega .
 \label{eq:trans}
\end{equation}
Reversing the redshift convention leaves the $\mathrm{zz}$ kernel unchanged and reverses the signs of $\mathrm{zt},\mathrm{tz}$. Equation~\eqref{eq:trans} applies before sampling and fitting.

\subsection{Endpoint exchange, collinear limits, and independent kernels}
The spectral weights of $BL$ and $LB$ are complex conjugates. By Eq.~\eqref{eq:orf}, conjugating the corresponding geometric kernels also requires exchanging the paths and tracking the observables and the orientation of the tangent bases.

\begin{proposition}\label{prop:sym}
Let $\bar A$ reverse each polarization pair in $A$, interchanging $BL,LB$ and leaving the other groups invariant. For $|q|<1$, write $\bm\Gamma^A_{uv}=(\Gamma^A_{oo'})_{o,o'}$ with rows and columns ordered as $(\mathrm z,\mathrm t,\mathrm y)$. Unless indicated, all kernels have arguments $(a_u,a_v;q)$. Then
\begin{equation}
\begin{aligned}
 \bm\Gamma^A_{uv}
 &=\begin{pmatrix}
  \Gamma^A_{\mathrm{zz}}&\Gamma^A_{\mathrm{zt}}&0\\
  -[\Gamma^{\bar A}_{\mathrm{zt}}(a_v,a_u;q)]^*&\Gamma^A_{\mathrm{tt}}&0\\
  0&0&\Gamma^A_{\mathrm{yy}}
 \end{pmatrix},\\
 \Gamma^A_{oo}(a_u,a_v;q)&=[\Gamma^{\bar A}_{oo}(a_v,a_u;q)]^* .
\end{aligned}\label{eq:swap}
\end{equation}
For $q=\pm1$, choose any unit normal $\yf\perp\uu$ and retain $\tf_u=\yf\times\uu$, $\tf_v=\yf\times\vv$. Then
\begin{equation}
 \Zt^A=0,\qquad \Tg^A=q\Yg^A .\label{eq:col}
\end{equation}
\end{proposition}

\begin{proof}
Reflection in the plane of the two sight lines reverses the sign of kernels with a single $\mathrm y$ index, so they vanish. Endpoint exchange maps $(\yf,\tf_u,\tf_v)$ to $(-\yf,-\tf_v,-\tf_u)$. Hence $\bm\Gamma^A_{uv}=\mathsf D(\bm\Gamma^{\bar A}_{vu})^\dagger\mathsf D$, where $\mathsf D=\operatorname{diag}(1,-1,-1)$ and $\dagger$ denotes the Hermitian adjoint. For collinear sight lines, use a common tangent basis. Axial rotations force the mixed terms to vanish and, together with reflection, make the tangential block proportional to the identity. Restoring $\tf_v=q\tf_u$ gives Eq.~\eqref{eq:col}. On exchange we reverse the normal.
\end{proof}

Reflection and endpoint exchange reduce the observables to four columns, $\mathrm{zz},\mathrm{zt},\mathrm{tt},\mathrm{yy}$. For each of the three like-component columns we recover $LB$ from $BL$ by exchanging path lengths and conjugating, leaving five expressions. Exchange maps $\mathrm{zt}$ to $\mathrm{tz}$, so all six $\mathrm{zt}$ kernels are needed when the first endpoint always measures redshift. In total, $3\times5+6=21$ representatives determine the 24 kernels. This count uses exchange symmetry alone. Identifiability of the spectral parameters also depends on the observing configuration.

The common propagation phases allow us to assemble all representatives into a single matrix formula.
\section{Exact finite-distance solutions for all three classes of observables}\label{sec:finite}
At fixed frequency and geometry, changing the polarization or observable changes only the directional weight in the sky integral. We first give a common closed form for the six spectral groups and four observable columns, then derive the functions and algebraic coefficients that enter it. We take $a_u,a_v>0$ throughout, with no distant-source or small-angle approximation.

\subsection{A common representation for the six groups and four observables}
Set $\alpha=\ii a_u,\ \beta=-\ii a_v$, with the minus sign in $\beta$ accounting for complex conjugation at the second endpoint. Arrange $\Gamma_j^A$ in a matrix with rows $A=T,V,B,L,BL,LB$ and columns $j=\mathrm{zz},\mathrm{zt},\mathrm{tt},\mathrm{yy}$. For $-1<q<1$, factor $s$ out of the mixed column by setting
\[
 \eta_{\mathrm{zt}}=s,\quad\eta_{\mathrm{zz}}=\eta_{\mathrm{tt}}=\eta_{\mathrm{yy}}=1,\qquad
 \widehat\Gamma_{\mathrm{zt}}^A=\Zt^A/s .
\]

Introduce the identity tensor $e^J=e^B+e^L/\sqrt2=\bm1$ and use Eq.~\eqref{eq:orf} to define six auxiliary contractions $\Gamma^I_j$, with $I=B,BJ,JB,JJ,\mathrm W,\mathrm F$ and $2w_I=1$ for all six. The first four pair $(B,B),(B,J),(J,B),(J,J)$, respectively. For $\mathrm W$, take the same tensor $\bm e\nn+\nn\bm e$ at both endpoints and sum over three orthonormal vectors $\bm e$. For $\mathrm F$, sum over the six pairs $(e^p,e^p)$ of Eq.~\eqref{eq:tensor}. Define $G_j^I=4\Gamma_j^I/\eta_j$ and assemble $\mathsf H=(G_j^I)_{I,j}$ in this order.

\begin{theorem}[Exact finite-distance solution]\label{th:reduced}
For noncollinear lines of sight,
\begin{equation}
 \boxed{(\Gamma_j^A)_{A,j}=
 \tfrac14\,\mathsf M\,\mathsf H\,\operatorname{diag}(1,s,1,1)} ,
 \label{eq:matrix}
\end{equation}
where
\[
 \mathsf M=\begin{pmatrix}
 1/2&-1&-1&1&-1/2&1/2\\
 -4&4&4&-4&1&0\\
 1&0&0&0&0&0\\
 2&-2&-2&2&0&0\\
 -\sqrt2&\sqrt2&0&0&0&0\\
 -\sqrt2&0&\sqrt2&0&0&0
 \end{pmatrix}.
\]
Each entry of $\mathsf H$ is a linear combination of five elementary functions and five functions involving exponential integrals, with coefficients rational in $\alpha,\beta,q$. For aligned or antipodal sight lines, extend the combined kernels by continuity as in Sec.~\ref{sec:axis}.
\end{theorem}

To evaluate the kernels, compute the common functions in Eqs.~\eqref{eq:QD}--\eqref{eq:basis} and the angular projections in Appendices~\ref{app:closure} and~\ref{app:scalars}. Substituting the six rows from Eqs.~\eqref{eq:By}, \eqref{eq:BC}, and~\eqref{eq:BJC}--\eqref{eq:FC} into Eq.~\eqref{eq:matrix} gives the four observable columns.

For $\bm e=\hat\theta,\hat\phi,\nn$, the three tensors in $\mathrm W$ are $e^X,e^Y,\sqrt2 e^L$. Using $e^L=\sqrt2(e^J-e^B)$ and the sesquilinearity of Eq.~\eqref{eq:orf}, we obtain, omitting the column index,
\begin{align}
 \BL&=\sqrt2(\Gamma^{BJ}-\Gamma^B),\quad
 \LB=\sqrt2(\Gamma^{JB}-\Gamma^B),\nonumber\\
 \Gamma^L&=2(\Gamma^{JJ}-\Gamma^{BJ}-\Gamma^{JB}+\Gamma^B),\nonumber\\
 \Gamma^V&=\Gamma^{\mathrm W}-2\Gamma^L,\qquad
 2\Gamma^T=\Gamma^{\mathrm F}-\Gamma^V-\Gamma^L-\Gamma^B .
 \label{eq:compact}
\end{align}
Elimination gives $\mathsf M$ row by row. Its last two rows include the factor $\sqrt2$ for the ordered scalar kernels. The diagonal matrix on the right restores $s$ in the mixed column. We next derive the functions common to the entries of $\mathsf H$.

\subsection{Polarization contractions and two basic integrals}
Guided by Eq.~\eqref{eq:one}, set
\[
 h_u=\alpha\mathscr F_{a_u}=\frac{1-\e^{-\alpha U}}{U},\qquad
 h_v=\beta\mathscr F_{a_v}^*=\frac{1-\e^{-\beta W}}{W}.
\]
The continuous values at $U=0$ and $W=0$ are $\alpha$ and $\beta$, respectively. For example, the timing kernels take the form
\begin{align}
 N_A&=u^iu^j\mathsf C^A_{ijkl}v^kv^l,\quad
 \Phi=(1-\e^{-\alpha U})(1-\e^{-\beta W}),\nonumber\\
 4\Zg^A&=\av{N_A h_u h_v}=\av{N_A\Phi/(UW)} .
 \label{eq:timing}
\end{align}
This agrees with the luminal case in Ref.~\cite{MassPaper}, whose timing pattern corresponds to $N_A/2$.
Let $P=\bm1-\nn\nn$ project onto the transverse plane. The tensor polarization sum gives $P_{ik}P_{jl}+P_{il}P_{jk}-P_{ij}P_{kl}$, and the vector contraction gives $4xy\,\uu\cdot P\vv$. Using $\uu\cdot P\vv=q-xy$ and including $2w_A$, we find
\begin{align}
 N_T&=(q-xy)^2-\tfrac12(1-x^2)(1-y^2),\nonumber\\
 N_V&=4xy(q-xy),\quad N_B=(1-x^2)(1-y^2),\nonumber\\
 N_L&=2x^2y^2,\quad N_{BL}=\sqrt2(1-x^2)y^2,\nonumber\\
 N_{LB}&=\sqrt2 x^2(1-y^2).\label{eq:weights}
\end{align}

Splitting $K_{a_u}$ in Eq.~\eqref{eq:one} into endpoint contributions produces individual terms proportional to $U^{-2}$. For example, the longitudinal projection is $H_u=\sqrt2 x^2$. Taking $\uu$ as the polar axis and measuring azimuth from $\bm l$ gives $\zeta_{\bm l}=\sqrt{U(2-U)}\cos\phi_u$ and $\dd\Omega_{\nn}=\dd U\,\dd\phi_u$. In the sector $|\cos\phi_u|\ge1/2$, $|\zeta_{\bm l}H_u|/U^2$ diverges as $U^{-3/2}$ and is not absolutely integrable. We therefore keep the path factors intact.

In addition to single-endpoint averages and elementary plane-wave averages, we need two integrals with one and two directional denominators,
\begin{equation}
 Q=\av{\e^{-\ii a_uU}h_v},\qquad
 D=\av{h_u h_v} .
 \label{eq:base}
\end{equation}
To ensure continuity as endpoint arguments cross zero, define for real $z$
\begin{align}
 \hE(z)&=\int_0^1\frac{\e^{\ii z t}-1}{t}\,\dd t,\qquad \hE(0)=0,\nonumber\\
 \hE(z)&=\operatorname{Ci}(|z|)-\eg-\ln|z|+\ii\operatorname{Si}(z)
 \quad(z\ne0).
 \label{eq:eint}
\end{align}
Here $\eg$ is Euler's constant, and $\operatorname{Ci},\operatorname{Si}$ are the cosine and sine integrals. Equivalently, $\hE(z)=\operatorname{Ei}(\ii z)-\eg-\operatorname{Log}(\ii z)$ for $z\ne0$, with the principal logarithm. Primes here denote differentiation in $z$, so $\hE'(z)=(\e^{\ii z}-1)/z$ and $\hE'(0)=\ii$.

Set $\delta=a_v-a_u,\ \Delta=|\delta|,\ R=|a_v\vv-a_u\uu|$ and denote exchange followed by conjugation by $g^\sharp(a_u,a_v,q)=g(a_v,a_u,q)^*$. Define the four-point difference $\Delta_4$ by
\begin{align}
 \tau&=a_ud,\quad\nu=a_u(1+q),\quad R=\sqrt{\delta^2+2{a_u}{a_v} d},\nonumber\\
 k_\pm&=a_v-a_uq\pm R,\nonumber\\
 \Delta_4\phi&=\phi(\tau)+\phi(-\nu)-\phi(k_+)-\phi(k_-).
 \label{eq:arg}
\end{align}
Using $h_v=-\ii\int_0^{a_v}\e^{\ii vW}\dd v$ and $\av{\e^{\ii\bm k\cdot\nn}}=j_0(|\bm k|)$ gives
\begin{equation}
 Q=-\ii\e^{-\ii a_u}\int_0^{a_v}\e^{\ii v}
 j_0\!\left(\sqrt{a_u^2+v^2-2{a_u}vq}\right)\dd v .
 \label{eq:Qpath}
\end{equation}
Here $j_0(z)=\sin z/z$ and $j_0(0)=1$. Parametrize each light path on $[0,1]$ and split the unit square along its diagonal. The two contributions to $D$ are related by exchange and conjugation. One further integration of $Q$, scaling both path lengths together, suffices. With $\hE_\tau(z)=\hE(z-\tau)$, Appendix~\ref{app:mom} gives
\begin{align}
 Q&=\tfrac12\e^{-\ii\tau}\Delta_4\hE,\qquad D=D_1+D_1^\sharp,\nonumber\\
 D_1&=\frac{\Delta_4\hE_\tau-2Q}{2d}.
 \label{eq:QD}
\end{align}
The sky average of the product of emission phase factors is $\e^{-\alpha-\beta}j_0(R)$. We collect the phase functions and single-endpoint averages as
\begin{align}
 X_u&=\e^{-2\alpha},\quad X_v=\e^{-2\beta},\quad \mathcal X_{uv}=\e^{-\alpha-\beta},\nonumber\\
 \WZ&=\mathcal X_{uv}j_0(R),\qquad \WC=\mathcal X_{uv}\cos R,\nonumber\\
 \LI&=-\hE(-2{a_u})/2,\quad\MI=-\hE(2{a_v})/2 .\label{eq:simple}
\end{align}
Here $\LI=\av{h_u}$ and $\MI=\av{h_v}$. We group the elementary functions and those involving exponential integrals into column vectors,
\begin{align}
 \wvec_{\rm e}&=(1,X_u,X_v,\WZ,\WC)^{\mathsf T},\nonumber\\
 \wvec_{\rm i}&=(\LI,\MI,Q,Q^\sharp,D)^{\mathsf T}.
 \label{eq:basis}
\end{align}

For $T,V$ the five functions involving exponential integrals enter through a single combination. Set
\begin{align}
 \mathcal N&=\LI+\MI-Q-Q^\sharp,\nonumber\\
 \mathcal K_0&=\mathcal N-dD
 \label{eq:phase}\\
 &=-\hE(-2{a_u})-\hE(2{a_v})\nonumber\\
 &\quad+\hE(\delta+R)+\hE(\delta-R).\label{eq:Kfour}
\end{align}
The last equality follows by combining endpoint terms in Eq.~\eqref{eq:QD}. Table~\ref{tab:lookup} lists the combinations required for each group.
\begin{table}[t]
\centering
\caption{Combinations involving exponential integrals for the four components of each group. The last column counts representatives under the exchange symmetry of Eq.~\eqref{eq:swap}. Only $\mathrm{zt}$ is retained for $LB$.}
\label{tab:lookup}
\small
\begin{tabular}{@{}clc@{}}\toprule
Group & Functions & Representatives\\\midrule
$T$ & $\mathcal K_0$ & 4\\
$V$ & $\mathcal K_0$ & 4\\
$B$ & None & 4\\
$L$ & $\LI,\MI,Q,Q^\sharp,D$ & 4\\
$BL$ & $\MI,Q$ & 4\\
$LB$ & $\LI,Q^\sharp$ & 1\\\bottomrule
\end{tabular}
\end{table}

\subsection{Constructing the coefficients and evaluating individual kernels}
\begin{proof}[Proof of Theorem~\ref{th:reduced}]
Equation~\eqref{eq:compact} determines the constant matrix. For each auxiliary contraction, Appendix~\ref{app:projections} projects the individual responses onto the two lines of sight and their common normal. Equation~\eqref{eq:projrule} reduces a second-order great-circle projection to the normal projection and its first angular derivative. Appendix~\ref{app:scalars} expresses these projections in terms of the two columns in Eq.~\eqref{eq:basis} and their first derivatives.

At fixed $a_u,a_v$, we have $R^2=-\alpha^2-\beta^2-2\alpha\beta q$. Only the last two elementary functions depend on $q$, and their derivatives are rational linear combinations of functions in the same column. In the other column only $Q,Q^\sharp,D$ depend on $q$. Equations~\eqref{eq:qder} and~\eqref{eq:dder} and their exchanged conjugates give their derivatives as rational linear combinations of functions in the two columns. Substituting these projections into the rows of $\mathsf H$ in Appendix~\ref{app:rows} completes the proof.
\end{proof}

To identify the exponential integrals needed for an individual kernel, let $c_{BL}^{\rm pol}=c_{LB}^{\rm pol}=\sqrt2$ and $c_A^{\rm pol}=1$ otherwise. Equation~\eqref{eq:matrix} gives
\begin{equation}
 \frac{4\Gamma^A_j}{c_A^{\rm pol}\eta_j}
 =\underbrace{\bm c^A_j\wvec_{\rm e}}_{\mathcal P^A_j}
 +\underbrace{\bm h^A_j\wvec_{\rm i}}_{\mathcal H^A_j}.
 \label{eq:ten}
\end{equation}
Here $\bm c^A_j,\bm h^A_j$ are five-component rows of rational coefficients after extracting $c_A^{\rm pol}$ from the matrix expression. We use $\doteq$ for equality of the parts involving $\wvec_{\rm i}$ after this reduction, without assuming linear independence of the ten functions. Appendices~\ref{app:rows}, \ref{app:Lcoef}, and~\ref{app:tvred} derive the simplifications in Table~\ref{tab:lookup}.

\paragraph{Breathing-mode astrometric kernels.}
Both astrometric kernels for the breathing mode use only the first row of $\mathsf H$. With $j_n$ the spherical Bessel function, set $J_n(z)=j_n(z)/z^n$, $J_n(0)=1/(2n+1)!!$, $\mathcal Z_n=\e^{\ii\delta}J_n(R)$, $\Ju=\e^{-\ii a_u}J_1(a_u)$, and $\Jv=\Ju^\sharp$. Equations~\eqref{eq:bone} and~\eqref{eq:plane} give
\begin{align}
 4{a_u}{a_v}\Yg^B={}&(\alpha-1)(\beta-1)/3+\Za\nonumber\\
 &+(\beta-1)\Ju+(\alpha-1)\Jv,\nonumber\\
 4\Tg^B={}&4q\Yg^B-S\Zb .
 \label{eq:By}
\end{align}

\paragraph{Longitudinal redshift and breathing-mode deflection.}
In $LB$ the longitudinal projection enters the redshift. Let $e_u=\av{\e^{-\alpha U}}$ and take $R_Q$ to be the elementary remainder in Eq.~\eqref{eq:qder}. The last matrix row and Eq.~\eqref{eq:JBC} give
\begin{align}
 \frac{4\Zt^{LB}}{\sqrt2\,s}
 &= (\beta^{-1}-1)(1-e_u)+R_Q^\sharp/\beta^2-G^B_{\mathrm{zt}}\nonumber\\
 &\quad+(1-\beta^{-1})\LI+Q^\sharp/\beta .
 \label{eq:LBexample}
\end{align}
The first line is elementary. For $BL$ in the same column, the nonelementary part becomes $[(\alpha\kappa+1)Q-\MI]/\beta$, where $\kappa=1+q$ [Eq.~\eqref{eq:ordH}]. The two orders therefore depend differently on the distance to the redshift source.
\subsection{Collinear correlations and geometric checks}\label{sec:axis}
\subsubsection{Closed forms for collinear sight lines}
Take $q=\varepsilon=\pm1$ and parallel transport the tangent bases along a fixed great circle. Then $\vv=\varepsilon\uu$, $y=\varepsilon x$, and $\tf_v=\varepsilon\tf_u$. By Eq.~\eqref{eq:col}, $\Zt=0$ and $\Tg=\varepsilon\Yg$. For the $\mathrm{zz},\mathrm{yy}$ columns, first evaluate the common functions at the endpoints by continuity. Equation~\eqref{eq:QD} gives
\begin{align}
 2Q(1)&=\hE(-2{a_u})-\hE(2{a_v}-2{a_u}),\nonumber\\
 2Q(-1)&=X_u[\hE(2{a_u})-\hE(2{a_u}+2{a_v})].
 \label{eq:axdef}
\end{align}
Write $L_0=\WC-(X_u+X_v)/2$. By Appendix~\ref{app:collinear},
\begin{align}
 D(1)&=\left.\big(\alpha Q+\beta Q^\sharp-L_0/2\big)\right|_{q=1},\nonumber\\
 D(-1)&=\left.(\LI+\MI-Q-Q^\sharp)\right|_{q=-1}/2 .
 \label{eq:ax}
\end{align}
Use Eq.~\eqref{eq:axsum} to remove the apparent singularities in the astrometric columns. For aligned sources at equal distances, $R=0$ and all terms take their continuous values.

The endpoint relations for the timing kernels follow directly from Eq.~\eqref{eq:weights}. Substituting $q=\varepsilon$ and $y=\varepsilon x$ yields
\[
 \Zg^{BL}=\Zg^{LB}=\frac{\Zg^V}{2\sqrt2},\qquad
 \Zg^B=2\Zg^T ,
\]
in agreement with Ref.~\cite{MassPaper}. Let $\mathcal Y_\varepsilon=\e^{\ii a_v(1-\varepsilon)}$ and $p_\varepsilon(z)=\int_{-1}^1(1-x)(1-\varepsilon x)\e^{\ii zU}\dd x/16$. Expanding $\Phi$ gives
\begin{align}
 \Zg^T={}&p_\varepsilon(0)-p_\varepsilon(-a_u)\nonumber\\
 &+\mathcal Y_\varepsilon[p_\varepsilon(\varepsilon a_v-a_u)-p_\varepsilon(\varepsilon a_v)] .\label{eq:p}
\end{align}
Here $p_+(0)=1/6$ and $p_-(0)=1/12$. The remaining values follow term by term from the single-endpoint moments $B_j^{\mathrm w}(-z)$ in Eq.~\eqref{eq:bjw}. The joint emission term decays with the sum of the path lengths for antipodal sources and depends on their difference for aligned sources.
\subsubsection{Three common functions for aligned timing kernels}\label{sec:ang}
For exact alignment, write $H_{oo}^A(a_u,a_v)=\Gamma_{oo}^A(a_u,a_v;1)$ and $H_{\rm ast}^A=H_{\mathrm{tt}}^A=H_{\mathrm{yy}}^A$. Then $u=U=W$ and $\Phi(u)=(1-\e^{-\ii a_u u})(1-\e^{\ii a_v u})$. Define
\[
 \begin{aligned}\mathfrak d_{uv} f&=f(-a_u)+f(a_v)-f(\delta),\\
 h_j&=\mathfrak d_{uv}\mathcal A_j,\quad j=T,V,\Sigma .\end{aligned}
\]
Here $\mathcal A_T(z)=p_+(0)-p_+(z)$, and Eq.~\eqref{eq:AVform} of Appendix~\ref{app:collinear} gives $\mathcal A_V,\mathcal A_\Sigma$. In the order of the six spectral groups,
\begin{equation}
 (H_{\mathrm{zz}}^A)_A=
 \left(h_T,h_V,2h_T,h_\Sigma-h_V-4h_T,
 \tfrac{h_V}{2\sqrt2},\tfrac{h_V}{2\sqrt2}\right).
 \label{eq:alignedSix}
\end{equation}
Indeed, $4N_T+N_V+N_L=2$ at alignment. The unweighted integral $h_\Sigma$ and the two functions $h_T,h_V$ thus determine $\Gamma_{\mathrm{zz}}^L$. The other three groups follow from the endpoint relations above.
Each $f=\mathcal A_T,\mathcal A_V,\mathcal A_\Sigma$ satisfies $f(0)=0$ and $f(-z)=f(z)^*$, hence $\mathfrak d_{uu}f=2\re f(a_u)$. Setting $H(z)=H_{\mathrm{zz}}^A(z,z)$ with $H(0)=0$ gives, term by term, $2\re H_{\mathrm{zz}}^A(a_u,a_v)=H(a_u)+H(a_v)-H(\Delta)$.
\subsubsection{Double-curl check}
Collinearity constrains only the endpoints. For $-1<q<1$, the three like-component kernels also obey a geometric identity valid at all path lengths. Suppress $A$, write $\Yg^\prime=\p_q\Yg$, and let $m$ be the absolute helicity, equal to $2,1$ for $T,V$, respectively, and zero for all four scalar terms. Then
\begin{equation}
 \p_q\!\left[\Tg-q\Yg+S\Yg'\right]=-m^2\Zg .
 \label{eq:curl}
\end{equation}
The left-hand side is the double curl of Eq.~(35) of Ref.~\cite{OC}. The same helicity weights appear in radial harmonic relations and distant-source angular spectra~\cite{Qin21,Inomata}. Appendix~\ref{app:curl} proves Eq.~\eqref{eq:curl}.

Dividing the left-hand side of Eq.~\eqref{eq:curl} by $-4$ or $-1$ gives the tensor or vector timing kernel, respectively, from the astrometric kernels. For each scalar term, $\Tg-(q-S\p_q)\Yg$ is constant. Along a fixed great circle, smoothness implies $S\Yg'=-s\p_\gamma\Yg\to0$ as $\gamma\to0$. Equation~\eqref{eq:col} then sets the constant to zero, giving
$\Tg^A=\dd(s\Yg^A)/\dd\gamma$. At fixed positive finite distances and frequency, $\Yg^A$ is bounded at both endpoints. Thus for $A=B,L,BL,LB$ we have
\begin{equation}
 \int_0^\gamma\Tg^A(\theta)\,\dd\theta=s\,\Yg^A(\gamma),
 \qquad\int_0^\pi\Tg^A(\theta)\,\dd\theta=0 .
 \label{eq:scalararea}
\end{equation}
The measure is $\dd\theta$ along a great circle. By continuity, each real or imaginary part of $\Tg^A$ that is not identically zero must take both signs in $0<\gamma<\pi$. We next examine how the angular profiles depend on the two distances.
\begingroup
\setlength{\jot}{2.8pt}
\setlength{\abovedisplayskip}{6pt plus 2pt minus 2pt}
\setlength{\belowdisplayskip}{6pt plus 2pt minus 2pt}
\setlength{\belowdisplayshortskip}{4pt plus 2pt minus 1pt}
\section{Angular correlations at equal and unequal distances}\label{sec:physical}
Given two distances and a frequency, Eq.~\eqref{eq:matrix} and the endpoint formulas in Sec.~\ref{sec:axis} determine the full angular dependence. To identify finite-distance effects in Figs.~\ref{fig:T}--\ref{fig:ordered}, we first derive the distant-source and short-path limits.

\subsection{Two limiting regimes and comparison with the exact curves}
\subsubsection{Distant sources at fixed angular separation}
The emission phases oscillate rapidly at large distances, while the response may grow near the direction opposite to a line of sight. To separate angular and distance dependence, write
\begin{align}
 \ell&=\ln(2/d),\quad
 \Lambda_z=\ln(2z)+\eg+\ii\pi/2,\nonumber\\
 U_T&=(7q-5)/24+d^2\ell/[4(1+q)],\nonumber\\
 U_V&=(2-q)/3-d\ell/(1+q),\nonumber\\
 Y_L&=-1/3+\ell/[2(1+q)],\quad T_L=Y_L+d/3-1/2,\nonumber\\
 P_{\rm sc}(w)&=[(1+q)w-2-8q/3]/(4\sqrt2),\nonumber\\
 Z_L^{(0)}&=\tfrac12+\tfrac76q+
       \frac{q^2(\Lambda_{a_u}+\Lambda_{a_v}^*)-2\ell}{4d},\nonumber\\
 M_L^{(0)}&=\frac{q(1+q)\Lambda_{a_u}+5S/3-2\ell}{4s}.
 \label{eq:farshort}
\end{align}
The argument $z$ of $\Lambda_z$ is positive, and $P_{\rm sc}$ admits complex $w$. The factors $\Lambda_{a_u}$ and $\Lambda_{a_v}^*$ arise from the redshift on the first path and the conjugate redshift on the second, respectively.

\begin{theorem}[Distant-source expansion at fixed angle]\label{th:far}
Fix $0<\gamma<\pi$ and $r=a_v/a_u>0$. Denote the entries of Table~\ref{tab:far} by $F^A_{oo'}$. As $a_u\to\infty$, $\Gamma^A_{oo'}-F^A_{oo'}=O_{\gamma,r}((1+\ln a_u)/a_u)$. The real parts of all kernels and the imaginary parts of all six timing kernels satisfy the stronger error bound $O_{\gamma,r}(a_u^{-1})$.
\end{theorem}
\begin{table*}[t]
\centering
\caption{Distant-source expansion through constant order at fixed noncollinear separation and fixed positive distance ratio. In $\mathrm{zt}$ the first path measures redshift and the second measures deflection along the great circle. For collinear sight lines use Sec.~\ref{sec:axis}.}\label{tab:far}
\small\renewcommand\arraystretch{1.2}
\begin{ruledtabular}
\begin{tabular}{ccccc}
$A$ & $\Zg^A$ & $\Zt^A$ & $\Tg^A$ & $\Yg^A$\\\colrule
$T$ & $1/6-d/24-d\ell/4$ & $s/6-d^2\ell/(4s)$ & $U_T$ & $U_T$\\
$V$ & $\ell-1-4q/3$ & $d\ell/s-5s/6$ & $U_V$ & $U_V$\\
$B$ & $(3+q)/12$ & $s/12$ & $q/12$ & $1/12$\\
$L$ & $Z_L^{(0)}$ & $M_L^{(0)}$ & $T_L$ & $Y_L$\\
$BL$ & $P_{\rm sc}(\Lambda_{a_v}^*)$ & $s/(12\sqrt2)$ & $q/(12\sqrt2)$ & $1/(12\sqrt2)$\\
$LB$ & $P_{\rm sc}(\Lambda_{a_u})$ & $s(\Lambda_{a_u}-8/3)/(4\sqrt2)$ & $q/(12\sqrt2)$ & $1/(12\sqrt2)$
\end{tabular}
\end{ruledtabular}
\end{table*}

See Appendix~\ref{app:far} for the proof. By Eq.~\eqref{eq:logD}, only certain imaginary parts in $L,BL,LB$ contain a $(\ln a_u)/a_u$ correction. At equal distances it vanishes in both longitudinal astrometric kernels but can persist in the ordered scalar kernels. The bounds depend on $\gamma,r$ and need not hold as the separation shrinks with increasing distance.

Keeping only the reception terms requires integrability near the directions opposite to the sight lines. Appendix~\ref{app:far} shows that absolute convergence holds precisely when both subtraction coefficients in Eq.~\eqref{eq:subfar} vanish. An astrometric measurement always has zero coefficient, so all six groups of purely astrometric kernels approach real functions independent of distance. The longitudinal timing kernel instead contains $\Lambda_{a_u}+\Lambda_{a_v}^*=2[\ln(2\sqrt{a_u a_v})+\eg]$, determined by the geometric mean path length. Replacing the second redshift by a deflection leaves only $\Lambda_{a_u}$. At right angles the logarithmic coefficients vanish, yet the timing and mixed kernels retain the respective real limits $(1-\ln2)/2$ and $5/12-(\ln2)/2$ in Table~\ref{tab:far}.

By Eq.~\eqref{eq:trans}, $\im F^L_{\mathrm{zt}}=\pi q(1+q)/(8s)$ contributes to the real part of the residual--deflection cross spectrum. A complex scalar cross spectrum also couples to the real parts of the kernels.
\subsubsection{Short-path expansion}
Lowering the frequency at fixed distances sends both dimensionless path lengths to zero. Set $\epsilon=\max(a_u,a_v)$. By Eq.~\eqref{eq:weights}, the sky-averaged polarization contraction is $\overline N_A=\av{N_A}=n_{A0}+n_{A2}q^2$. In the order $T,V,B,L,BL,LB$,
\begin{align}
 15(n_{A0})_A&=(-2,-4,6,2,4\sqrt2,4\sqrt2),\nonumber\\
 15(n_{A2})_A&=(6,12,2,4,-2\sqrt2,-2\sqrt2).
 \label{eq:shortweights}
\end{align}

As $\epsilon\to0$, uniformly for $0\le\gamma\le\pi$,
\begin{align}
 \frac{\Zg^A}{a_u a_v}&=\frac{\overline N_A}4[1+\ii(a_v-a_u)/2]+O(\epsilon^2),\nonumber\\
 \frac{\Zt^A}{a_u}&=-\frac{\ii n_{A2} s q}4[1+\ii(a_v-a_u/2)]+O(\epsilon^2),\nonumber\\
 \begin{pmatrix}\Tg^A\\ \Yg^A\end{pmatrix}
 &=\frac{n_{A2}}8\begin{pmatrix}2q^2-1\\q\end{pmatrix}
 [1+\ii(a_v-a_u)]+O(\epsilon^2).\label{eq:short}
\end{align}

Equation~\eqref{eq:path} gives $\mathscr F_{a_u}=1-\alpha U/2+O(a_u^2)$ and $K_{a_u}=\alpha/2+O(a_u^2)$, with $\beta,W$ on the second path. Since $U,W\in[0,2]$, the remainders are uniform. Both $N_A$ and its sight-line derivatives are even in $\nn$, so only the constant part of each linear phase factor survives. Insert the second and fourth moments of the sphere into Eq.~\eqref{eq:weights} and use $D_uH_u=2E_{\bm l}$, $D_vq|_t=-s$, and Eq.~\eqref{eq:twoder}.
In this limit the redshift vanishes with $f$, while the deflection retains the tangential projection of the local strain. Wherever the angular factors are nonzero, the $\mathrm{zz}$, $\mathrm{zt}$, and purely astrometric kernels start at orders $f^2,f,1$, respectively. Timing residuals require the additional frequency factors in Eq.~\eqref{eq:trans}.

\subsubsection{Comparing angular correlations}
Figure~\ref{fig:T} defines line styles and path lengths for Figs.~\ref{fig:T}--\ref{fig:ordered}. Across a row, curves of the same color differ only in $a_v$. Within a column, changing colors varies both distances at fixed ratio. Open markers give the noncollinear distant-source expansion. The green curves have $a_u=1$ and, on the right, $a_v=10$, so the short-path expansion gives only a qualitative guide. By Eq.~\eqref{eq:swap}, only the mixed kernels can have imaginary parts at equal distances in the first four plots. Figure~\ref{fig:ordered} requires both mixed kernels.
\subsection{Tensor polarizations}
The peak at alignment in the equal-distance timing kernel of Fig.~\ref{fig:T} narrows with increasing path length. It arises from the correlated response at the two emission events.

\begin{figure*}[t]
\centering\includegraphics[width=419.16bp]{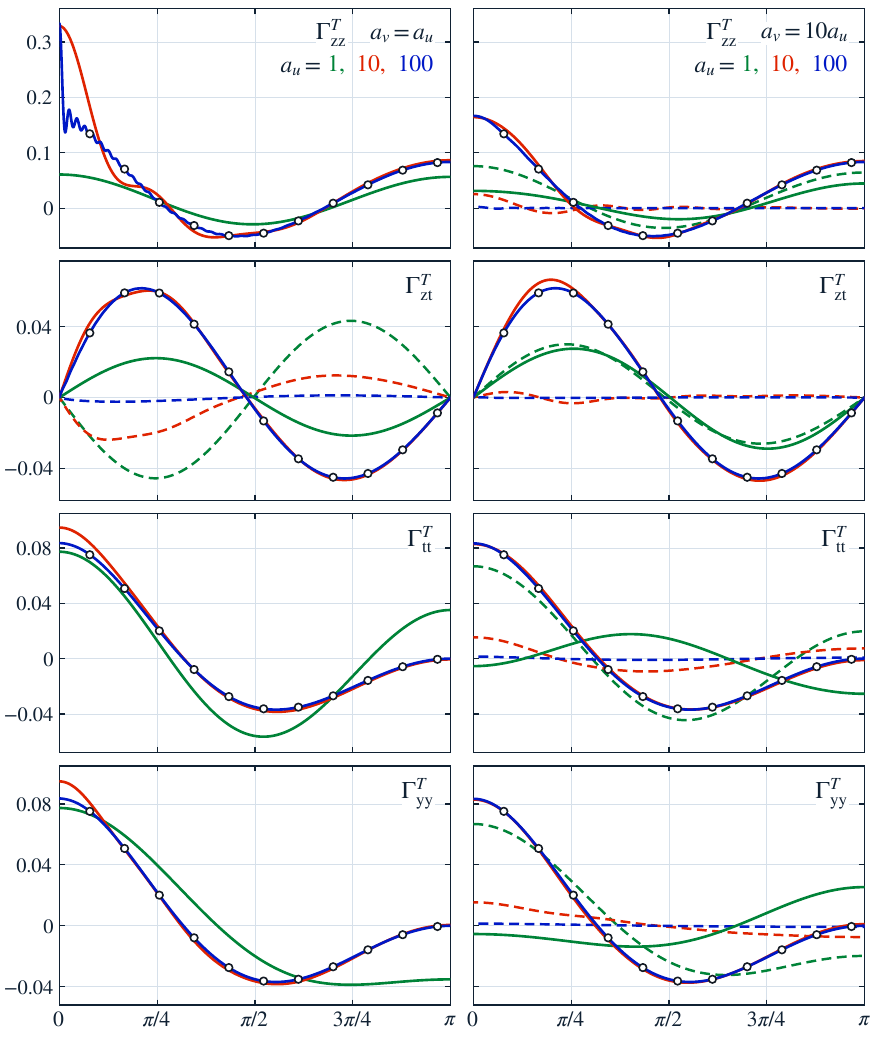}
\caption{Tensor correlations. From top to bottom the rows of Figs.~\ref{fig:T}--\ref{fig:L} show $\mathrm{zz},\mathrm{zt},\mathrm{tt},\mathrm{yy}$. Figures~\ref{fig:T}--\ref{fig:ordered} plot the kernels against $\gamma$ in radians for $a_v=a_u$ (left) and $a_v=10a_u$ (right), with a shared vertical scale in each row. Green, red, and blue give $a_u=1,10,100$, respectively. Solid and dashed curves show the real and imaginary parts of the exact solution. Open circles and squares give the asymptotic real and nonzero imaginary parts, respectively, from Table~\ref{tab:far}. Except for the colored circles in Fig.~\ref{fig:ordered}, markers use the path lengths of the blue curve in each column.}\label{fig:T}
\end{figure*}

At fixed noncollinear angle and distance ratio, $3\Zg^T$ approaches the Hellings--Downs curve~\cite{HD,Hu} by Table~\ref{tab:far}. Figure~\ref{fig:T} shows the kernel without the factor of $3$. At alignment the joint emission term $p_+(\delta)$ in Eq.~\eqref{eq:p} equals $1/6$ on the left and decays to zero on the right since $\delta=9a_u$. Thus the aligned limits in the top row are $1/3$ and $1/6$, respectively. Coherence can persist even at unequal distances if $\delta$ stays bounded.
The green dashed curve in the second row on the left changes sign near $\pi/2$. At equal distances the leading short-path term of $\Zt^T$ in Eq.~\eqref{eq:short} is $-\ii a_u s q/10$, whose imaginary part likewise changes sign with $q$.

Consider also $a_u\to\infty$ and $a_v\to0$. Since the tensor redshift is uniformly bounded, we can replace the deflection response by $D_vH_v/4+O(a_v)$. Taking the azimuthal average $\av{N_T}_{\phi|x}=(1-x^2)^2(3q^2-1)/4$, using $D_vq|_t=-s$, and integrating the oscillatory term in $(1-x)^2U$ twice by parts gives $\Zt^T=-\sin(2\gamma)/16+O(a_v+a_u^{-2})$. The angular dependence agrees with Eq.~(4.11c) of Ref.~\cite{Fink} after accounting for the different amplitude convention.
The two astrometric kernels in the bottom rows of Fig.~\ref{fig:T} can differ at finite distances. At right angles, for example, Eq.~\eqref{eq:short} gives $\Tg^T-\Yg^T\to-1/20$ for short paths. At fixed noncollinear separation, as both sources recede at fixed positive distance ratio, the two kernels approach the same $U_T$~\cite{Mih,Inomata}.

\begin{figure*}[t]
\centering\includegraphics[width=419.16bp]{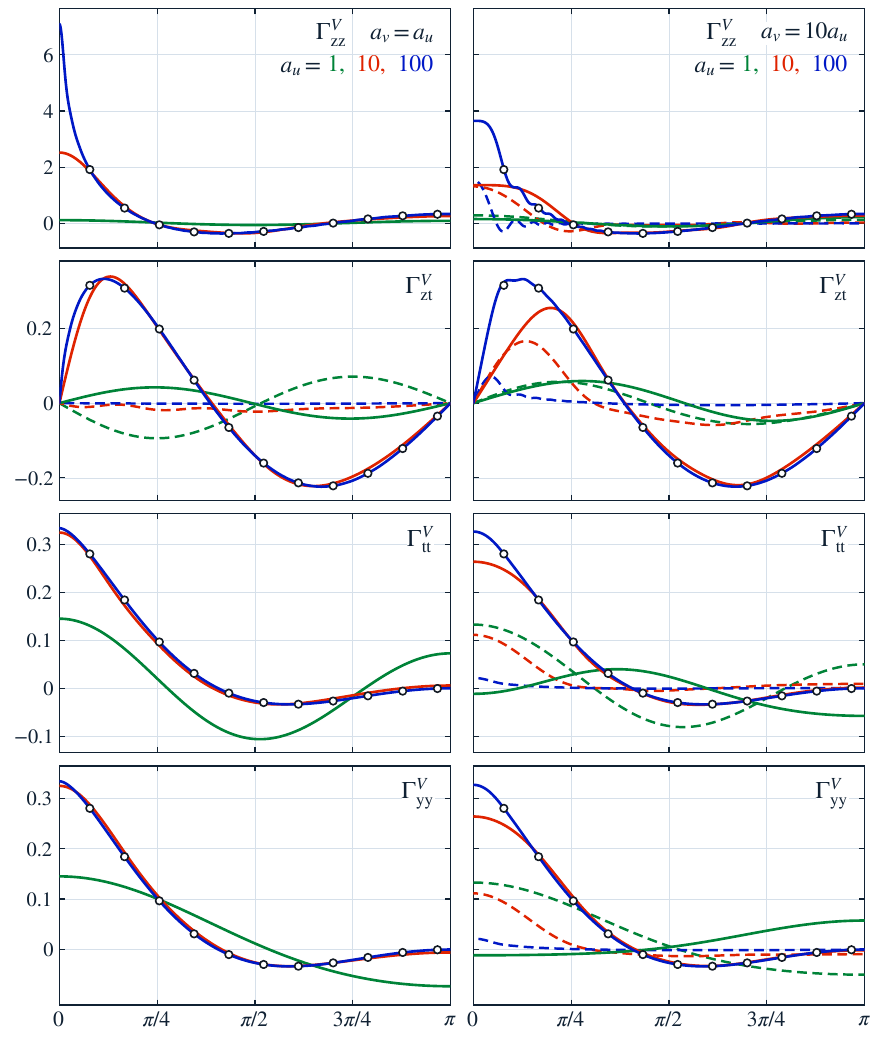}
\caption{Vector correlations. Path lengths, lines, and markers follow Fig.~\ref{fig:T}. In both columns the real part of the aligned timing kernel grows logarithmically with path length, while both astrometric kernels remain bounded.}\label{fig:V}
\end{figure*}

\subsection{Vector polarizations}
As for tensors, the bottom two rows in Fig.~\ref{fig:V} approach a common function $U_V$ at fixed noncollinear angle. The real part of the aligned timing kernel in the top row, however, grows logarithmically in both columns. The difference originates in the projection near $\nn=-\uu$.

By Eq.~\eqref{eq:tensor}, as $U\to0$ the tensor projection satisfies $H_u=O(U)$ and the vector projection is $O(\sqrt U)$. Substitution into Eq.~\eqref{eq:one} gives
\[
 |Z_V|=O\!\left(\min\{a_u\sqrt U,U^{-1/2}\}\right).
\]
At fixed $a_u$ the redshift vanishes as $U\to0$, but its bound grows with path length. The propagation term in the deflection carries the extra factor $\zeta_{\bm l}=O(\sqrt U)$. Since $|UK_{a_u}|\le2$, the vector astrometric response is uniformly bounded in path length and direction.

By Eqs.~\eqref{eq:eint}, \eqref{eq:bjw}, and~\eqref{eq:AVform}, as $|z|\to\infty$,
\[
 \mathcal A_V(z)=\ln(2|z|)+\eg-7/3-\ii\pi\sgn(z)/2+O(|z|^{-1}).
\]
Hence $\mathcal A_V(z)-\ln(1+|z|)$ is continuous and bounded on the real axis. Equation~\eqref{eq:alignedSix} gives
\begin{align}
 H_{\mathrm{zz}}^V(a_u,a_v)&=\ln\frac{(1+a_u)(1+a_v)}{1+\Delta}+O(1),\label{eq:Vbound}\\
 H_{\mathrm{zz}}^V(a_u,a_u)&=2[\ln(2{a_u})+\eg]-14/3+O(a_u^{-1}).\label{eq:Valign}
\end{align}
The complex remainder in the first expression is uniformly bounded for positive path lengths. The top row of Fig.~\ref{fig:V} shows growth as $2\ln a_u$ for $\delta=0$ (left) and $\ln a_u$ for fixed $r\ne1$ (right)~\cite{Hu,MassPaper}. With the weights of Eq.~\eqref{eq:orf}, our equal-distance result is twice Eq.~(23) of Hu et al.~\cite{Hu}.

For fixed $\delta$, $\im H_{\mathrm{zz}}^V\to-\im\mathcal A_V(\delta)$. If $a_u,a_v,\Delta$ all diverge, the constant imaginary parts of $\mathcal A_V(-a_u),\mathcal A_V(a_v)$ cancel, giving $\im H_{\mathrm{zz}}^V=\tfrac\pi2\sgn\delta+O(a_u^{-1}+a_v^{-1}+\Delta^{-1})$. At $r=10$ in the right column of Fig.~\ref{fig:V}, the aligned imaginary part approaches $\pi/2$, yet the phase tends to zero because the real part grows logarithmically.

The sign reversal in the second row of Fig.~\ref{fig:V} follows in the distant-source limit from Table~\ref{tab:far}. The function $-\ln\sigma/(1-\sigma)$ is the average of $1/t$ on $[\sigma,1]$ and decreases strictly to one as $\sigma$ increases from zero to one. Its crossing of $5/3$ gives the unique interior zero of $F^V_{\mathrm{zt}}$ at $\gamma\simeq69.42^\circ$. Near alignment this approximation behaves as $\gamma\ln(2/\gamma)$.
The common astrometric limit $U_V$ approaches $1/3$ as $\gamma\downarrow0$. A directional difference persists at finite distances. At right angles, for example, the short-path expansion~\eqref{eq:short} gives $\Tg^V-\Yg^V\to-1/10$.

By Appendix~\ref{app:tvred}, $\mathcal H^V_{\mathrm{tt}}=\mathcal H^V_{\mathrm{yy}}$, so the difference of the vector astrometric kernels is elementary.
With $w=1/\alpha+1/\beta$, the two tensor terms in Eq.~\eqref{eq:ht} differ by $d(w-1/(\AB))\mathcal K_0$, so the tensor astrometric difference retains exponential integrals. By Eqs.~\eqref{eq:ht} and~\eqref{eq:hv}, $\mathcal K_0$ also cancels from $4\Zg^T+d\Zg^V$ and $(1+q)\widehat\Gamma_{\mathrm{zt}}^V-\Zg^V$. Section~\ref{sec:pair} uses the latter combination to isolate the residual phase near alignment.

\begin{figure*}[t]
\centering\includegraphics[width=419.16bp]{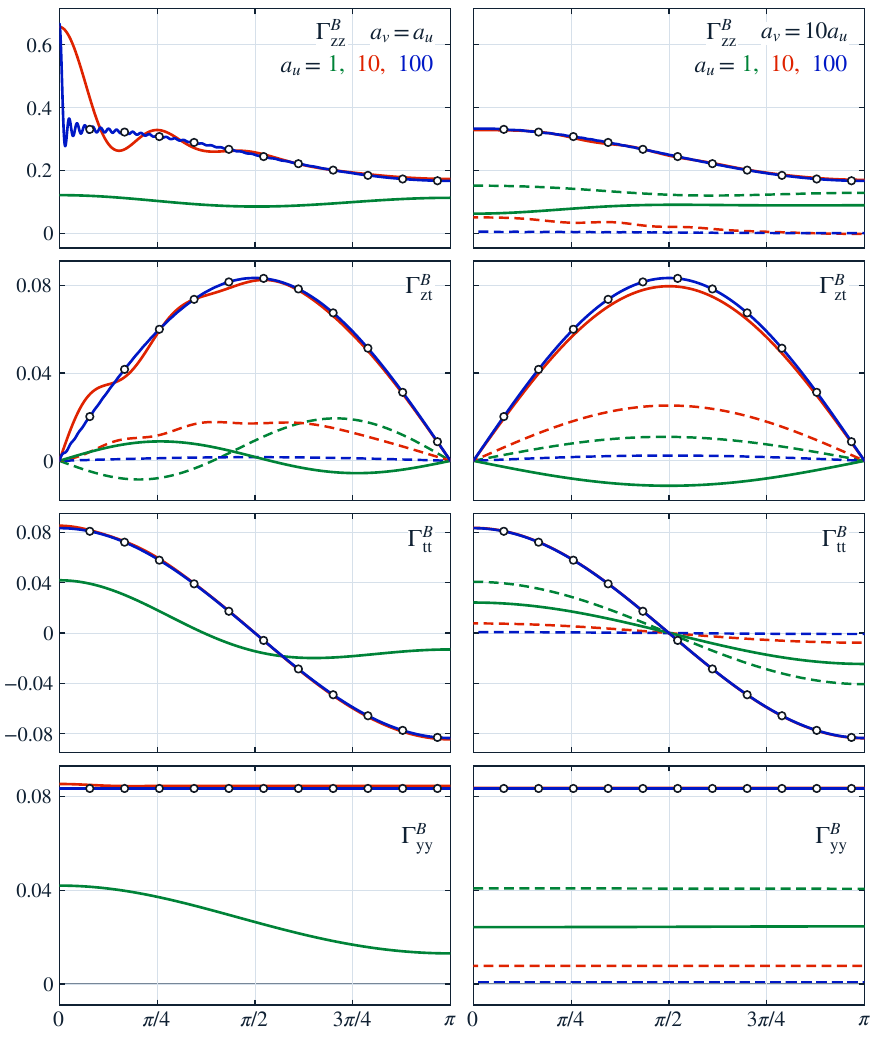}
\caption{Breathing correlations. Path lengths, lines, and markers follow Fig.~\ref{fig:T}. The distant-source limits in rows three and four are $\cos\gamma/12$ and $1/12$, respectively. The nonzero value at right angles in row three comes from the joint emission term.}\label{fig:B}
\end{figure*}

\subsection{Breathing polarization}\label{sec:b}
In Figs.~\ref{fig:B}--\ref{fig:ordered}, Eq.~\eqref{eq:scalararea} requires the nontrivial real and imaginary parts of the great-circle components to change sign without fixing the zeros. In the third row of Fig.~\ref{fig:B} on the left, the solid green curve departs from the zero of the distant-source limit at right angles. By Eq.~\eqref{eq:bone}, the breathing projection cancels the directional denominators on both paths. The combination $4(\Tg^B-q\Yg^B)=-S\e^{\ii\delta}J_2(R)$ in Eq.~\eqref{eq:By} isolates the joint emission term exactly.
Of the four phase pairings, only $a_v\vv-a_u\uu$ projects nontrivially onto both great-circle tangents. For $\gamma=\pi/2$ and $a_u=a_v=1$ we obtain $\Tg^B=-J_2(\sqrt2)/4$.

The ratio of the breathing and tensor timing kernels also depends on separation. Both collinear endpoints satisfy $\Zg^B=2\Zg^T$, while for fixed $0<\gamma<\pi$ and $r>0$ Table~\ref{tab:far} gives
\[
 \Zg^B-2\Zg^T\longrightarrow
 \frac d2\ln\frac2d=-\sigma\ln\sigma>0 .
\]
This limiting difference reaches its maximum $1/\e$ at $\sigma=1/\e$. Equation~\eqref{eq:tbuniform} relates it to the reduced mixed kernel when the angle varies with path length.

The mixed kernel also distinguishes the two endpoints. For fixed $a_u$ and $a_v\to\infty$, Eq.~\eqref{eq:breath} gives $4\Zt^B\to M_0^B-\chi_{a_u}M_1^B$. Thus the phase at the redshift source can sustain an imaginary part even for a distant astrometric source. The dashed green curve in the second row of Fig.~\ref{fig:B} on the right shows the case $a_u=1,\ a_v=10$.

As both sources recede, the uniform estimate $2A_{\bm l,B}=\zeta_{\bm l}+O(a_u^{-1})$ from Eq.~\eqref{eq:bone} yields $(\Tg^B,\Yg^B)\to(q,1)/12$~\cite{Mih} uniformly over all angles. At fixed $a_u,a_v$, the only angle-dependent term in $\Yg^B$ in Eq.~\eqref{eq:By} is $\e^{\ii\delta}J_1(R)/(4{a_u}{a_v})$. Since $J_1(R)$ is real, each pair of path lengths in the bottom row of Fig.~\ref{fig:B} traces a straight line in the complex $\Yg^B$ plane with inclination $\delta$ modulo $\pi$.

\begin{figure*}[t]
\centering\includegraphics[width=419.16bp]{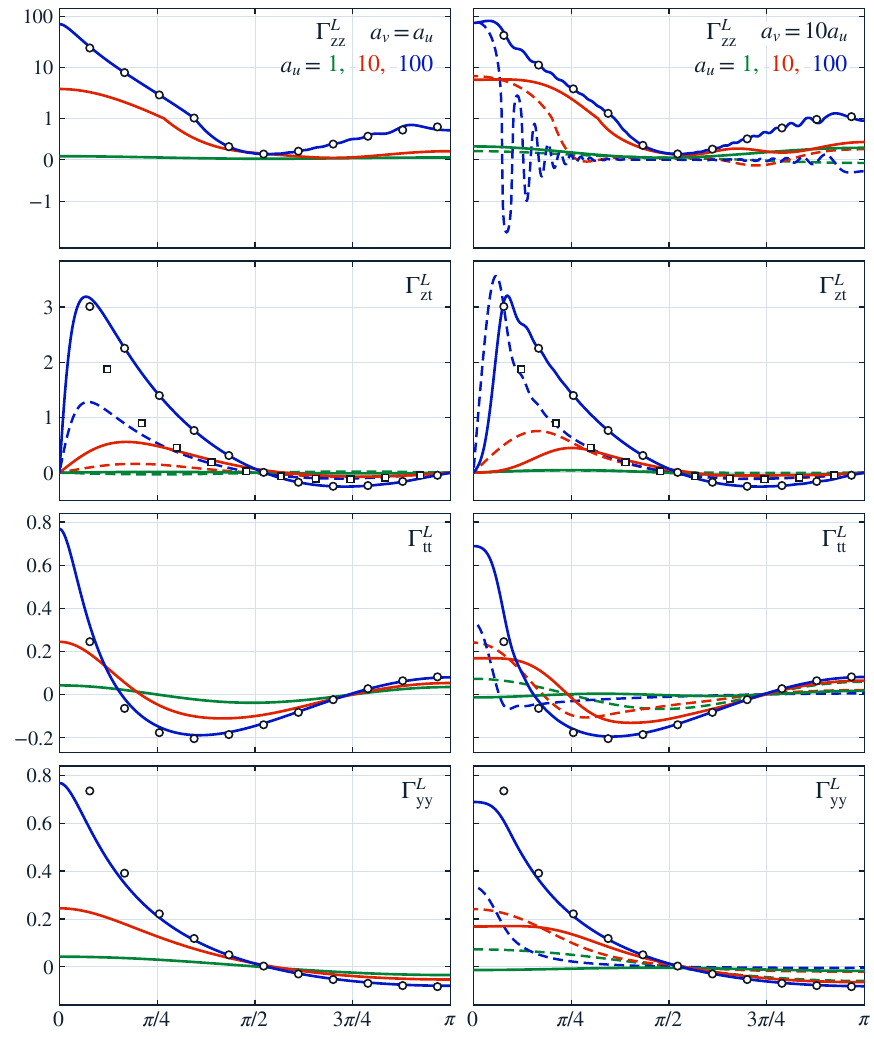}
\caption{Longitudinal correlations. Path lengths and lines follow Fig.~\ref{fig:T}. In the first row the vertical scale is linear for absolute values up to $1$ and logarithmic on either side. Open circles and the open squares in row two give the fixed-angle asymptotic real and imaginary parts, respectively, for the blue curves. Figure~\ref{fig:ll} resolves the enhancement near alignment.}\label{fig:L}
\end{figure*}

\subsection{Longitudinal polarization}
\subsubsection{Distance dependence of aligned timing and astrometric correlations}
Compare the solid red curves across the top rows of Figs.~\ref{fig:T}--\ref{fig:L}. At $a_u=10$, increasing $a_v$ from $10$ to $100$ reduces the real part of the aligned timing kernel for tensor, vector, and breathing polarizations but increases it for the longitudinal mode. The longitudinal projection $H_u=\sqrt2 x^2$ remains nonzero at $\nn=-\uu$.

Let $\zeta_{\mathrm t,v}=\nn\cdot\tf_v$, so $\zeta_{\mathrm t,v}=(qy-x)/s$ for noncollinear lines of sight. By Eq.~\eqref{eq:one}, the redshift on the first path and the great-circle deflection on the second are
\begin{align}
 Z_L(a_u,x)&=\frac{x^2}{\sqrt2}\frac{1-\e^{-\ii a_uU}}U,\nonumber\\
 A_{\mathrm t,L}(a_v,y)&=\frac{\zeta_{\mathrm t,v}}{\sqrt2}
 \left[\frac{1-\mathscr F_{a_v}}{W}-1+W\mathscr F_{a_v}\right].\label{eq:scalar}
\end{align}
From $|\zeta_{\mathrm t,v}|\le\sqrt{1-y^2}\le\sqrt{2W}$ and Eq.~\eqref{eq:path},
\[
 \begin{aligned}
 |Z_L|&\lesssim\min(a_u,U^{-1}),\\
 |A_{\mathrm t,L}|&\lesssim\sqrt W[1+\min(a_v,W^{-1})].
 \end{aligned}
\]
The implicit constants are independent of path length and direction. At fixed path lengths, $Z_L\to\ii a_u/\sqrt2$ as $U\to0$, whereas the tangential projection forces the deflection to vanish as $W\to0$. Near alignment, $U,W$ can be small in the same sky region. Correspondingly, Eq.~\eqref{eq:ten} retains the integral $D$ with both denominators. For example, $\mathcal H^L_{\mathrm{zz}}=2[D-(1+q)\mathcal N]$. Appendix~\ref{app:Lcoef} lists the remaining coefficients.

At exact alignment the two denominators coincide, and Eq.~\eqref{eq:alignedSix} isolates the dominant longitudinal contribution.
Write $a_{\min}=\min(a_u,a_v)$, take $0\ln0=0$, and define
\[
 \Psi(a_u,a_v)=a_v\ln a_v-a_u\ln a_u-\delta\ln|\delta| .
\]
For any $a_u,a_v>0$, the aligned timing kernel satisfies
\begin{align}
 H_{\mathrm{zz}}^L(a_u,a_v)={}&\frac{\pi a_{\min}+\ii\Psi(a_u,a_v)}4\nonumber\\
 &-\ln\frac{(1+a_u)(1+a_v)}{1+\Delta}+O(1) .
 \label{eq:coincide}
\end{align}
The complex remainder is uniformly bounded in both path lengths. At equal distances, $H_{\mathrm{zz}}^L=\pi a_u/4-2\ln a_u+O(1)$, whereas Eq.~\eqref{eq:h} gives $H_{\rm ast}^L=\tfrac14\ln a_u+O(1)$.
\begin{proof}
The bound $|\Phi|\le4$ yields $|\mathcal S_2-\mathcal S_\infty|\le1/2$. Take $X\to\infty$ in Eq.~\eqref{eq:finiteSigma} and use Eq.~\eqref{eq:eint}. The constants and $\ln X$ terms cancel since $-a_u+a_v-\delta=0$. Then $a_u+a_v-\Delta=2a_{\min}$ gives $4\mathcal S_\infty=\pi a_{\min}+\ii\Psi$, omitting the zero-frequency term if $\delta=0$. Subtract the bounded term $4H_{\mathrm{zz}}^T$ and the vector contribution in Eq.~\eqref{eq:Vbound} to obtain the result.
\end{proof}
The logarithmic coefficient for astrometry refers to a single tangent component. Equations~(F7) and (F8) of Ref.~\cite{Dim} use the direction of wave arrival. Substituting $-x$ for the direction cosine cancels the common minus signs of the tangent bases at alignment. Converting the conjugation and normalization conventions then gives $H_{\rm ast}^L=[\mathcal L^L_{x\theta,00}(a_u,a_v,0)]^*/\sqrt{4\pi}$.
Set $a_{\max}=\max(a_u,a_v)$, $\chi=a_{\min}/a_{\max}$, and $b(\chi)=-\chi\ln\chi-(1-\chi)\ln(1-\chi)$. Since $\Psi=\sgn(\delta)a_{\max}b(\chi)$, at fixed $r\ne1$ the phase approaches $\arctan[\sgn(\delta)b(\chi)/(\pi\chi)]$. At fixed $\delta$, $\Psi=\delta\ln a_u+O_\delta(1)$ and the phase tends to zero. If only $a_v\to\infty$ with $a_u$ fixed, then $\Psi=a_u\ln a_v+O_{a_u}(1)$, the real part stays bounded, and the phase approaches $\pi/2$.
At $r=10$ in the right column of Fig.~\ref{fig:L}, the aligned timing phase is $47.09^\circ$ at $a_u=100$ and approaches $45.98^\circ$ at large distances, whereas the vector phase tends to zero. Away from alignment a phase shift can increase the real part while the magnitude decreases. On the blue curve, for example, from alignment to $\gamma\simeq0.1244$ the real part rises from $74.10$ to $81.29$ while the magnitude falls from $108.84$ to $94.81$.

Extrapolating the open squares in the second row of Fig.~\ref{fig:L} to alignment would give a spurious divergence. Table~\ref{tab:far} gives $\im F^L_{\mathrm{zt}}\sim\pi/(4\gamma)$, whereas the mixed kernel vanishes at both collinear endpoints.
The two astrometric components coincide at exact alignment. At fixed noncollinear angle and positive distance ratio, Table~\ref{tab:far} gives $\Tg^L-\Yg^L\to-(1+2q)/6$. In this limit the great-circle component has the smaller real part for $\gamma<2\pi/3$ and the larger one for $\gamma>2\pi/3$. Taking $\gamma\downarrow0$ afterward gives a difference of $-1/2$. Section~\ref{sec:layerL} determines the angular scales on which these components separate and $|\Zt^L|$ peaks.

\subsubsection{Constraints across observables at right angles}
At right angles the longitudinal and vector kernels exhibit additional cancellations at arbitrary path lengths.
Equation~\eqref{eq:compact} gives $\Gamma^{\rm W}=\Gamma^V+2\Gamma^L$. From Eqs.~\eqref{eq:restC} and~\eqref{eq:WC}, $\Gamma^{\rm W}_{\mathrm{zz}}=qI_{VL}(q)$ with $I_{VL}(q)=\av{xyh_uh_v}$. At $q=0$ we have $M_{pp}=4I_{VL}(0)/(a_u a_v)$ and $\dd q/\dd\gamma=-1$. Thus
\begin{align}
 \Gamma^{\rm W}_{\mathrm{zz}}&=0,\qquad \Gamma^{\rm W}_{\mathrm{zt}}=-\ii a_u\Gamma^{\rm W}_{\mathrm{yy}},\label{eq:null}\\
 -\p_\gamma\Gamma^{\rm W}_{\mathrm{zz}}&=\ii a_v\Gamma^{\rm W}_{\mathrm{zt}}=a_u a_v\Gamma^{\rm W}_{\mathrm{yy}}=I_{VL}(0).
 \label{eq:rightder}
\end{align}
At right angles, matching colors and columns in the top rows of Figs.~\ref{fig:V} and~\ref{fig:L} gives $\Zg^V=-2\Zg^L$. The symmetric logarithmic scale in Fig.~\ref{fig:L} precludes reading this ratio from the plot heights. The relation constrains the geometric kernels alone, leaving the spectral weights free. Setting $e_v=e_u^\sharp$ gives $I_{VL}(0)=1-e_u-e_v+\WZ-\mathcal K_0$. At right angles $R^2=a_u^2+a_v^2$ and $(R-\Delta)(R+\Delta)=2{a_u}{a_v}$, so $R-\Delta\ge a_{\min}$. As both sources recede, the four logarithms in Eq.~\eqref{eq:Kfour} combine to $\ln 2$ and the sign terms cancel. Thus $I_{VL}(0)\to1-\ln2$ even when the distance ratio varies.

\begin{figure*}[p]
\centering\includegraphics[width=413.5bp]{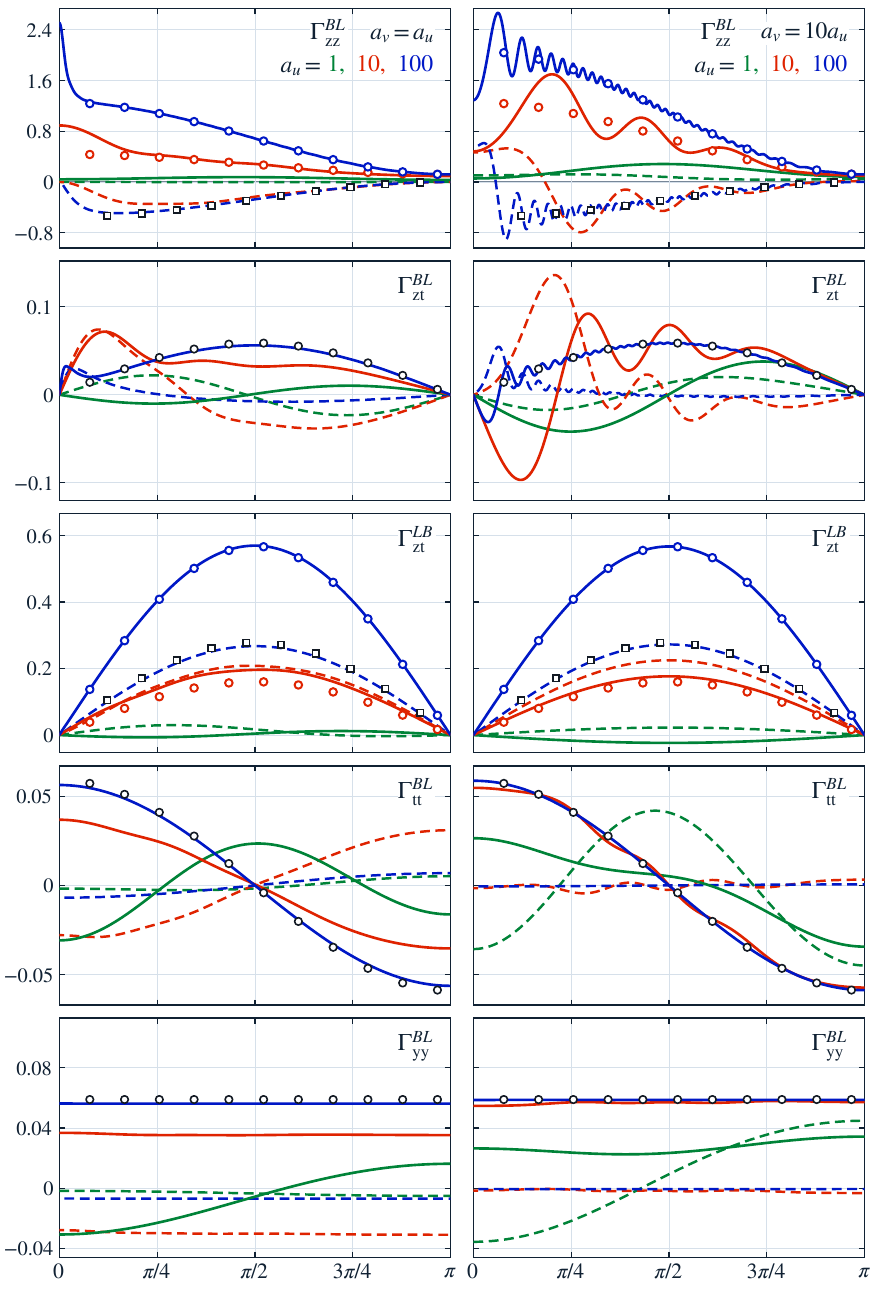}
\caption{Ordered scalar correlations. Colors and line styles follow Fig.~\ref{fig:T}. At fixed color only $a_v$ changes, from $a_u$ (left) to $10a_u$ (right). Rows 2 and 3 keep redshift first but exchange $B,L$ on different vertical scales. In rows 1 and 3 open red and blue circles give the corresponding asymptotic real parts and open black squares the shared imaginary part. Open black circles elsewhere give the distance-independent real limits.}\label{fig:ordered}
\end{figure*}

\subsection{Ordered breathing--longitudinal cross correlations}
\subsubsection{Which endpoint carries the longitudinal projection?}\label{sec:ordered}
The right-angle constraint relates the vector kernels to those with longitudinal projections at both endpoints. Replacing one projection by the breathing mode leaves a directional denominator only on the longitudinal path. Accordingly, the exponential integrals in Table~\ref{tab:lookup} enter $BL$ only through $\MI,Q$ and $LB$ only through $\LI,Q^\sharp$.

For like components, Eq.~\eqref{eq:swap} gives $\Gamma^{LB}_{oo}(a_u,a_v)=[\Gamma^{BL}_{oo}(a_v,a_u)]^*$, so Fig.~\ref{fig:ordered} shows only $BL$ in those rows. For mixed kernels, $\Zt^{LB}(a_u,a_v)=-[\Gamma_{\mathrm{tz}}^{BL}(a_v,a_u)]^*$ also interchanges the observables. Keeping redshift on the first path requires both $\mathrm{zt}$ kernels.
Compare like colors in rows two and three of either column of Fig.~\ref{fig:ordered}. In $BL$ the breathing redshift is bounded, and the longitudinal deflection grows at most as $W^{-1/2}$, which is integrable. In $LB$ the $U^{-1}$ weight of the longitudinal redshift produces logarithmic growth with $a_u$. At right angles this term and the asymptotic imaginary part persist in $LB$, while both vanish in the purely longitudinal mixed kernel.

For fixed noncollinear separation and positive distance ratio, both orderings have the same mixed coefficient $-s/(4\sqrt2\,r)$ in Eq.~\eqref{eq:logD}. Thus
\begin{equation}
 \Zt^A-F^A_{\mathrm{zt}}=-\frac{\ii s\ln a_u}{4\sqrt2\,a_v}
 +O_{\gamma,r}(a_u^{-1}),\quad A=BL,LB.
 \label{eq:ordlog}
\end{equation}
These decaying terms add in $\Gamma_{R,\mathrm{zt}}$ and cancel in $\Gamma_{I,\mathrm{zt}}$. By Eq.~\eqref{eq:complex} and Table~\ref{tab:far}, the coefficient of $C_I$ in the real part $\re(\mathcal C_{\mathrm{zt},uv}/s)$ of the reduced two-sided cross spectrum satisfies
\[
 \re(\Gamma_{I,\mathrm{zt}}/s)=\frac{\pi}{8\sqrt2}+O_{\gamma,r}(a_u^{-1}).
\]
This limit changes when the sight lines approach alignment as the sources recede (Sec.~\ref{sec:pair}).

Consider the first three rows of Fig.~\ref{fig:ordered}. By Table~\ref{tab:far} and $\Lambda_{b_i}-\Lambda_{a_i}=\ln(b_i/a_i)$, changing $(a_u,a_v)$ to $(b_u,b_v)$ shifts the asymptotic kernels, in row order, by
\[
 \frac1{4\sqrt2}\big((1+q)\ln(b_v/a_v),\,0,\,s\ln(b_u/a_u)\big).
\]
At fixed color, moving from left to right increases only the first asymptotic real part. Within one column, moving from red to blue increases both the first and third. In the top right panel the imaginary part of the exact kernel at right angles changes from $0.0770$ on the green curve to $-0.4324$ on the red one.

Exchanging only the path lengths requires a separate calculation. At right angles, subtracting the values for $(100,10)$ from those for $(10,100)$ gives real-part differences of $0.3759,0.0474,-0.4349$ in the first three rows. The asymptotic predictions are $0.4070,0,-0.4070$.
Although the leading term in row two is independent of distance, the nearer longitudinal astrometric source can retain a phase after the exchange. To isolate this contribution, first let only the redshift source recede. Set $e_v=\e^{\ii a_v}j_0(a_v)$ and $\Jv=\e^{\ii a_v}J_1(a_v)$. As $a_u\to\infty$, uniformly for $a_v>0$ and $0\le\gamma\le\pi$,
\begin{align}
 \Zt^{BL}&=s\mathcal A_{BL}(a_v)+O(a_u^{-1/2}),\nonumber\\
 (\Tg^{BL},\Yg^{BL})&=(q,1)\mathcal A_{BL}(a_v)+O(a_u^{-1}),\nonumber\\
 2\sqrt2\,\mathcal A_{BL}(a_v)&=\frac16+\frac{5/6-\MI-e_v/2-\Jv}{\beta}.
 \label{eq:oneBL}
\end{align}
See Appendix~\ref{app:oneBL} for the proof. The same function $g_{BL}$ that enters the aligned interference difference in Eq.~\eqref{eq:g} fixes the imaginary part through $-2a_v\im\mathcal A_{BL}(a_v)=g_{BL}(a_v)$. At fixed $a_v$ and right angles, $\Zt^{BL}$ and $\Yg^{BL}$ approach the same complex amplitude, while $\Tg^{BL}$ tends to zero. For $(100,10)$ we find $\Zt^{BL}\simeq0.03194-0.03356\ii$, compared with $\mathcal A_{BL}(10)\simeq0.03193-0.03349\ii$. Subsequently letting $a_v\to\infty$ and using $\MI=\Lambda_{a_v}^*/2+O(a_v^{-1})$ gives $\mathcal A_{BL}=1/(12\sqrt2)-\ii\ln a_v/(4\sqrt2\,a_v)+O(a_v^{-1})$. Substituting $a_v=ra_u$ reproduces the logarithmic term in Eq.~\eqref{eq:ordlog}. The error in Eq.~\eqref{eq:oneBL} is too large to replace the fixed-ratio expansion, however, and uniformity may be lost on dividing by $s$.
The bottom two rows on the left of Fig.~\ref{fig:ordered} show that for $a_u=a_v=1$, $\re\Tg^{BL}$ changes sign on either side of $\pi/2$, and $\re\Yg^{BL}$ changes sign at an obtuse angle. Their leading short-path terms in Eq.~\eqref{eq:short} are proportional to $1-2q^2$ and $-q$, respectively, whereas the distant-source limits are proportional to $q$ and $1$.

At equal distances $\Gamma_{I,oo}=-2\im\Gamma^{BL}_{oo}$. For the aligned red curves on the left, $\im\Tg^{BL}\simeq-0.02788$, so the coefficient of $C_I$ in the real part of the two-sided astrometric cross spectrum $\mathcal C_{\mathrm{tt},uv}$ is approximately $0.05576$. The same pair has $\Gamma_{I,\mathrm{zz}}=0$. Whether interference can cancel the leading low-frequency astrometric signal from the scalar autospectra depends on the scalar spectral matrix.

\subsubsection{Scalar coherence and low-frequency astrometric cancellation}
To separate the frequency dependence of the responses from the spectral shape, suppose $\boldsymbol S_h(f)=\mathcal P(f)\boldsymbol S_0$ for a nonzero constant matrix $\boldsymbol S_0$. Wherever $\mathcal P(f)>0$ we divide the spectral weights and cross spectra by $\mathcal P(f)$ and retain the same notation. Denote the sum of the two auto-spectrum contributions and the interference terms in Eq.~\eqref{eq:complex} by $\mathcal C^{\rm sc}$. Equation~\eqref{eq:short} gives
\[
 \begin{pmatrix}\mathcal C^{\rm sc}_{\mathrm{tt}}\\ \mathcal C^{\rm sc}_{\mathrm{yy}}\end{pmatrix}
 =\frac{d_{\rm sc}}8\begin{pmatrix}2q^2-1\\ q\end{pmatrix}
 [1+\ii(a_v-a_u)]+O(\epsilon^2).
\]
With $\bm v_0=(1,-\sqrt2)^{\mathsf T}$, Eq.~\eqref{eq:scalar-detail} implies
\begin{align}
 \tfrac{15}2 d_{\rm sc}
 &=\bm v_0^{\mathsf T}\boldsymbol S_h\bm v_0
 = S_h^{BB}+2S_h^{LL}-2\sqrt2\,C_R\nonumber\\
 &\ge\left(\sqrt{S_h^{BB}}-\sqrt{2S_h^{LL}}\right)^2 .
 \label{eq:dsc}
\end{align}
The angular factors have no common zero. Thus both zeroth-order terms vanish at any given angle if and only if $d_{\rm sc}=0$. Since $\boldsymbol S_h\succeq0$, this is equivalent to $\boldsymbol S_h\bm v_0=0$, i.e., $S_h^{BB}=2S_h^{LL}$, $C_R=\sqrt2S_h^{LL}$, and $C_I=0$. Cancellation then holds at every angle. The scalar spectral increments must satisfy $\tilde h_B=\sqrt2\,\tilde h_L$ in mean square. Unit coherence alone is insufficient.

In this case the local tangential projection of $e^J=\bm1$ vanishes and $\mathcal C^{\rm sc}=S_h^{BB}\Gamma^{JJ}$. Equation~\eqref{eq:raytable} gives $Z=\ii a_u/2+a_u^2U/4+O(a_u^3)$ and $A_{\bm l}=\zeta_{\bm l}[\ii a_u/4+O(a_u^2)]$. Since $\av{\zeta_{\mathrm t,v}F(y)}=0$, all direction-independent terms of $Z$ drop out of the mixed kernel. Using $\av{x\zeta_{\mathrm t,v}}=-s/3$ and the second moments of the sphere gives
\begin{align}
 \Gamma_{\mathrm{zz}}^{JJ}&=D/4=a_u a_v/4+O(a_u a_v\epsilon),\nonumber\\
 \Gamma_{\mathrm{zt}}^{JJ}&=\ii a_u^2 a_v s/48+O(a_u^2 a_v\epsilon),\nonumber\\
 (\Gamma_{\mathrm{tt}}^{JJ},\Gamma_{\mathrm{yy}}^{JJ})&=a_u a_v(q,1)/48+O(a_u a_v\epsilon).
 \label{eq:coh}
\end{align}

With the same autospectra but $C_{BL}=0$, normalizing by $S_h^{BB}$ gives $\Gamma^{\rm inc}=\Gamma^B+\Gamma^L/2$. By Eq.~\eqref{eq:short}, $\Yg^{\rm inc}\to q/30$. For $q\ne0$ the in-phase combination at the required amplitude ratio thus shifts the leading order of $\mathrm{yy}$ from $f^0$ to $f^2$. At right angles $\Tg^{\rm inc}\to-1/30$, while even the quadratic term of $\Tg^{JJ}$ vanishes.
At this angle $\tf_u=\vv$, $\tf_v=-\uu$, and $\Tg^{JJ}=-\av{xyK_{a_u}K_{a_v}^*}/4$. Independent reflections in $x$ and $y$ select only the odd parts of $K_{a_u}$ and $K_{a_v}^*$. By Eq.~\eqref{eq:path}, the $x$ derivative of the remainder in the quadratic expansion of $K_{a_u}(1+x)$ is $O(a_u^3)$. Its odd part is therefore $a_u^2x/6+O(a_u^3|x|)$. The corresponding expansion on the second path and $\av{x^2y^2}=1/15$ yield $\Tg^{JJ}=-a_u^2a_v^2[1+O(\epsilon)]/2160$, raising the leading order to $f^4$.

This cancellation requires a specific spectral matrix. For collinear sight lines, geometry alone enforces equality of the two ordered timing kernels.

\subsubsection{Sign changes of the ordered timing kernels and the aligned limit}\label{sec:timing}
Write $X=\Zg^{BL}(a_u,a_v;q)$ and $X_{\rm rev}=\Zg^{BL}(a_v,a_u;q)$. By Eq.~\eqref{eq:swap}, reversing only the polarization order gives $X_{\rm rev}^*$, whereas exchanging only the path lengths gives $X_{\rm rev}$. The changes in the real part agree exactly,
\[
 \re(\Zg^{BL}-\Zg^{LB})=\re(X-X_{\rm rev})
 =\im\Gamma_{I,\mathrm{zz}} .
\]
The imaginary-part differences are $\im X+\im X_{\rm rev}$ and $\im X-\im X_{\rm rev}$, respectively. Thus the distant-source difference under path exchange does not directly give the imaginary part of the polarization-order difference.

By Eq.~\eqref{eq:weights}, $N_{BL}-N_{LB}=\sqrt2(y^2-x^2)$. Define
\begin{equation}
\begin{aligned}
 \Delta_{\mathrm z}&=2\sqrt2\,(\Zg^{BL}-\Zg^{LB})\\
 &=\av{(y^2-x^2)h_u h_v}.
\end{aligned}
 \label{eq:ordDiff}
\end{equation}
For aligned or antipodal sight lines, $x^2=y^2$ and $\Delta_{\mathrm z}=0$. At fixed $0<\gamma<\pi$ and $r>0$, Table~\ref{tab:far} and Theorem~\ref{th:far} yield
\begin{equation}
 \Delta_{\mathrm z}=\frac{1+q}2(\ln r-\ii\pi)
 +O_{\gamma,r}(a_u^{-1}),\quad a_u\to\infty .
 \label{eq:ordfar}
\end{equation}
The common $\ln a_u$ cancels, but the real part still records which distance carries the longitudinal projection~\cite{MassPaper}. Conjugation makes the imaginary contributions add, leaving a finite imaginary part even at equal distances.

\begin{proposition}[Sign changes at fixed distances]\label{prop:sign}
Fix $0<\gamma<\pi$ and two unequal positive source distances. As the frequency increases from zero to infinity, $\re(\Zg^{BL}-\Zg^{LB})$ changes sign at least once. The imaginary part of the ordered timing kernel with the longitudinal projection on the more distant source also changes sign at least once.
\end{proposition}
\begin{proof}
At finite distances Eq.~\eqref{eq:path} admits a uniform expansion over the sky, and frequency reversal conjugates the kernel. Let $A_-=y^2-x^2$. Exchange symmetry and fourth moments on the sphere give
$\av{A_-}=\av{A_-UW}=0$ and $\av{A_-U^2}=-\av{A_-W^2}=-2S/15$. Expanding $h_uh_v$ in Eq.~\eqref{eq:ordDiff} through fourth order and using the odd parity of the imaginary part in Eq.~\eqref{eq:short} yields
\[
\begin{aligned}
 \re\Delta_{\mathrm z}&=a_u a_v(a_u^2-a_v^2)S/45+O(\epsilon^6),\\
 \im\Zg^{A}&=\tfrac{\sqrt2(2-q^2)}{60}a_u a_v\delta+O(\epsilon^5)
 \quad (A=BL,LB).
\end{aligned}
\]
The first expression has the opposite sign to the real part in Eq.~\eqref{eq:ordfar}. In the second take $BL$ for $r>1$ and $LB$ for $r<1$. The respective signs oppose those of $\mp\pi(1+q)/(8\sqrt2)$ in Table~\ref{tab:far}. The result follows by continuity.
\end{proof}
The imaginary sign reversal at right angles in the top right panel of Fig.~\ref{fig:ordered} illustrates the second statement. The two reversals concern different geometric quantities. Their zeros need not coincide, and neither implies a sign change in the total cross spectrum.

Equation~\eqref{eq:ordfar} also shows that taking the distant-source limit before $\gamma\downarrow0$ gives $\Delta_{\mathrm z}\to\ln r-\ii\pi$, whereas exact alignment gives zero. We next separate the angular scales of the emission phases and the longitudinal response. Section~\ref{sec:pair} connects the two limits.

\endgroup
\begingroup
\setlength{\abovedisplayskip}{5pt plus 1.5pt minus 2pt}
\setlength{\belowdisplayskip}{5pt plus 1.5pt minus 2pt}
\setlength{\belowdisplayshortskip}{4pt plus 2pt minus 1pt}
\section{Coherence and collinear limits for distant sources}\label{sec:layer}
Table~\ref{tab:far} assumes a fixed angular separation. As the two sight lines approach each other with increasing distance, the emission phases oscillate and the longitudinal response grows on different angular scales. The phase difference is $a_vW-a_uU=\delta+\nn\cdot(a_v\vv-a_u\uu)$. Writing the spatial separation as $d_{uv}=|L_v\vv-L_u\uu|$, we have
\begin{equation}
 R=\frac{2\pi f d_{uv}}c=\sqrt{\delta^2+h_\perp^2},\qquad
 h_\perp=2\sqrt{a_u a_v}\sin(\gamma/2).
 \label{eq:rad}
\end{equation}
Across the sky the phase difference spans $[\delta-R,\delta+R]$. Let $a_u\to\infty$. At fixed $\delta$, $r\to1$ and the two emission terms can remain coherent if $h_\perp$ stays bounded. At fixed $r\ne1$, $R\ge|\delta|=a_u|r-1|\to\infty$. We must then examine the phase variation over the regions of strongest response.

In Eq.~\eqref{eq:arg}, $\tau=a_u(1-q)$ and $\nu=a_u(1+q)$ measure the phase variation near alignment and antialignment, respectively. At equal distances and small angles, $R\simeq a_u\gamma$ and $\tau\simeq a_u\gamma^2/2$. For $a_u^{-1}\ll\gamma\ll a_u^{-1/2}$, the phase difference oscillates rapidly across the sky while the two regions of enhanced longitudinal response still overlap~\cite{MassPaper}. We separate these effects and examine their signatures in normalized correlations and astrometric differences.

\subsection{Coherence between emission terms for tensor and breathing modes}\label{sec:blocal}
\subsubsection{Slopes at alignment and the astrometric breathing response}\label{sec:local}
Extend the separation to a signed angle along the great circle. For fixed $a_u,a_v$, rotation about $\uu$ by $\pi$ maps $\gamma$ to $-\gamma$ and reverses the tangent frames relative to the chosen convention. By smoothness in Eq.~\eqref{eq:path}, diagonal kernels are even and mixed kernels odd. Thus $\Gamma^A_{oo}=H^A_{oo}+O_{a_u,a_v}(\gamma^2)$ and
\begin{equation}
 \widehat\Gamma_{\mathrm{zt}}^A=D_{\mathrm{zt}}^A+O_{a_u,a_v}(\gamma^2),\quad
 D_{\mathrm{zt}}^A=\left.\partial_\gamma\Zt^A\right|_{\gamma=0}.
 \label{eq:local}
\end{equation}
The remainders depend on both distances.
For the breathing mode we can isolate the product of the two emission terms. First set $a_v=a_u$, so that $R=2{a_u}\sin(\gamma/2)$. Equation~\eqref{eq:By} gives
\begin{align}
 \Yg^B(a_u,a_u;1)-\Yg^B(a_u,a_u;q)&=\frac{1/3-J_1(R)}{4a_u^2},\nonumber\\
 4a_u^2(\Tg^B-q\Yg^B)&=-\left(1-\frac{R^2}{4a_u^2}\right)j_2(R).
 \label{eq:bscale}
\end{align}
Since $J_1(R)=1/3-R^2/30+O(R^4)$ and $|J_1|\le1/3$, the difference in the first line vanishes uniformly in angle in the distant-source limit, yet its quadratic term at alignment is $\gamma^2/120$ (Sec.~\ref{sec:power}). At fixed $R$ the second line approaches $-j_2(R)$.
\subsubsection{Radial separation and the phase of the mixed correlation}
Can these corrections survive at unequal distances? Motivated by the coherence of nearby pulsar pairs~\cite{MS,ZLS}, we fix $\delta$ and $h_\perp>0$ and take $a_u\to\infty$. Then $r\to1$ and $\gamma\to0$ while $R$ remains finite. Define
\begin{align}
 P_\perp&=\e^{\ii\delta}\big[j_0(R)+(1-2\ii\delta)J_1(R)
                 -\delta^2J_2(R)\big],\nonumber\\
 D_\perp&=\e^{\ii\delta}\big[J_1(R)-\ii\delta J_2(R)\big].
\end{align}
The sky average in Appendix~\ref{app:trans} gives the first line below. The second follows from Eq.~\eqref{eq:slope} below with $d\ell\to0$.
\begin{align}
 \Zg^T&\to\tfrac16+P_\perp/8,&
 \Zg^B&\to\tfrac13+P_\perp/4,\nonumber\\
 \widehat\Gamma_{\mathrm{zt}}^T&\to\tfrac16+D_\perp/8,&
 \widehat\Gamma_{\mathrm{zt}}^B&\to\tfrac1{12}+D_\perp/4.
 \label{eq:pair-detail}
\end{align}
The constant terms arise at reception and $P_\perp,D_\perp$ from the two emission terms. Reversing the sign of $\delta$ preserves $R$ and conjugates all four limits. Pairs with the same spatial separation can thus have different phases. Figure~\ref{fig:radial}(a) isolates the real and imaginary parts of $D_\perp$ at fixed $h_\perp$. The mixed kernel itself still vanishes with $s$.

Along this path both astrometric components approach $1/12$ for either polarization. Angular derivatives taken before the limit can retain phase information~\cite{OC}. Applying the double-curl relation~\eqref{eq:curl} at finite distances recovers the tensor timing limit in Eq.~\eqref{eq:pair-detail}. For the breathing mode, $a_u a_vS=h_\perp^2\cos^2(\gamma/2)$ and Eq.~\eqref{eq:By} give $4{a_u}{a_v}(\Tg^B-q\Yg^B)\to-h_\perp^2\e^{\ii\delta}J_2(R)$, generalizing Eq.~\eqref{eq:bscale}.

Each breathing correction in Eq.~\eqref{eq:pair-detail} is twice its tensor counterpart. This suggests a linear combination whose uniform limit we establish directly from the exact kernels, independently of the mixed limit in Eq.~\eqref{eq:pair-detail}. Figure~\ref{fig:radial}(b) illustrates the case $r=2$.

\begin{proposition}[Uniform angular limit for tensor and breathing kernels]\label{prop:tbuniform}
For $-1<q<1$ define
\begin{align}
 \Delta_{\mathrm{zz}}^{TB}&=\frac{\Zg^B-2\Zg^T}{1+q},\nonumber\\
 \widehat\Delta_{\mathrm{zt}}^{TB}&=2\widehat\Gamma_{\mathrm{zt}}^T-\widehat\Gamma_{\mathrm{zt}}^B .
 \label{eq:tbdefs}
\end{align}
As $a_u,a_v$ tend to infinity with arbitrary distance ratio, uniformly over this angular range,
\begin{equation}
 \boxed{\Delta_{\mathrm{zz}}^{TB}+\widehat\Delta_{\mathrm{zt}}^{TB}\ \longrightarrow\ \tfrac14 .}
 \label{eq:tbuniform}
\end{equation}
\end{proposition}
\begin{proof}
Set $L_{TB}=d\ell/[2(1+q)]$. By Eq.~\eqref{eq:tbounds} in Appendix~\ref{app:tbuniform} the two terms differ from $L_{TB}$ and $1/4-L_{TB}$, respectively, by $O(a_u^{-1}+(1+\ln a_v)/a_v)$ with a constant independent of $q$. Adding proves the claim.
\end{proof}
Here $TB$ denotes only a linear combination of kernels. Table~\ref{tab:far} gives both leading terms at fixed angles. As both distances diverge with $q\to1,-1$, respectively, $L_{TB}\to0,1/2$ and hence $\widehat\Delta_{\mathrm{zt}}^{TB}\to1/4,-1/4$. At exact collinearity the original mixed kernels vanish.

\subsubsection{Uniform approximation of the reduced mixed kernels and slopes at alignment}
The exact breathing kernel and the preceding combination isolate the coherent term in each reduced mixed kernel.

\begin{corollary}[Reduced tensor and breathing mixed kernels]\label{cor:slope}
For $a_u,a_v\ge1$ and $0<\gamma<\pi$, evaluate $D_\perp$ at the actual $\delta,h_\perp$. Then
\begin{align}
 \widehat\Gamma_{\mathrm{zt}}^{B}
 &=\frac1{12}+\frac{D_\perp}{4}+\varepsilon_B,\nonumber\\
 \widehat\Gamma_{\mathrm{zt}}^{T}
 &=\frac16-\frac{d\ell}{4(1+q)}
   +\frac{D_\perp}{8}+\varepsilon_T .
 \label{eq:slope}
\end{align}
The remainders satisfy
\begin{align}
 4|\varepsilon_B|&\le 8/a_u+3/a_v,\nonumber\\
 2|\varepsilon_T|&\le |\varepsilon_B|+\frac1{a_u}+
 \frac{8+2|q|(1+\ln a_v)}{a_v} .
 \label{eq:slopebound}
\end{align}
Both formulas extend continuously to the collinear endpoints. At alignment replace $\widehat\Gamma^A_{\mathrm{zt}}$ by $D^A_{\mathrm{zt}}$ and set $d\ell=0$ and $R=|\delta|$.
\end{corollary}
See Appendix~\ref{app:tbuniform} for the proof.

Since $|\delta|\le R$ and $J_j(R)=O(R^{-j-1})$, $D_\perp=O(R^{-2})$ as $R\to\infty$. At alignment, $R=|\delta|$ and the correction can persist for fixed $\delta$.
At alignment and equal distances $D_\perp=1/3$, giving, in tensor and breathing order,
\begin{align}
 \lim_{a_u\to\infty}(D_{\mathrm{zt}}^T,D_{\mathrm{zt}}^B)(a_u,a_u)
 &=\left(\frac5{24},\frac16\right),\nonumber\\
 \lim_{\gamma\to0^+}\lim_{a_u\to\infty}
 (\widehat\Gamma_{\mathrm{zt}}^T,\widehat\Gamma_{\mathrm{zt}}^B)(a_u,a_u;q)
 &=\left(\frac16,\frac1{12}\right).
 \label{eq:order}
\end{align}
Taking the distant-source limit first thus underestimates the two slopes by $20\%$ and $50\%$, respectively. The factor $s$ suppresses the absolute error in the mixed kernel at small angles and can obscure the slope bias.

\subsection{Longitudinal enhancement near alignment}\label{sec:layerL}
The tensor and breathing coherence corrections decay with $R$. For the longitudinal mode a second angular scale governs the region opposite each sight line. By Eq.~\eqref{eq:scalar}, even for $a_u\gg1$ the emission phase matters wherever $a_uU\lesssim1$. If $\vartheta$ is the angle between $\nn$ and $-\uu$, then $U=1-\cos\vartheta\sim\vartheta^2/2$. The two regions of enhanced response thus have widths $O(a_u^{-1/2})$ and $O(a_v^{-1/2})$, respectively. At fixed $r\ne1$, $R\ge a_u|r-1|\to\infty$ but the regions can still overlap for $\gamma=O(a_u^{-1/2})$.

\subsubsection{Amplitude and phase at alignment}
Consider the astrometric kernels along and perpendicular to the great circle. Retain $a_{\min},a_{\max},\chi$ from the preceding section and write $Y(q)=\Yg^L$ and $T(q)=\Tg^L$. For fixed $r>0$, Appendix~\ref{app:cap}.1 gives, as $a_u\to\infty$,
\begin{align}
 Y(1)=T(1)={}&\frac{\ln(2a_{\min})+\eg-17/6+\phi(\chi)}4\nonumber\\
 &+\frac{\ii\pi(a_v-a_u)}{8a_{\max}}
     +O\!\left(\frac{1+\ln a_{\min}}{a_{\min}}\right),\label{eq:h}\\
 2\phi(\chi)={}&-\chi\ln\chi+\frac{(1-\chi)^2}{\chi}\ln(1-\chi).
\end{align}
We set $\phi(1)=0$. The shorter path determines the logarithm. For fixed $r\ne1$, the imaginary part tends to a nonzero constant that changes sign under endpoint exchange. Equation~\eqref{eq:phase-detail} relates this constant to the difference at alignment.

\begin{figure*}[t]
\centering\includegraphics[width=.904\textwidth]{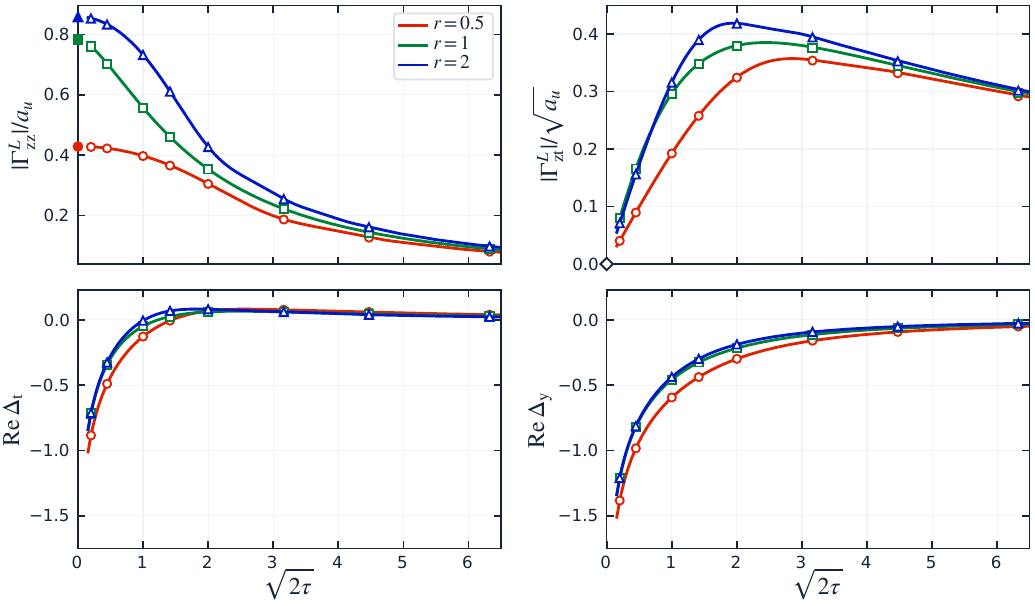}
\caption{Longitudinal enhancement near alignment. The abscissa $\sqrt{2\tau}=2\sqrt {a_u}\sin(\gamma/2)$ is approximately $\sqrt {a_u}\,\gamma$ at small angles. Curves show the leading terms of Eq.~\eqref{eq:layerz} and the corrections in Eq.~\eqref{eq:layera}. Circles, squares, and triangles show the exact results for $r=1/2,1,2$, respectively, at $a_u=10^4$. Top panels show the magnitudes of the two correlations involving redshift, divided by $a_u$ and $\sqrt {a_u}$, respectively. Filled symbols at upper left and diamonds at upper right indicate exact alignment. Bottom panels show the real parts of the astrometric corrections along and perpendicular to the great circle, respectively.}\label{fig:ll}
\end{figure*}
\subsubsection{Four limiting functions at fixed distance ratio}
To probe partial overlap we move away from alignment with $\tau$ finite and positive. Denote $Y_L,T_L$ in Table~\ref{tab:far} by $Y_\infty(q),T_\infty(q)$. We evaluate both the exact and distant-source kernels at $q=1-\tau/a_u$. For $z\in\mathbb R\setminus\{0\}$ define $\mathscr W$, and for $r\ne1$ also define
\begin{align}
 \mathscr W(z)&=\operatorname{Ci}(|z|)
  +\ii[\operatorname{Si}(z)-\tfrac\pi2\sgn z],\nonumber\\
 \lambda_r&=(1-r)/r,\quad z_*=\tau/\lambda_r,\quad
 \zeta_*=1-\e^{\ii z_*},\nonumber\\
 L_r(\tau)&=\e^{-\ii\tau}[\mathscr W(\tau)-\mathscr W(\tau/(1-r))],\nonumber\\
 M_r(\tau)&=L_{1/r}(r\tau)^*,\quad
 C_r=\eg+\ln(\tau\sqrt r)-\mathscr W(z_*).
 \label{eq:lc}
\end{align}
At $r=1$ set $\lambda_1=0$ and $\mathscr W(\pm\infty)=0$, giving $L_1=\e^{-\ii\tau}\mathscr W(\tau)$, $M_1=L_1^*$, and $C_1=\eg+\ln\tau$. In $C_r'=\zeta_*/\tau$ take $\zeta_*=1$. As $r\to1$, the product $\lambda_r\zeta_*$ tends continuously to zero. Below we abbreviate $L_r,M_r,C_r$ as $L,M,C$, respectively, and set
\begin{align}
 J&=2C-L-M,\quad I=J/(r\tau),\nonumber\\
 I'&=\frac{\ii(L-rM)-J/\tau}{r\tau} .\label{eq:li}
\end{align}
Primes denote differentiation with respect to $\tau$. Since $\mathscr W'(z)=\e^{\ii z}/z$ for $z\ne0$, we have $J'=\ii(L-rM)$, giving the second equality.
\begin{theorem}\label{th:layer}
For fixed $r,\tau>0$, as $a_u\to\infty$,
\begin{align}
 \Zg^L/a_u&=rI/4-\frac{\ln a_u}{a_u}+O_{r,\tau}(a_u^{-1}),\nonumber\\
 \Zt^L/\sqrt {a_u}&=\mathscr Z_r(\tau)-\frac{3\sqrt{2\tau}}8\frac{\ln a_u}{a_u}
 +O_{r,\tau}(a_u^{-1}),\label{eq:layerz}\\
 (Y-Y_\infty,T-T_\infty)&\longrightarrow(\Delta_{\mathrm y},\Delta_{\mathrm t}).\nonumber
\end{align}
Here the limiting mixed kernel is
\begin{equation}
 \mathscr Z_r(\tau)=\frac{C-\tfrac12\ln r+\ii\pi/2-L/r-\ii I}
 {2\sqrt{2\tau}} .
\end{equation}
The two astrometric corrections satisfy
\begin{align}
 4\tau\Delta_{\mathrm y}={}&\tau\mathscr W(z_*)+I
   -\frac{1+r}{2r}(\pi+\ii\ln r)\nonumber\\
  &-\ii\lambda_r(\zeta_*+C),\nonumber\\
 2(\Delta_{\mathrm y}+\Delta_{\mathrm t})={}&\mathscr W(z_*)-\ii\lambda_r\zeta_*/\tau+I'.
 \label{eq:layera}
\end{align}
\end{theorem}
See Appendix~\ref{app:cap}.2--\ref{app:cap}.4 for the proof. At fixed $r$ these estimates are uniform on compact subintervals of $\tau$ in the positive half-line. Both logarithmic coefficients are independent of the distance ratio, but the bounds do not directly cover paths on which $r$ approaches unity with increasing $a_u$. At equal distances the logarithmic coefficient in the timing kernel is $-2$ at exact alignment [Eq.~\eqref{eq:coincide}] and $-1$ at fixed positive $\tau$. The top panels of Fig.~\ref{fig:ll} show the scaled timing and mixed kernels. For equal distances, $I=2[\eg+\ln\tau-\re(\e^{-\ii\tau}\mathscr W(\tau))]/\tau$ is real and $\Delta_{\mathrm y}=(I-\pi)/(4\tau)$. Then $I(0)=\pi$, consistent with the leading timing term in Eq.~\eqref{eq:coincide}.

The common logarithm cancels in the difference of the two astrometric kernels. For fixed $r,\tau>0$, Eqs.~\eqref{eq:farshort} and~\eqref{eq:layera} give
\[
 T-Y\longrightarrow-\tfrac12+\Delta_{\mathrm t}-\Delta_{\mathrm y} .
\]
By Appendix~\ref{app:cap}.4, $\Delta_{\mathrm t}-\Delta_{\mathrm y}=2\tau\Delta_{\mathrm y}'\to1/2$ as $\tau\downarrow0$, canceling the fixed-angle contribution $-1/2$ and restoring axial symmetry. As $\tau\to\infty$ both corrections vanish and the difference approaches $-1/2$. The lower panels of Fig.~\ref{fig:ll} show the real parts of the corrections.

\subsubsection{Peak of the mixed kernel at nonzero separation}
Axial symmetry forces the mixed kernel to vanish at alignment. A small separation breaks the cancellation along the great circle while the two regions of enhanced response still overlap. This produces the off-axis peak in the top right panel of Fig.~\ref{fig:ll}. Fix $r>0$ and set $\mathscr Z_r(0)=0$. In terms of the scaled angle $h_\gamma=\sqrt {a_u}\,\gamma$, define $F(h_\gamma)=\mathscr Z_r(h_\gamma^2/2)$. Denote the set of maximizers of $|F|$ on $h_\gamma\ge0$ by $\mathcal H_r$. For any maximizer $\gamma_{a_u}$ of $|\Zt^L|$ on $[0,\pi]$,
\begin{align}
 \frac{\max_\gamma|\Zt^L|}{\sqrt {a_u}}
 &=\max_{\tau\ge0}|\mathscr Z_r(\tau)|+O_r((\ln a_u)/a_u),\nonumber\\
 \operatorname{dist}(\sqrt {a_u}\,\gamma_{a_u},\mathcal H_r)&\longrightarrow0 .
 \label{eq:max}
\end{align}
\begin{proof}
By Appendix~\ref{app:cap}.4, $F_{a_u}=\Zt^L/\sqrt{a_u}$ converges uniformly to $F$ on bounded intervals of scaled angle, and for $h_\gamma\ge1$ we have $|F_{a_u}|\lesssim_r(1+\ln h_\gamma)/h_\gamma$. Since $F(0)=0$ and $\mathscr Z_r(\tau)\sim\ln\tau/(2\sqrt{2\tau})$ as $\tau\to\infty$, the limiting peak height is positive. All maximizers eventually lie in a common compact subinterval of $(0,\infty)$ and their accumulation points belong to $\mathcal H_r$. On this interval $\tau=h_\gamma^2/2+O_r(a_u^{-1})$ and $\mathscr Z_r'$ is bounded. The uniform remainder in Eq.~\eqref{eq:layerz} then bounds the difference of the maxima.
\end{proof}

The peak occurs at angles of order $a_u^{-1/2}$ and grows as $\sqrt {a_u}$. At fixed noncollinear angles the mixed kernel of Table~\ref{tab:far} grows at most logarithmically. For equal distances numerical maximization of $|F|$ gives $h_\gamma\simeq2.44646$ and $|F|\simeq0.38514$. Equation~\eqref{eq:max} allows multiple maximizers. Normalization by the autocorrelations removes the growth [Eq.~\eqref{eq:rhoz}].

Closer to alignment the slope determines the profile. For fixed $r>0$, let $a_u\to\infty$ with $0<\gamma=o(a_u^{-1/2})$. Uniform convergence of the derivative in Appendix~\ref{app:norm} gives
\begin{align}
 \frac{\Zt^L}{a_u\gamma}&\to
 \frac{\pi}{8}\min(r,1/r)\nonumber\\
 &\quad+\frac{\ii}{8r}\big[r^2\ln r-(r^2-1)\ln|r-1|+r\big].
 \label{eq:Linner}
\end{align}
The right-hand side is continuous at $r=1$ and convergence is uniform near $r=1$. Thus for bounded $a_v-a_u$ and $a_u\gamma\to1$, $\Zt^L\to(\pi+\ii)/8$ independently of finite variations in the radial phase difference.

\subsubsection{Matching the fixed-angle and near-alignment approximations}
The fixed-angle expansion misses the mixed peak, and the near-alignment expansion loses accuracy at larger angles. To match them, we isolate their common part. Let $j$ index $\mathrm{zz},\mathrm{zt},\mathrm{tt},\mathrm{yy}$ and retain the fixed-angle functions $F_j^L$ of Table~\ref{tab:far}. The leading terms of Theorem~\ref{th:layer} define the small-angle approximation
\[
 \begin{aligned}
 \mathcal N_{\mathrm{zz}}&=a_urI/4,&\mathcal N_{\mathrm{zt}}&=\sqrt {a_u}\,\mathscr Z_r(\tau),\\
 \mathcal N_{\mathrm{tt}}&=F_{\mathrm{tt}}^L+\Delta_{\mathrm t},&
 \mathcal N_{\mathrm{yy}}&=F_{\mathrm{yy}}^L+\Delta_{\mathrm y} .
 \end{aligned}
\]
For the common leading terms $\mathcal O_j$ take
\begin{align}
 D_0&=\eg+\ln\tau+\ii\pi/2,\nonumber\\
 \mathcal O_{\mathrm{zz}}&=\frac {a_u}{2\tau}(\eg+\ln(\tau\sqrt r)),\qquad
 \mathcal O_{\mathrm{zt}}=\frac{\sqrt {a_u}\,D_0}{2\sqrt{2\tau}},\nonumber\\
 \mathcal O_{\mathrm{tt}}&=F_{\mathrm{tt}}^L,\qquad \mathcal O_{\mathrm{yy}}=F_{\mathrm{yy}}^L.
\end{align}
Subtracting the common part to avoid double counting gives
\begin{equation}
 \boxed{\mathcal M_j=\mathcal N_j+F_j^L-\mathcal O_j.}\label{eq:match}
\end{equation}
Write $c_{1/2}=\cos(\gamma/2)$. Using $\Lambda_{a_u}-\ell=D_0$ and $s=\sqrt{2d}\,c_{1/2}$ gives
\begin{align}
 F_{\mathrm{zz}}^L-\mathcal O_{\mathrm{zz}}&=\tfrac12+\tfrac76q-\tfrac{1+q}4(\Lambda_{a_u}+\Lambda_{a_v}^*),\nonumber\\
 F_{\mathrm{zt}}^L-\mathcal O_{\mathrm{zt}}&=\frac{\tan(\gamma/2)}4\left[-(2+q)\Lambda_{a_u}\right.\nonumber\\
 &\left.\hspace{11mm}+\frac53(1+q)+\frac{D_0}{1+c_{1/2}}\right].
\end{align}
These expressions avoid subtracting large terms when evaluating $\mathcal M_j$ at small angles.
\begin{proposition}
Fix $r>0$ and let $a_u\to\infty$. At fixed $\tau>0$ the matched expressions also capture the subleading logarithms in both components involving redshift,
\[
 \Zg^L-\mathcal M_{\mathrm{zz}}=O_{r,\tau}(1),\qquad
 \Zt^L-\mathcal M_{\mathrm{zt}}=O_{r,\tau}(a_u^{-1/2}).
\]
Both astrometric errors are $o(1)$. At fixed $0<\gamma<\pi$, in the order $\mathrm{zz},\mathrm{zt},\mathrm{tt},\mathrm{yy}$,
\begin{align}
 \Gamma_j^L-\mathcal M_j&=\frac{\ii\ln a_u}{a_u}C_{\mathcal M,j}+O_{\gamma,r}(a_u^{-1}),\label{eq:logM}\\
 \bm C_{\mathcal M}&=\left(0,\frac{s+[{\sqrt{2d}(1+c_{1/2})}]^{-1}}{2r},
 \frac{\lambda_r q}4,\frac{\lambda_r}4\right).\nonumber
\end{align}
\end{proposition}
\begin{proof}
At fixed $\tau>0$, substitution of $\tan(\gamma/2)=\sqrt{\tau/(2a_u-\tau)}$ in the two differences above gives precisely the subleading logarithms in Eq.~\eqref{eq:layerz}. Both astrometric components satisfy $\mathcal M_j=\mathcal N_j$ identically.

As $\tau\to\infty$, the estimate $\mathscr W(z)=O(1/|z|)$ for $|z|\to\infty$ yields $L,M=O_r(\tau^{-1})$ and $C=\eg+\ln(\tau\sqrt r)+O_r(\tau^{-1})$. By Eqs.~\eqref{eq:li} and~\eqref{eq:layera} the first two entries of $\mathcal N-\mathcal O$ are $O_r(a_u/\tau^2)$ and $O_r(\sqrt{a_u}\ln\tau/\tau^{3/2})$, respectively, and the last two are $O_r(\ln\tau/\tau)$. At fixed angles the logarithms arise only from $-\ii I$ and the terms $\ii\lambda_r C/(4\tau)$ with opposite signs in the two astrometric corrections. Thus
\[
\begin{aligned}
 (\mathcal M_j-F_j^L)_j
 &=\frac{\ii\ln a_u}{a_ud}\left(0,-\frac{1}{r\sqrt{2d}},\frac{\lambda_r}4,-\frac{\lambda_r}4\right)\\
 &\quad+O_{\gamma,r}(a_u^{-1}).
\end{aligned}
\]
Subtracting this from Eq.~\eqref{eq:logD} yields Eq.~\eqref{eq:logM}. For $1\ll\tau\ll a_u/\ln a_u$, the first two components have relative differences $(F^L-\mathcal O)/\mathcal O$ and $(\mathcal N-\mathcal O)/\mathcal O$ of orders $O_r(\tau\ln a_u/(a_u\ln\tau))$ and $O_r(1/\tau)$, respectively, both vanishing. The common astrometric terms diverge and their corrections vanish.
\end{proof}
Comparing Eqs.~\eqref{eq:logD} and~\eqref{eq:logM} as $d\downarrow0$, matching reduces the logarithmic coefficient in the mixed remainder from $O_r(d^{-3/2})$ to $O_r(d^{-1/2})$. The corresponding astrometric coefficients at unequal distances fall from $O_r(d^{-1})$ to bounded values. This fixed-angle comparison does not establish uniform accuracy along variable-angle paths. Appendix~\ref{app:diff} bounds the absolute astrometric errors when $\gamma\to0$ and $\tau\to\infty$. Section~\ref{sec:test} examines the range of validity at finite distances.
\subsection{Radial dependence of vector and ordered scalar correlations}\label{sec:pair}
Tensor and breathing coherence corrections depend on $R,\delta$, and longitudinal overlap depends on $\tau$. For vector and ordered scalar kernels, the growth rate of the radial phase difference affects the logarithmic coefficients even as $R\to\infty$.

\subsubsection{Logarithmic coefficients}
As $a_u\to\infty$ let $p$ and $\lambda_\parallel$ describe the decrease of angular separation and the growth of the radial phase difference, respectively. Take
\begin{align}
 \gamma&=C_\gamma a_u^{-p},\quad C_\gamma>0,\quad p>0,\nonumber\\
 1+|\delta|&\asymp a_u^{\lambda_\parallel},\qquad 0\le\lambda_\parallel\le1,
 \label{eq:pdef}
\end{align}
where $r=a_v/a_u$ stays in a compact subinterval of $(0,\infty)$, and $\asymp$ means that the ratio is bounded above and away from zero. Fixed $\delta$ gives $\lambda_\parallel=0$ and fixed $r\ne1$ gives $\lambda_\parallel=1$. Define
\begin{equation}
 m_p=\min(p,1-\lambda_\parallel/2),\qquad
 w_p=\max(m_p-1/2,0).
\end{equation}
\par\smallskip\noindent\begin{minipage}{\linewidth}\localtabletype
\centering
\caption{Coefficients of $\ln a_u$ for timing and reduced mixed kernels near alignment. The first endpoint in $\mathrm{zt}$ measures redshift.}\label{tab:log}
\begin{tabular}{@{}ccc@{}}\toprule
 $A$ & $\Zg^A$ & $\Zt^A/s$\\\midrule
 $V$ & $2m_p$ & $m_p$\\
 $BL$ & $(1+2w_p)/(2\sqrt2)$ & $w_p/\sqrt2$\\
 $LB$ & $(1+2w_p)/(2\sqrt2)$ & $1/(4\sqrt2)$\\\bottomrule
\end{tabular}
\end{minipage}\par\smallskip
\begin{theorem}\label{th:log}
Under these conditions Table~\ref{tab:log} gives the coefficients of $\ln a_u$. The remainder after subtracting each logarithm is $O(1)$.
\end{theorem}
\begin{proof}
Using $R\ge|\delta|$, $R^2-\delta^2=2a_ua_vd$, and $k_+k_-=-a_u^2S$, substitute $\hE(z)=-\ln(1+|z|)+O(1)$ into Eqs.~\eqref{eq:Kfour} and~\eqref{eq:QD} to obtain
\begin{align}
 \mathcal K_0&=\ln\frac{a_u a_v}{1+2R+2{a_u}{a_v} d}+O(1),\nonumber\\
 2Q&=\e^{-\ii\tau}\ln\frac{1+2R+a_u^2 S}{a_u(1+\tau)}+O(1).
 \label{eq:log}
\end{align}
Since $d\sim C_\gamma^2a_u^{-2p}/2$ and $a_u^2S\asymp a_u a_vd$,
\[
\begin{aligned}
 1+R+a_u a_vd&\asymp 1+|\delta|+a_u a_vd
          \asymp a_u^{2-2m_p},\\
 a_u(1+\tau)&\asymp a_u^{\max(1,2-2p)} .
\end{aligned}
\]
Thus $\mathcal K_0=2m_p\ln a_u+O(1)$ and the logarithm in the second line of Eq.~\eqref{eq:log} is $-2w_p\ln a_u+O(1)$. If $w_p>0$ then $p>1/2$ and $\lambda_\parallel<1$, so $(\tau+|r-1|)\ln a_u=o(1)$. Hence whether or not $w_p$ vanishes,
\[
 Q=-w_p\ln a_u+O(1),\qquad Q^\sharp=-w_p\ln a_u+O(1).
\]
Combining $d\ln a_u=o(1)$ with the decomposition and remainder estimates in Appendix~\ref{app:peel} gives Table~\ref{tab:log}.
\end{proof}

For $V$ with $p=1$, the paths $a_v=a_u+1$, $a_v=a_u+\sqrt {a_u}$, and $a_v=2{a_u}$ give logarithmic coefficients $2,3/2,1$, respectively, for $\Zg^V$. On the last two paths $R\to\infty$, yet faster growth of the radial phase difference reduces the coefficient. Exchanging $B,L$ leaves the timing coefficient unchanged but can alter the reduced mixed coefficient. In particular, for fixed $r\ne1$ and any $p>0$ we have $w_p=0$. Then $\widehat\Gamma^{BL}_{\mathrm{zt}}$ stays bounded while $\widehat\Gamma^{LB}_{\mathrm{zt}}$ grows logarithmically. Restoring $s$ makes both mixed kernels vanish.

\begin{figure*}[t]
\centering\includegraphics[width=.91\textwidth]{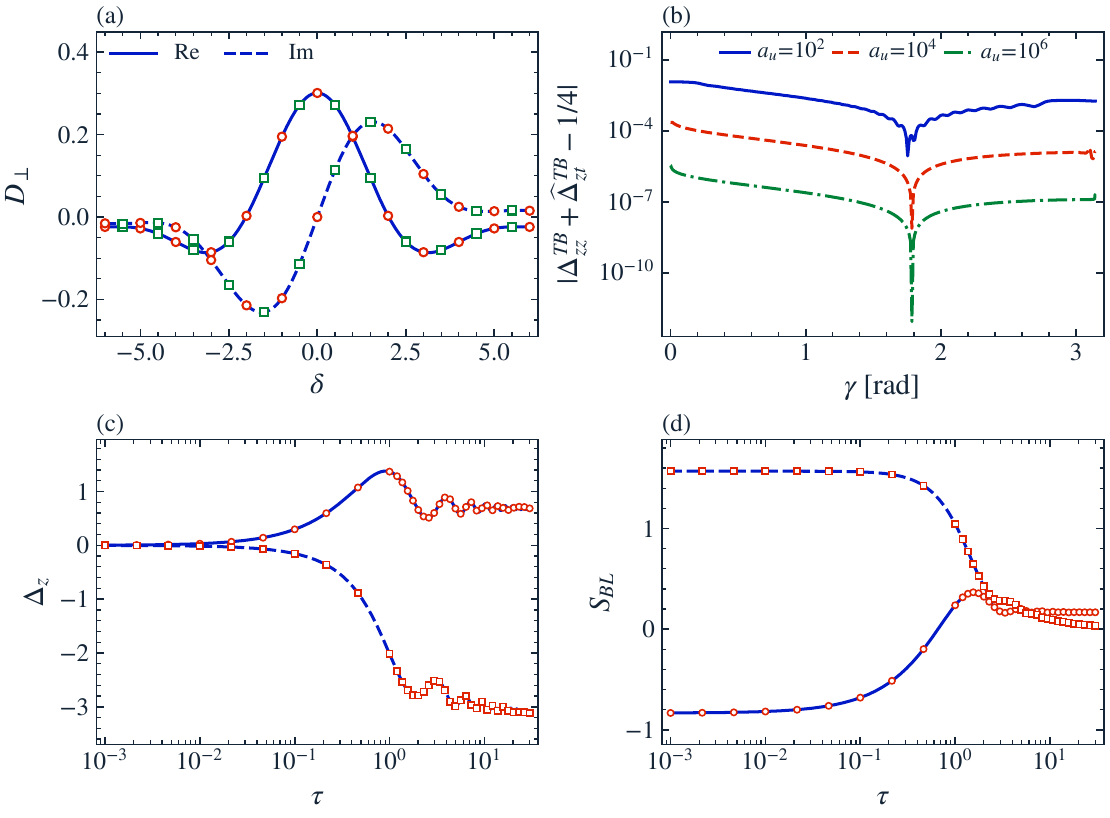}
\caption{Phase structure at unequal distances. (a) Curves show $D_\perp$ at $h_\perp=1$. Circles and squares sample $8(\widehat\Gamma^T_{\mathrm{zt}}-1/6)$ and $4(\widehat\Gamma^B_{\mathrm{zt}}-1/12)$, respectively, at alternating points for $a_u=10^6$. (b) Test of Eq.~\eqref{eq:tbuniform} at $a_v=2{a_u}$. The ordinate gives the absolute deviation of the combination from $1/4$. Lines guide the eye. (c),(d) For $r=2$, curves show the leading terms in Eq.~\eqref{eq:ordert} and symbols the exact kernels at $a_u=10^{10}$. In (d), $S_{BL}$ denotes $2\sqrt2\,\widehat\Gamma_{\mathrm{zt}}^{BL}$. In (a),(c),(d), solid and dashed blue lines show the real and imaginary parts, respectively. Open red circles and squares in (c),(d) give the corresponding exact values.}\label{fig:radial}
\end{figure*}

\subsubsection{Residual phase after logarithmic cancellation}
All logarithmic coefficients in Table~\ref{tab:log} are real. To isolate the phase in the bounded remainder, consider first the vector combination in Sec.~\ref{sec:physical}, in which $\mathcal K_0$ cancels exactly. Along Eq.~\eqref{eq:pdef} let $|\delta|\to\infty$ and define
\[
 z_\delta=\sgn(\delta)(R-|\delta|)
 =\sgn(\delta)\frac{2{a_v}\tau}{R+|\delta|},
\]
Also set $\mathscr F(z)=(1-\e^{-\ii z})/(\ii z)$ with $\mathscr F(0)=1$. Appendix~\ref{app:peel} gives
\begin{equation}
 \frac{\Zt^V}{s}-\frac{\Zg^V}{1+q}
 =\frac13-\frac12\mathscr F(z_\delta)+o(1).
 \label{eq:vecfin}
\end{equation}
The magnitude $|z_\delta|$ measures the phase associated with the excess of spatial over radial separation. The sign of $z_\delta$ records which source lies farther away. For fixed $r\ne1$, $z_\delta=r\tau[1+O_r(d)]/(r-1)$. As $z_\delta\to0$ or $|z_\delta|\to\infty$, the left-hand side of Eq.~\eqref{eq:vecfin} tends to $-1/6$ or $1/3$, respectively.

We next trace $\Delta_{\mathrm z}$ of Eq.~\eqref{eq:ordDiff} from zero at exact alignment to the continuation of Eq.~\eqref{eq:ordfar} to alignment. First fix $r>0$ with $r\ne1$. Along Eq.~\eqref{eq:pdef}, Appendix~\ref{app:peel} gives
\begin{align}
 \Delta_{\mathrm z}&=\ln r-\ii\pi-L_r(\tau)+M_r(\tau)+o(1),\nonumber\\
 2\sqrt2\,\widehat\Gamma_{\mathrm{zt}}^{BL}&=\tfrac16-L_r(\tau)/r-\ii\lambda_r\zeta_*/\tau+o(1),\nonumber\\
 2\sqrt2\,\widehat\Gamma_{\mathrm{zt}}^{LB}&=\Lambda_{a_u}/2-4/3+o(1).
 \label{eq:ordert}
\end{align}
Figure~\ref{fig:radial}(c),(d) shows the case $r=2$. Since $\tau\sim C_\gamma^2a_u^{1-2p}/2$, for $p<1/2$ we have $\tau\to\infty$ and $|L_r|+|M_r|=O_r(\tau^{-1})$. Thus $\Delta_{\mathrm z}\to\ln r-\ii\pi$, agreeing with the continuation of Eq.~\eqref{eq:ordfar} to alignment~\cite{MassPaper}. For $p=1/2$, $\tau\to C_\gamma^2/2$ and both functions must be retained in full.

For $p>1/2$, $\tau\to0$. Appendix~\ref{app:peel} gives $L_r(0)=\ln|1-r|-\ii\pi\bm1_{r>1}$, hence $L_r(0)-M_r(0)=\ln r-\ii\pi$. Thus $\Delta_{\mathrm z}\to0$, recovering the aligned result. Using $\ii\lambda_r\zeta_*/\tau=\mathscr F(-\tau/\lambda_r)\to1$ also gives
\begin{equation}
 2\sqrt2\,\widehat\Gamma_{\mathrm{zt}}^{BL}\to-\tfrac56-\frac{\ln|1-r|-\ii\pi\,\bm1_{r>1}}r .\label{eq:BLinner}
\end{equation}
With redshift measured at the first endpoint and deflection at the second, the limit of $2\sqrt2\,\widehat\Gamma_{\mathrm{zt}}^{BL}$ has an imaginary part only when the astrometric source is farther away. At exact alignment the original mixed kernel still vanishes.

Equal distances require a separate limit. The ordered timing kernels are complex conjugates, so $\Delta_{\mathrm z}$ is purely imaginary. Let $a_v=a_u\to\infty$. By Appendix~\ref{app:peel}, uniformly over $0\le q<1$,
\[
 \Delta_{\mathrm z}=-\ii(1+q)\left[\tfrac\pi2+\im L_1(\tau)\right]
 +O(a_u^{-1}) .
\]
The function in brackets increases strictly from zero to $\pi/2$ with $\tau$. Along Eq.~\eqref{eq:pdef}, $p<1/2$ gives $\Delta_{\mathrm z}\to-\ii\pi$ and $p>1/2$ gives $\Delta_{\mathrm z}\to0$. At the critical scale $p=1/2$ take $\tau\to C_\gamma^2/2$ and $q\to1$. Monotonicity applies only to the transition function, and the error is absolute. At equal distances the logarithmic coefficients of the reduced mixed kernels follow from Table~\ref{tab:log} with $\lambda_\parallel=0$. Direct substitution of $r=1$ into Eq.~\eqref{eq:BLinner} is invalid. If $r$ approaches unity as the distances grow, the joint dependence on $R,\delta$ must be retained.
For the mixed kernel, the fixed-angle coefficient $\pi/(8\sqrt2)$ in Sec.~\ref{sec:ordered} is independent of the distance ratio. As the sight lines converge, the relative phase of the mixed kernels introduces a dependence on this ratio. For fixed $r\ne1$ and $p>1/2$, Eqs.~\eqref{eq:ordert} and~\eqref{eq:BLinner} give the following coefficient of $C_I$ in the real part $\re(\mathcal C_{\mathrm{zt},uv}/s)$ of the reduced two-sided redshift--deflection cross spectrum,
\begin{align}
 K_I&\equiv\re(\Gamma_{I,\mathrm{zt}}/s)
 =\im(\widehat\Gamma_{\mathrm{zt}}^{LB}-\widehat\Gamma_{\mathrm{zt}}^{BL})\nonumber\\
 &\longrightarrow K_\infty(r)
 =\frac{\pi}{8\sqrt2}\left(1-\frac4r\bm1_{r>1}\right).
 \label{eq:zeroI}
\end{align}
At $r=4$ the constant term in this coefficient of $C_I$ vanishes along these paths. Since $\im(\Gamma_{I,\mathrm{zt}}/s)=-\ln a_u/(4\sqrt2)+O_r(1)$, conversion to timing residuals by Eq.~\eqref{eq:trans} gives a coefficient $2s\,\im(\Gamma_{I,\mathrm{zt}}/s)/\omega$ of $C_I$ in $\re P_{\mathfrak r\mathrm t,uv}$ that retains a logarithmic factor.

\subsubsection{Path dependence of the fixed-angle bias}\label{sec:bias}
Comparing logarithmic and constant terms identifies the phases that matter near alignment. For $i=(A,j)$ with $\Gamma_i\ne0$, define
\begin{equation}
 E_i=\frac{|F_i-\Gamma_i|}{|\Gamma_i|}.
 \label{eq:rel}
\end{equation}
Along Eq.~\eqref{eq:pdef} we cancel $s$ in the mixed kernels before comparing logarithmic coefficients.
For $A=BL,LB$, Tables~\ref{tab:far} and~\ref{tab:log} give
\begin{equation}
 E^V_{\mathrm{zz}},E^V_{\mathrm{zt}}\to\frac{p-m_p}{m_p},\qquad
 E^A_{\mathrm{zz}}\to\frac{2w_p}{1+2w_p}.
 \label{eq:bias}
\end{equation}
If $p>1/2$ then $1+2w_p=2m_p$ and
\begin{align}
 E^V_{\mathrm{zz}}+2pE^A_{\mathrm{zz}}&\longrightarrow 2p-1,\nonumber\\
 \lim_{a_u\to\infty}\max(E^V_{\mathrm{zz}},E^A_{\mathrm{zz}})
 &\ge\max\left\{\frac{2p-1}{2p+1},p-1\right\}.
 \label{eq:bound}
\end{align}
This bound is sharp. As $m=m_p$ varies over $[1/2,\min(p,1)]$ the limiting biases $p/m-1$ and $1-1/(2m)$ decrease and increase, respectively. Their maximum is smallest at $m=\min\{(2p+1)/4,1\}$, attained by $a_v=a_u+a_u^{\max(3/2-p,0)}$. For example, at $p=1$ with $a_v=a_u+\sqrt {a_u}$ both approach $1/3$. Varying the growth rate of the radial separation redistributes the biases but cannot eliminate both.

At fixed $r\ne1$ with $p>1/2$, $w_p=0$. Both ordered timing kernels reproduce the fixed-angle logarithmic coefficients but differ in their constant terms. Set $u_{BL}(r)=L_r(0)$ and $u_{LB}(r)=L_{1/r}(0)^*$. By Appendix~\ref{app:peel},
\begin{align}
 2\sqrt2\,(F^A_{\mathrm{zz}}-\Zg^A)&=u_A(r)+O_r(\tau+a_u^{-1}),\nonumber\\
 E^A_{\mathrm{zz}}&=\frac{|u_A(r)|}{\ln a_u}+O_{r,p,C_\gamma}((\ln a_u)^{-2}).
 \label{eq:slow}
\end{align}
One constant is negative real and the other has imaginary part $\pm\pi$. Thus both relative biases decay only as $1/\ln a_u$, and the estimate is nonuniform near $r=1$.

Along the same path let $\mathfrak b_r$ denote the limit in Eq.~\eqref{eq:BLinner}. By Eq.~\eqref{eq:ordert} and Appendix~\ref{app:peel},
\begin{align}
 E_{\mathrm{zt}}^{BL}&\to\frac{|\mathfrak b_r-1/6|}{|\mathfrak b_r|},\nonumber\\
 E_{\mathrm{zt}}^{LB}&=\frac1{a_v}+O_r\!\left(\frac1{a_u\ln a_u}\right).
 \label{eq:mixbias}
\end{align}
The first limit is positive. If $r<1$ then $-\ln(1-r)>r$, so $\mathfrak b_r>1/6$. If $r>1$ then $\im\mathfrak b_r=\pi/r$. The second estimate holds at fixed $r\ne1$ uniformly over $0\le q<1$. At exact alignment the mixed kernel vanishes and its relative bias is undefined.

On paths with $w_p>0$, Table~\ref{tab:log} instead gives $E_{\mathrm{zt}}^{BL}\to1$ and $E_{\mathrm{zt}}^{LB}=O(1/\ln a_u)$. Both ordered mixed kernels vanish, yet their relative biases differ.
\subsection{Longitudinal timing oscillations near antialignment}\label{sec:anti}
Near alignment the enhanced regions can overlap. Near antialignment they are separated and $R\asymp a_u+a_v$. Yet a stationary point of one phase approaches a zero of the other directional denominator, leaving an oscillatory term in the longitudinal timing kernel. The phase governing the transition changes from $\tau$ to
$\nu=a_u(1+q)\simeq a_u(\pi-\gamma)^2/2$.
Extend $F_{oo'}^A$ of Table~\ref{tab:far} continuously to $q=-1$. Define
\begin{equation}
 Q_- =\frac{\e^{-\ii a_ud}}2
 \left[\mathscr W(-\nu)-\mathscr W\!\left(-\frac{\nu}{1+r}\right)\right] ,
 \label{eq:antiQ}
\end{equation}
where $\mathscr W$ is given in Eq.~\eqref{eq:lc}. Exchanging $a_u,a_v$ and conjugating gives $Q_-^\sharp$, with $\nu$ replaced by $r\nu$ and $r$ by $1/r$. As $\nu\downarrow0$ the logarithmic singularities in brackets cancel and the difference tends to $\ln(1+r)$.
\begin{proposition}\label{prop:anti}
Fix $r=a_v/a_u>0$. As $a_u\to\infty$, uniformly over $-1\le q\le0$,
\begin{equation}
 \Zg^L-F_{\mathrm{zz}}^L=-\frac{q^2}{2d}(Q_-+Q_-^\sharp)+O_r(a_u^{-1/2}).
 \label{eq:antiL}
\end{equation}
The remaining 23 kernels differ from their respective $F_{oo'}^A$ by $O_r(a_u^{-1/2})$ uniformly.
\end{proposition}
See Appendix~\ref{app:far} for the proof. As $\nu\to\infty$, $\mathscr W(z)=O(1/|z|)$ yields $|Q_-|+|Q_-^\sharp|=O_r(\nu^{-1})$ and the longitudinal timing kernel also recovers its fixed-angle form. At exact antialignment take $\nu=0$ and $d=2$. At equal distances the correction is $-(\ln2)\cos(2a_u)/4+O_r(a_u^{-1/2})$.
At unequal distances both real and imaginary parts can oscillate. The oscillation decreases relative to the leading logarithm but its monochromatic amplitude need not decay with distance. Averaging over frequency or distance therefore requires accounting for phase variations across the averaging interval.
\subsection{Normalized correlations and astrometric differences at nonzero separation}\label{sec:power}
\subsubsection{Normalized limits for the three observables}
We have examined both collinear limits of the unnormalized kernels. To distinguish the strength of each response from their overlap, let $A_u,A_v$ denote the diagonal polarization sectors at the two endpoints. For $T,V,B,L$ we have $A_u=A_v=A$, and for $BL,LB$ take $(B,L),(L,B)$, respectively. For nonzero autocorrelations define
\begin{equation}
 \varrho^A_{oo'}(a_u,a_v;q)=
 \frac{\Gamma^A_{oo'}(a_u,a_v;q)}
 {\sqrt{\Gamma^{A_u}_{oo}(a_u,a_u;1)\Gamma^{A_v}_{o'o'}(a_v,a_v;1)}} .
 \label{eq:rhog}
\end{equation}
Equation~\eqref{eq:orf} is an inner product over sky directions and polarizations in each sector. Cauchy--Schwarz gives $|\varrho^A_{oo'}|\le1$. This ratio measures response overlap, whereas Eq.~\eqref{eq:scalar-detail} constrains the scalar coherence of the background. They enter the cross spectrum through the geometric kernels and the spectral weights, respectively.
For example, at finite $a_u,a_v>0$ the breathing mode satisfies $|\varrho^B_{\mathrm{yy}}|\le1$, with equality only for aligned sources at equal distances (Appendix~\ref{app:norm}).

\begin{proposition}\label{prop:rho}
Along the paths in Eq.~\eqref{eq:pdef}, suppose $r\to r_0>0$ and either $\delta$ converges or $|\delta|\to\infty$. Then Table~\ref{tab:rho} gives the limiting normalized correlations.
\end{proposition}
Denote $I$ of Eq.~\eqref{eq:li} by $I_r(\tau)$ and set $I_r(0)=[\pi\min(1,r)+\ii\Psi(1,r)]/r$ (Appendix~\ref{app:cap}). In the table,
\begin{equation}
 Z_*=\frac{\sqrt{r_0}}{\pi}
 \begin{cases}
 0,&p<1/2,\\
 I_{r_0}(C_\gamma^2/2),&p=1/2,\\
 I_{r_0}(0),&p>1/2 .
 \end{cases}
 \label{eq:Lrho}
\end{equation}
\par\smallskip\noindent\begin{minipage}{\linewidth}\localtabletype
\centering
\caption{Limits of normalized correlations near alignment. See the text following Eq.~\eqref{eq:pdef} for $m_p$ and Eq.~\eqref{eq:Lrho} for $Z_*$. For $R\to\infty$ take $P_\perp=0$. Otherwise evaluate by continuity at the limit of $\delta,h_\perp$.}\label{tab:rho}
\begin{tabular}{@{}cccc@{}}\toprule
$A$ & $\varrho^A_{\mathrm{zz}}$ & $\varrho^A_{\mathrm{zt}}$ & $\varrho^A_{\mathrm{tt}},\varrho^A_{\mathrm{yy}}$\\\midrule
$T,B$ & $1/2+3P_\perp/8$ & $0$ & $1$\\
$V$ & $m_p$ & $0$ & $1$\\
$L$ & $Z_*$ & $0$ & $\min(2p,1)$\\
$BL,LB$ & $0$ & $0$ & $0$\\\bottomrule
\end{tabular}
\end{minipage}\par\smallskip
\begin{proof}
By Appendix~\ref{app:trans}, Theorem~\ref{th:log}, and Eq.~\eqref{eq:coincide} the timing autocorrelations for $T,B,V,L$ are asymptotic to $1/3,2/3,2\ln a_u,\pi a_u/4$, respectively. Normalizing the limits in Eq.~\eqref{eq:pair-detail}, Table~\ref{tab:log}, and Appendix~\ref{app:norm} gives the result.
\end{proof}

For $p>1/2$, $\re Z_*=\sqrt{\min(r_0,1/r_0)}$ still depends on the distance ratio, while both normalized longitudinal astrometric correlations approach unity. Along the three paths with $p=1$ in Sec.~\ref{sec:pair}, $\varrho^V_{\mathrm{zz}}$ tends to $1,3/4,1/2$, respectively, while $\varrho^L_{\mathrm{yy}}$ tends to unity in all three cases.

Fix $r>0$ and write $\ell_{a_v}=\ln(2a_v)+\eg-17/6$. The normalization of the longitudinal mixed kernel is independent of angle and equals $\sqrt{\pi a_u\ell_{a_v}}\,[1+O_r((\ln a_u)/a_u)]/4$ by Eqs.~\eqref{eq:coincide} and~\eqref{eq:h}. Thus at fixed $\tau>0$ and upon maximizing over all angles, respectively,
\begin{align}
 \varrho^L_{\mathrm{zt}}
 &=\frac{4\mathscr Z_r(\tau)+O_{r,\tau}((\ln a_u)/a_u)}{\sqrt{\pi\ell_{a_v}}},\nonumber\\
 \max_\gamma|\varrho^L_{\mathrm{zt}}|
 &=\frac{4\max_{\tau\ge0}|\mathscr Z_r(\tau)|+O_r((\ln a_u)/a_u)}
 {\sqrt{\pi\ell_{a_v}}}\longrightarrow0 .
 \label{eq:rhoz}
\end{align}
The normalized peak thus decays as $1/\sqrt{\ln a_v}$ despite the growth of the original peak. Replacing $\ell_{a_v}$ by $\ln a_v$ would omit the constant term of the astrometric autocorrelation and introduce a relative bias of $O(1/\ln a_v)$. Does a normalized astrometric correlation approaching unity imply that the difference of the deflections vanishes?

\subsubsection{Spectrum of angular separation changes and the equal-distance breathing mode}
Parallel transport the tangent frame along the great circle joining the sources. For $o=\mathrm t,\mathrm y$ define the kernel of the deflection difference by
\begin{align}
 \mathcal D_o^A={}&\Gamma^A_{oo}(a_u,a_u;1)+\Gamma^A_{oo}(a_v,a_v;1)\nonumber\\
 &-\Gamma^A_{oo}(a_u,a_v;q)-\Gamma^A_{oo}(a_v,a_u;q).
 \label{eq:diffdef}
\end{align}
For $A=B,L,BL,LB$ let $C_A=\sum_{i=u,v}\Gamma^A_{\mathrm{yy}}(a_i,a_i;1)$. Each autocorrelation is independent of the tangent component. Applying Eq.~\eqref{eq:scalararea} to the two cross terms in Eq.~\eqref{eq:diffdef} separately gives
\begin{equation}
 s\,\mathcal D_{\mathrm y}^A(\gamma)=
 \int_0^\gamma\mathcal D_{\mathrm t}^A(\theta)\,\dd\theta
 -(\gamma-s)C_A .
 \label{eq:scalardiff}
\end{equation}

Equation~\eqref{eq:swap} gives $\mathcal D_o^{\bar A}=(\mathcal D_o^A)^*$. For $A=T,V,B,L$ write $N_{a_u}=\Gamma^A_{oo}(a_u,a_u;1)$ and $N_{a_v}=\Gamma^A_{oo}(a_v,a_v;1)$. When $N_{a_u},N_{a_v}>0$, completing the square gives
\begin{equation}
 \begin{aligned}
 \mathcal D_o^A={}&(\sqrt{N_{a_u}}-\sqrt{N_{a_v}})^2\\
 &+2\sqrt{N_{a_u}N_{a_v}}\,(1-\re\varrho^A_{oo}).
 \end{aligned}
 \label{eq:decomp}
\end{equation}
The first term measures the mismatch in response amplitudes. In the second, growth of the autocorrelations can offset the decay in parentheses even as $\varrho^A_{oo}\to1$. For $BL,LB$ exchanging endpoints also exchanges polarization order, so this decomposition does not apply to each ordering separately.

Write $\Delta d_o=d_{o,v}-d_{o,u}$. For $0<\gamma<\pi$, varying Eq.~\eqref{eq:frame} with respect to the metric perturbation gives
\begin{align}
 -s\,\delta\gamma&=\delta_h(\uu\cdot\vv)=-s\,\Delta d_{\mathrm t} ,\label{eq:variation}\\
 P_{\delta\gamma}&=2\sum_A S_h^A\mathcal D_{\mathrm t}^A .\label{eq:angpsd}
\end{align}
The second line follows from Eq.~\eqref{eq:psd} and gives the one-sided signal spectrum of the first-order change in angular separation in relative astrometry~\cite{Vaglio}.
We take the first variation before letting $\gamma\downarrow0$. In the local tangent plane the perturbed separation is approximately $[(\gamma+\Delta d_{\mathrm t})^2+(\Delta d_{\mathrm y})^2]^{1/2}$, with quadratic term $(\Delta d_{\mathrm y})^2/(2\gamma)$. Applying Eq.~\eqref{eq:angpsd} to measured separations thus requires the in-band rms relative deflection to be much smaller than $\gamma$.

For the equal-distance breathing mode, Eq.~\eqref{eq:bscale} gives $\mathcal D_{\mathrm y}^B=\gamma^2/60+O_{a_u}(\gamma^4)$. At fixed $a_u=a_v$, matching cubic terms in Eq.~\eqref{eq:scalardiff} gives $\lim_{\gamma\downarrow0}\mathcal D_{\mathrm t}^B/\gamma^2=C_B/2+1/20$. To control both limits together, set $X_o^B=\mathcal D_o^B/(2d)$, so $R^2=2a_u^2d$. By Appendix~\ref{app:bdr},
\begin{equation}
 \begin{aligned}
 X_{\mathrm t}^B&=\frac1{12}+\mathscr B(R)+\rho_{B,\Delta}(a_u,R),\\
 \mathscr B(R)&=\frac1{2R^2}\int_0^1 x^2(1-\cos Rx)\,\dd x,\\
 |\rho_{B,\Delta}(a_u,R)|&\le\eta_B(a_u)\equiv\frac1{6a_u^2}+\frac{1+a_u^{-2}}{2a_u^3}.
 \end{aligned}
 \label{eq:bdiff}
\end{equation}
Using $q/12$ of Table~\ref{tab:far} for the cross correlation and its continuous extension to alignment for the autocorrelation gives $\mathcal D_{\mathrm t}^{B,{\rm F}}=d/6$. As $a_u\to\infty$, uniformly in angle,
\begin{equation}
 \frac{|X_{\mathrm t}^B-1/12|}{X_{\mathrm t}^B}
 =\frac{\mathscr B(R)}{1/12+\mathscr B(R)}+O(a_u^{-2}).
 \label{eq:berr}
\end{equation}
By $0\le1-\cos u\le\min(u^2/2,2)$ and dominated convergence,
\[
 \mathscr B(0)=\tfrac1{20},\qquad
 0<\mathscr B(R)\le\min\!\left(\tfrac1{20},\tfrac1{3R^2}\right)
 \quad(R>0),
\]
where $R=0$ is defined by continuity. Since $\mathscr B$ is bounded away from zero on every compact interval, as $a_u\to\infty$ the relative bias vanishes if and only if $R\to\infty$. For $0<\gamma=o(a_u^{-1})$ both astrometric cross correlations approach their fixed-angle values. The difference kernel also vanishes, yet $\mathcal D_{\mathrm t}^B/\gamma^2\to2/15$ while the fixed-angle result gives only $1/12$. Once the common response cancels, the product of the two emission terms contributes at leading order. The relative underestimate of a nonzero breathing contribution in Eq.~\eqref{eq:angpsd} then reaches its asymptotic upper bound $3/8$.

\subsubsection{Longitudinal differences at nonzero separation}
Longitudinal autocorrelations grow logarithmically with distance. Whether this growth cancels in a difference as the sight lines converge depends on the overlap of the enhanced regions. To describe the limit for $\tau\to0$, retain $\chi=\min(r,1/r)$ and define
\begin{equation}
D_L(r)=\frac{1-\chi}{4\chi}\,b(\chi) .
 \label{eq:diffL}
\end{equation}
Take $D_L(1)=0$. For $\tau>0$ write $K_r(\tau)=\tfrac12[\eg+\ln(\tau\sqrt r)]-\tfrac34$.
\begin{corollary}[Longitudinal deflection differences]\label{cor:critical}
Fix $r=a_v/a_u>0$ and let $a_u\to\infty$ and $\gamma\to0$. If $\tau\to\tau_0\in[0,\infty)$ then $\mathcal D_o^L\to\mathcal D_{o,\infty}^L(r,\tau_0)$. For $\tau_0>0$ evaluate the corrections in Eq.~\eqref{eq:layera} at $(r,\tau_0)$ to obtain
\begin{equation}
 \boxed{\begin{aligned}
 \mathcal D_{\mathrm y,\infty}^L&=K_r(\tau_0)-2\re\Delta_{\mathrm y},\\
 \mathcal D_{\mathrm t,\infty}^L&=K_r(\tau_0)+1-2\re\Delta_{\mathrm t} .
 \end{aligned}}\label{eq:critical}
\end{equation}
Both limits are positive and extend continuously at $\tau_0=0$ to $D_L(r)$. If $\tau\to\infty$ then
\begin{equation}
 (\mathcal D_{\mathrm y}^L,\mathcal D_{\mathrm t}^L)
 =(K_r(\tau),K_r(\tau)+1)+o(1).
 \label{eq:outerdiff}
\end{equation}
\end{corollary}
\begin{proof}
Equation~\eqref{eq:h} and Table~\ref{tab:far} give $N_{a_u}+N_{a_v}-2Y_\infty=K_r(\tau)+o(1)$ and $2(Y_\infty-T_\infty)=1+o(1)$. Substitution in Eq.~\eqref{eq:layera} yields the differences at fixed $\tau>0$. Using the squared response difference, Appendix~\ref{app:diff} proves positivity and uniform convergence for bounded $\tau$, including $\tau_0=0$, and shows that for $\tau\to\infty$ both astrometric corrections are $o(1)$.
\end{proof}
Equation~\eqref{eq:scalardiff} also constrains the two limiting profiles. Set $\theta=v\gamma$ and divide by $s$. For bounded $\tau$, Eq.~\eqref{eq:h} gives $(\gamma/s-1)C_L=O_r(\gamma^2\ln a_u)=o(1)$. Since $a_u(1-\cos v\gamma)\to v^2\tau_0$ uniformly on $0\le v\le1$, uniform convergence and continuity of the limit yield
\begin{equation}
 \mathcal D_{\mathrm y,\infty}^L(r,\tau_0)
 =\int_0^1\mathcal D_{\mathrm t,\infty}^L(r,v^2\tau_0)\,\dd v .
 \label{eq:scalarcrit}
\end{equation}

Along Eq.~\eqref{eq:pdef} at fixed $r$, both components grow as $(1/2-p)\ln a_u+O(1)$ for $p<1/2$ and tend to $D_L(r)$ for $p>1/2$. At the critical scale $p=1/2$ a positive difference survives even at equal distances.
We now allow paths beyond the power laws of Eq.~\eqref{eq:pdef}. Take the first variation at nonzero separation, then fix $r>0$ and the spectral weights and let $a_u\to\infty$, $\gamma\downarrow0$, and $\tau\to\tau_0<\infty$. Since $N_{a_v}-N_{a_u}=\tfrac14\ln r+o(1)$, the first term of Eq.~\eqref{eq:decomp} is $O_r(1/\ln a_u)$. Also $2\sqrt{N_{a_u}N_{a_v}}\sim(\ln a_u)/2$, hence
\[
 \frac{\ln a_u}{2}(1-\re\varrho^L_{oo})
 \longrightarrow\mathcal D_{o,\infty}^L(r,\tau_0).
\]
Since $|1-\varrho|^2\le2(1-\re\varrho)$ the complex correlation coefficient itself tends to unity. All five other difference kernels vanish (Appendix~\ref{app:diff}). Equation~\eqref{eq:angpsd} then gives
\begin{equation}
 P_{\delta\gamma}\longrightarrow
 2S_h^{LL}\mathcal D_{\mathrm t,\infty}^L(r,\tau_0).
 \label{eq:anglimit}
\end{equation}
For $S_h^{LL}>0$ and $(r,\tau_0)\ne(1,0)$ the limiting first-order spectrum remains positive. Logarithmic growth of the longitudinal autocorrelation offsets the decay of $1-\re\varrho^L_{\mathrm{tt}}$. Actual measurements also depend on intrinsic proper motions, noise, and reference-frame errors.

\subsection{Radial separation and deflection differences at exact alignment}\label{sec:radial}
In the preceding section we varied the angular separation before bringing the sight lines together. Setting $\gamma=0$ from the outset makes both sides of Eq.~\eqref{eq:variation} vanish, leaving the variation undetermined. We therefore consider only component differences in a common tangent frame and suppress $o$ in Eq.~\eqref{eq:col}. At equal distances the difference vanishes identically. At unequal distances the local responses still cancel, leaving only propagation terms.

Retain $\Delta=|\delta|$ and $D_L(r)$ from Eq.~\eqref{eq:diffL} and set $\lambda_A=\bm1_{\{A=L\}}$. Separating the singular longitudinal weight expresses all six differences in terms of the single-variable functions $g_A$ defined in Eq.~\eqref{eq:g}. They involve only elementary functions and the sine and cosine integrals.
\begin{proposition}\label{prop:diff}
For any $a_u,a_v>0$ at exact alignment,
\begin{equation}
 \begin{aligned}
 a_u a_v[\mathcal D^A-\lambda_A D_L(r)]
 &=g_A(\Delta)\\
 &\quad+\delta\left[\frac{g_A(a_u)}{a_u}-\frac{g_A(a_v)}{a_v}\right].
 \end{aligned}
 \label{eq:finiteBL}
\end{equation}
The six kernels also satisfy
\begin{equation}
 \mathcal D^{BL}=\mathcal D^{LB}\in\mathbb R,\qquad
 \mathcal D^T=\tfrac52\mathcal D^B+\sqrt2\mathcal D^{BL}.
\end{equation}
If $a_u\ne a_v$ then $\mathcal D^L>0$ and
\begin{equation}
 D_L(r)-\mathcal D^L>\tfrac14\mathcal D^V+2(\mathcal D^T-\mathcal D^B)>0 .
 \label{eq:sharpdiff}
\end{equation}
Both terms on the right are positive.
\end{proposition}
The bound in Eq.~\eqref{eq:sharpdiff} applies only at exact alignment and does not cover nonzero separations. Appendix~\ref{app:diff} proves the bound, the optimality of its coefficients, and the exchange relation~\eqref{eq:exchange}. Equation~\eqref{eq:finiteBL} allows a direct comparison of fixed distance ratio and fixed radial separation.

\paragraph{Fixed distance ratio}
Take $r\ne1$ and let $c_r=2(1-r^{-1}+r^{-2})$. For $a_u\to\infty$ the large-argument expansion of $g_A$ in Appendix~\ref{app:diff} yields
\begin{align}
 \mathcal D^T&\sim\frac{c_r\ln a_u}{4a_u^2},&
 \mathcal D^V&\sim\frac{\pi |1-r|}{2ra_u},\nonumber\\
 \mathcal D^B&\sim\frac{c_r}{12a_u^2},&
 \mathcal D^{BL}&\sim\frac{c_r\ln a_u}{4\sqrt2\,a_u^2}.
 \label{eq:diffreg}
\end{align}
Only the longitudinal difference has a nonzero limit. The common $(\ln a_u)/4$ term cancels between the autocorrelations and the real part of the cross correlation, leaving $D_L(r)$, with
\[
 a_u a_v[D_L(r)-\mathcal D^L]
 =\frac{\pi\Delta}{8}+(r-1+r^{-1})\ln a_u+O_r(1).
\]
By Eq.~\eqref{eq:gap} the deficit of order $1/a_u$ comes from $\mathcal D^V/4$ and its logarithmic correction from $2(\mathcal D^T-\mathcal D^B)$.
Let $\vartheta_r,Y_I(r)$ denote the limiting longitudinal timing phase and imaginary part of the astrometric kernel at alignment as both distances grow at fixed ratio. By Eqs.~\eqref{eq:coincide} and~\eqref{eq:h} we have $\tan\vartheta_r=\sgn(\delta)b(\chi)/(\pi\chi)$ and $Y_I(r)=\pi\sgn(\delta)(1-\chi)/8$, hence
\begin{equation}
 \boxed{D_L(r)=\frac{(r-1)\Psi(1,r)}{4r}
 =2Y_I(r)\tan\vartheta_r.}
 \label{eq:phase-detail}
\end{equation}
Thus the timing phase and imaginary part of the astrometric kernel also determine the limiting longitudinal difference. Exchanging endpoints reverses the signs of both factors and leaves their product unchanged. Conversion to observed spectra still requires the transfer factors in Eq.~\eqref{eq:trans}.

\paragraph{Fixed radial separation}
Move both sources away at fixed frequency and fixed nonzero radial separation. Then $\Delta$ is fixed and $r\to1$. The constant terms in brackets in Eq.~\eqref{eq:finiteBL} cancel. Expanding $D_L(r)$ (Appendix~\ref{app:diff}) gives
\begin{equation}
 \begin{aligned}
 a_u a_v\mathcal D^A={}&g_A(\Delta)
 +\lambda_A\frac{\Delta^2}4\left(1+\ln\frac{\sqrt{a_u a_v}}\Delta\right)\\
 &+O_\Delta(\ln a_u/a_u^2).
 \end{aligned}
 \label{eq:fixedgap}
\end{equation}
All six differences vanish. Only the longitudinal difference carries a logarithmic enhancement at order $a_u^{-2}$.

\paragraph{Scalar interference}
At alignment $\mathcal D^{BL}=\mathcal D^{LB}$, so the $C_I$ terms cancel in the two-sided difference spectrum. Let $\bm D_s$ be the real symmetric matrix with diagonal entries $\mathcal D^B,\mathcal D^L$ and off-diagonal entries $\mathcal D^{BL}$. For $a_u\ne a_v$, Appendix~\ref{app:diff} uses Eq.~\eqref{eq:dint} to prove
\begin{equation}
 \mathcal D^B>0,\qquad
 \mathcal D^B\mathcal D^L-(\mathcal D^{BL})^2>0 .
 \label{eq:gram}
\end{equation}
Hence for any nonzero $\boldsymbol S_h\succeq0$ in Eq.~\eqref{eq:scalar-detail},
\[
 S_h^{BB}\mathcal D^B+S_h^{LL}\mathcal D^L
 +2C_R\mathcal D^{BL}=\operatorname{tr}(\boldsymbol S_h\bm D_s)>0 .
\]
The in-phase background with fixed amplitude ratio in Sec.~\ref{sec:physical} can therefore cancel the local low-frequency astrometric response while retaining a propagation contribution at unequal distances. Even if the interference term changes sign with frequency, the scalar difference spectrum stays positive for aligned sources at unequal distances.
\begin{figure*}[t]
\centering\includegraphics[width=.908\textwidth]{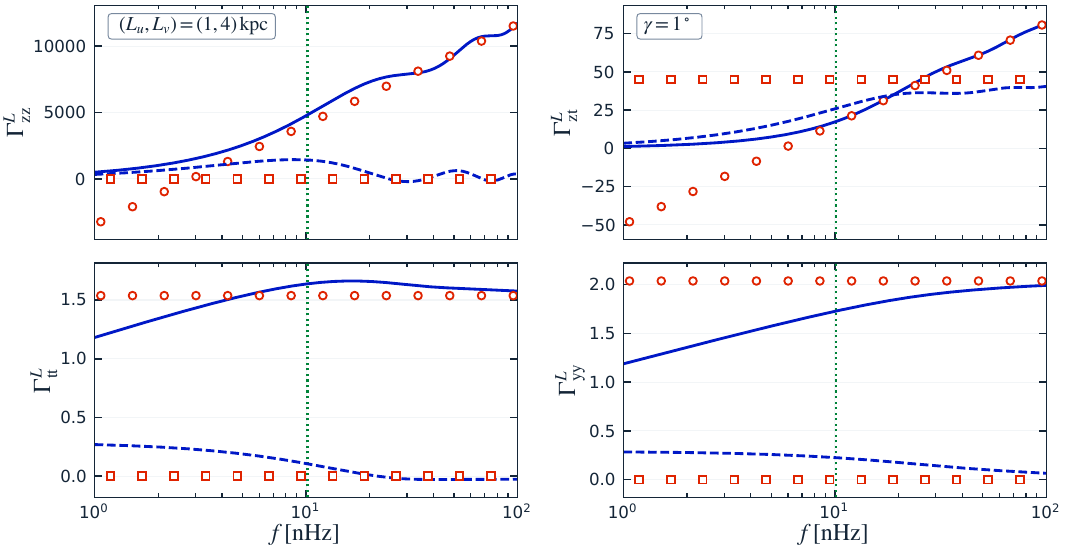}
\caption{Longitudinal response at fixed source distances and angular separation. Solid and dashed blue curves show the real and imaginary parts of the exact kernels. Red circles and squares give the corresponding parts from Table~\ref{tab:far}. Vertical dotted green lines mark $\tau=1$. All panels use $L_u=1\,\mathrm{kpc}$, $L_v=4\,\mathrm{kpc}$, and $\gamma=1^\circ$.}\label{fig:freq}
\end{figure*}
\subsection{Frequency dependence at fixed source distances}\label{sec:freq}
The preceding limits allow the geometry to vary. In a frequency sweep for a given pair, $r,\gamma$ are fixed while $R=f/f_R$ and $\tau=f/f_\tau$. For $d_{uv}>0$ and $\gamma>0$, $f_R=c/(2\pi d_{uv})$ and $f_\tau=c/[2\pi L_u(1-q)]$. These scales describe phase variation between emitters and separation of the enhanced regions. Neither is an accuracy threshold.
For the pair separated by $1^\circ$ in the Introduction, take $L_u=1\,\mathrm{kpc}$ and $L_v=4\,\mathrm{kpc}$ as in Fig.~5 of Ref.~\cite{Hu}. Then $f_R\simeq5.15\times10^{-4}\,\mathrm{nHz}$ and $f_\tau\simeq10.15\,\mathrm{nHz}$. At $1\,\mathrm{nHz}$ the sources are about 309 wavelengths apart with $R\simeq1940$, yet $\tau\simeq0.0985$. The exact kernels in Fig.~\ref{fig:freq} give $\re\Zg^L\simeq504.42$ and $\re\Zt^L\simeq1.162$, while the fixed-angle expressions give $-3445.15$ and $-49.91$, respectively, reversing both signs. They also overestimate the real parts of both astrometric kernels. For $f_R\ll f\ll f_\tau$, overlap of the enhanced regions can thus reverse the sign of a real correlation even at separations of many wavelengths. This sweep holds the angle fixed, unlike the path in Eq.~\eqref{eq:zeroI}.

Proposition~\ref{prop:sign} concerns timing for noncollinear pairs at unequal distances. For aligned sources at fixed unequal distances, the astrometric interference difference also changes sign with frequency. As $f\to0$, Eq.~\eqref{eq:path} and conjugation under frequency reversal give $\mathcal Q_{a_u,a_v}(u)=\delta^2u^2/4+O(f^4)$ uniformly on $0\le u\le2$. Equation~\eqref{eq:dint} then gives
\[
 \begin{aligned}\mathcal D^{BL}&=\frac{\delta^2}8\int_0^2u^2W_{BL}(u)\,\dd u+O(f^4)\\
 &=-\frac{19\delta^2}{420\sqrt2}+O(f^4).\end{aligned}
\]
At high frequency the leading term in Eq.~\eqref{eq:diffreg} is positive. Continuity thus forces at least one sign change at positive frequency, possibly outside the observing band. By Eq.~\eqref{eq:gram} the total scalar difference spectrum remains positive at such a zero for every nonzero positive semidefinite scalar spectrum.

\begin{figure*}[t]
\centering\includegraphics[width=.992\textwidth]{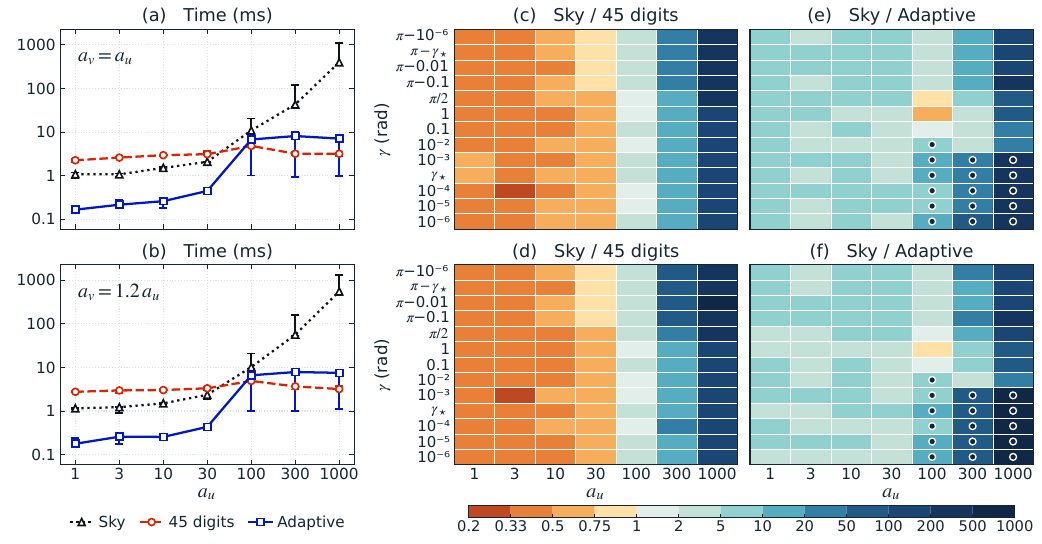}
\caption{Single-thread times for 24 kernels at the tolerance of Eq.~\eqref{eq:abs}, excluding setup. Top and bottom rows use $a_v=a_u$ and $1.2a_u$. Left, times in ms at equally spaced path-length samples. We take the median of 11 runs and plot medians and interquartile ranges over 13 angles. Middle and right, sky quadrature time divided by the time for 45-digit closed forms and piecewise evaluation, respectively. Warm colors favor quadrature. Dots mark the near-alignment expansion. Both maps share the color scale and use equally spaced angular samples with $\gamma_\star=\arccos(1-10^{-7})$.}\label{fig:time}
\end{figure*}
So far we have assumed known distances. Given distance data $\mathcal I$ with joint posterior $p(L_u,L_v\mid\mathcal I)$, the averaged kernel at fixed frequency and directions is
\begin{equation}
 \overline\Gamma=\iint p(L_u,L_v\mid\mathcal I)\,
 \Gamma(a_u,a_v;q)\,\dd L_u\,\dd L_v .
 \label{eq:dist}
\end{equation}
Averaging the complex kernel retains the relative phases. Independent distances permit a product of marginal posteriors. A common source requires only one integration. Averaging over distances can shift or remove a zero of an individual pair. Equation~\eqref{eq:dist} gives only the geometric factor in a conditional second moment. Marginalizing the full likelihood requires a data model.
\endgroup
\section{Cost of the finite-distance solution and validity of the approximations}\label{sec:test}
Equation~\eqref{eq:dist} requires repeated evaluation of complex kernels at many frequencies and distances. Two questions arise. How quickly can we reproduce the full finite-distance kernels to a specified absolute tolerance? If we use a far-source or small-angle approximation, how accurately can we predict the cross spectrum of interest?

Index the polarization sector and observable pair by $i=(A,j)$. For the first question, we use high-precision closed forms $\Gamma_i^{\rm ref}$ as references and require
\begin{equation}
 e_{\infty,24}=\max_i|\Gamma_i^{\rm calc}-\Gamma_i^{\rm ref}|\le10^{-10}.
 \label{eq:abs}
\end{equation}
For the second, define $\Delta_i=|\Gamma_i^{\rm app}-\Gamma_i|$, where $\Gamma_i$ is the full kernel. For a kernel set $\mathcal A$ we use
\begin{equation}
 d_i=\frac{\Delta_i}{\max(1,|\Gamma_i|)},\quad
 \epsilon_{\mathcal A}=\max_{i\in\mathcal A}d_i,\quad
 E_i=\frac{\Delta_i}{|\Gamma_i|}\;(\Gamma_i\ne0).
 \label{eq:error}
\end{equation}
The subscripts $24$ and $A$ denote all kernels and the four kernels of a given sector, respectively. The normalized error $d_i$ controls absolute error for weak correlations and relative error for strong correlations. The relative error $E_i$ extends Eq.~\eqref{eq:rel} to any approximation.

\begin{figure*}[t]
\centering\includegraphics[width=.88\textwidth]{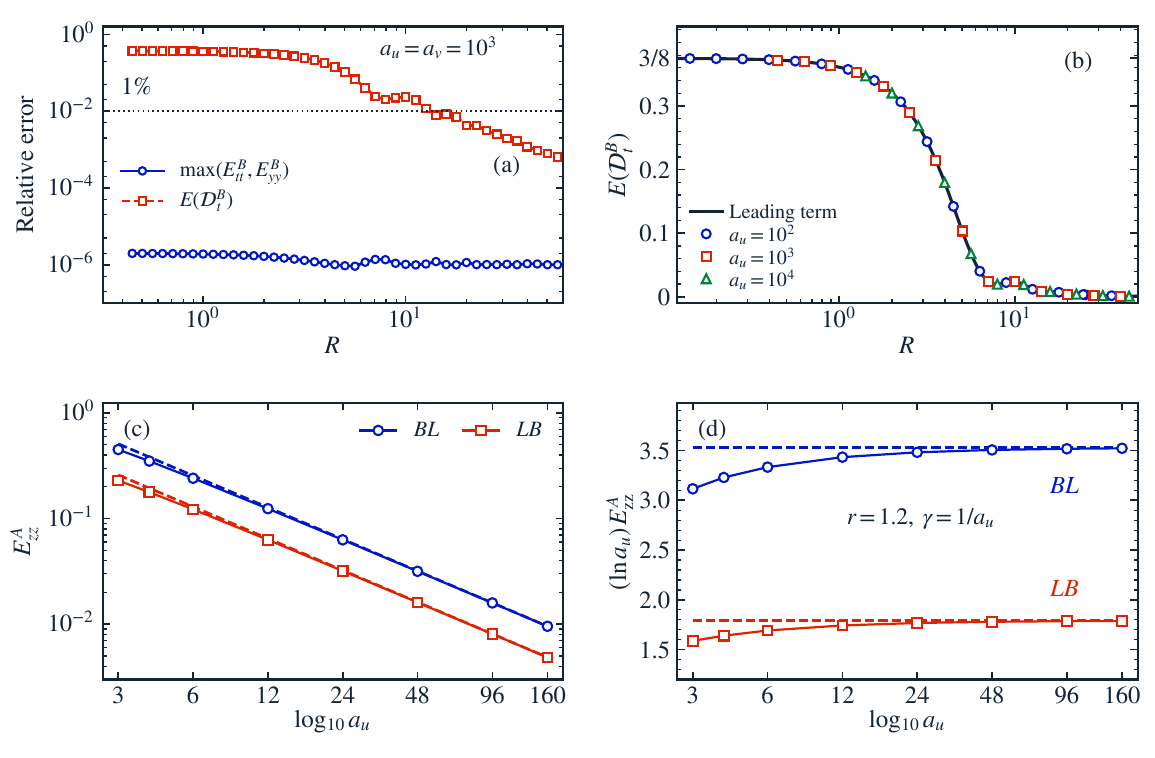}
\caption{Dependence of the fixed-angle error on the observable. (a) For the equal-distance breathing mode, the larger of the two relative errors in the astrometric cross correlations and the relative error in the angular-separation difference kernel. The dotted line marks $1\%$. (b) Leading term of Eq.~\eqref{eq:berr} and full results for three equal-distance pairs. (c),(d) At $r=1.2$ and $\gamma=1/a_u$ we compare the relative errors in the two ordered scalar timing kernels and their products with $\ln a_u$. Solid lines with symbols show the full results. Dashed curves give the leading terms of Eq.~\eqref{eq:slow} and the corresponding limits, respectively. The horizontal axis is $\log_{10}{a_u}$. Connecting lines guide the eye. Large distances test the asymptotic limits.}\label{fig:errors}
\end{figure*}

\subsection{Evaluation at a common absolute tolerance}\label{sec:cost}
\paragraph{Independent check of the full kernels}
We integrated Eq.~\eqref{eq:one} for 19 path-length pairs spanning $10^{-20}\le a_i\le100$, each at 11 angles including both collinear endpoints. Refining the grid from $96\times192$ to $140\times280$ changed the kernels by less than $8.85\times10^{-17}$. The 5016 values for these 209 configurations differed from independent closed forms evaluated at 157 and 206 digits by less than $6.08\times10^{-17}$. With the sufficient quadrature order of Appendix~\ref{app:sky} and a fixed tolerance, $2n_G^2\sim K_{\max}^2/2$, where $K_{\max}=\max(a_u,a_v,R)$. The number of terms in the closed forms is fixed. Direct double-precision evaluation without rearrangement met the tolerance for only 76 of the 182 configurations in Fig.~\ref{fig:time}.

\paragraph{Piecewise evaluation}
At exact collinearity we combine the numerators before using Eq.~\eqref{eq:axsum}. For other configurations with $\max(a_u,a_v)\le36$, Eq.~\eqref{eq:band} allows reuse of single-path expansion tables. We use power series when both path lengths are at most $1.2$ and otherwise a Chebyshev table extending to $12$ or $36$. For the remaining configurations with $10\le a_u,a_v\le12000$ and $h_\perp\le2$, we factor $s$ out of the mixed column and expand all four columns through $\xi^{14}$, where
\begin{equation}
 \xi=a_u a_v(1-q)=h_\perp^2/2.\label{eq:evalxi}
\end{equation}
Appendix~\ref{app:near_eval} bounds the near-alignment truncation errors by $1.13\times10^{-12}$ for the original kernels and $3.10\times10^{-12}$ for the reduced mixed kernels, excluding initialization and roundoff.

At collinearity and wherever we use no expansion, we reevaluate the rearranged closed forms from the original inputs. Set $u=\max(0,\lceil-\log_{10}a_{\min}\rceil)$ and $v=\max(0,\lceil\log_{10}a_{\max}\rceil-12)$. We start at $25+20\lceil(4u+2v)/20\rceil$ decimal digits and add 20 per step up to 345. We accept the higher of two successive finite evaluations if both the maximum change across the 24 kernels and the maximum error in rounding to double precision are at most $2.5\times10^{-11}$. Otherwise we increase precision or report failure at the cap. This test is empirical. Across 646 inputs covering branch boundaries and collinear endpoints the maximum observed absolute error was below $1.79\times10^{-12}$.

\paragraph{Paired timing measurements}
Figure~\ref{fig:time} uses $r=1,1.2$ and $a_u=1,3,10,30,100,300,10^3$. We take $10^{-6},10^{-5},10^{-4},\gamma_\star,10^{-3},10^{-2},0.1,1,\pi/2$ radians and the supplements of $0.1,10^{-2},\gamma_\star,10^{-6}$. All three methods use identical double-precision inputs and return 24 double-precision complex values checked against 155- and 205-digit closed forms. Equation~\eqref{eq:skybound} sets the quadrature order. We used one logical core of an AMD EPYC 9V74 with Python 3.12.16, NumPy 2.3.5, SciPy 1.17.0, and mpmath 1.3.0. After warm-up we interleaved the methods in random order for 11 rounds and took ratios of median times per configuration. Times include branch selection and precision checks, with no caching of kernel values.

For the 182 configurations the maximum absolute error of piecewise evaluation was below $8.10\times10^{-14}$. Once the common tables and quadrature nodes were available, piecewise evaluation was faster than sky quadrature for 179 configurations. The median ratio of quadrature time to piecewise evaluation time was 6.49. Retiming the 104 short-path cases separately gave median ratios of 6.78 with reuse (11 rounds) and 0.389 with rebuilding on every call (7 rounds, quadrature order known). Reuse can thus reverse the timing advantage for short paths.
\subsection{Choosing far-source and small-angle approximations by observable}\label{sec:domains}
Having checked the numerical evaluation of the full kernels, we now use them as references to assess the effect of omitting propagation terms. By Eq.~\eqref{eq:error} we require $\epsilon_{\mathcal A}\le10^{-2}$ for the specified kernel set. We evaluate the relative errors of the angular-separation difference kernel and the target cross spectrum separately.

\paragraph{Astrometric correlations and changes in angular separation}
For $r=1,1.2$ and $a_u=10^j$ with $j=2,\ldots,6$, we sample $\tau=3$ and $\tau=10^{k/10}$ for integers $-40\le k\le30$, retaining $\tau\le a_u$. The fixed-angle approximation meets the tolerance for all nonlongitudinal astrometric kernels in all 700 configurations. Adding the longitudinal correction in Eq.~\eqref{eq:layera} raises the number of configurations passing simultaneously for all astrometric kernels from 107 to 700. This fraction depends on sampling. At $a_u=100,\tau=10^{-4}$, changing $r$ from $1.2$ to $2$ increases the error from $0.00815$ to $0.0141$.

Even small individual errors can obscure the leading term of a difference. For the equal-distance breathing mode, Eqs.~\eqref{eq:bdiff} and \eqref{eq:berr} give, for $\eta_B<1/12$,
\[
 E(\mathcal D_{\mathrm t}^B)=\frac{|X_{\mathrm t}^B-1/12|}{X_{\mathrm t}^B}
 \le\frac{1/(3R^2)+\eta_B(a_u)}{1/12-\eta_B(a_u)} .
\]
Thus $a_u\ge100$ and $R\ge21$ suffice for a relative error below $1\%$. Conversely, as $a_u\to\infty$ with $R\to0$, the approximation underestimates the difference kernel by $3/8$. In Fig.~\ref{fig:errors}(a),(b), at $a_u=10^3,\tau=10^{-4}$ both astrometric cross correlations have relative errors below $2\times10^{-6}$, yet the angular-separation difference kernel is underestimated by $37.22\%$.

Floating-point cancellation requires separate treatment. At equal distances, cancel the constant term of the $\xi$ expansion before dividing by $2d$. Equation~\eqref{eq:BdiffTail} gives the truncation bound. For example, at $a_u=10^3,\gamma=10^{-8}$, subtracting separately rounded double-precision kernels gives zero, while direct evaluation of the difference gives $X_{\mathrm t}^B\simeq0.133333500232$. At unequal distances the constant term at alignment must be retained.
\paragraph{Timing and mixed correlations}
For the longitudinal mode use the matched expression in Eq.~\eqref{eq:match}. Near antialignment use $\nu=a_u(1+q)$ and restore the oscillatory term in Eq.~\eqref{eq:antiL} for the longitudinal timing kernel. For bounded $R$ retain the tensor and breathing coherence terms in Eqs.~\eqref{eq:pair-detail} and \eqref{eq:slope}. By Eq.~\eqref{eq:slopebound}, for $a_{\min}\ge1$ we have $|\varepsilon_B|\le2.75/a_{\min}$ and $|\varepsilon_T|\le(6.875+\ln a_{\min})/a_{\min}$. Thus $a_{\min}\ge1420$ suffices to keep the absolute errors of both reduced mixed kernels below $0.01$ at all angles.

For $V,BL,LB$, check both radial and transverse phases using Table~\ref{tab:log}. In Fig.~\ref{fig:errors}(c),(d), with $r=1.2$ and $\gamma=1/a_u$, even at $a_u=10^6$ the relative errors of the two ordered timing kernels are $24.1\%,12.2\%$, respectively, illustrating the slow convergence in Eq.~\eqref{eq:slow}. To assess slopes at alignment, test the reduced kernels using Eq.~\eqref{eq:mixbias}.
\paragraph{Joint cross spectra}
With the matched approximation for the longitudinal mode and the fixed-angle approximation for every other sector, all astrometric kernels meet the tolerance in all 700 configurations. Including timing and mixed correlations, the count passing for all 24 kernels rises from 66 with fixed-angle formulas alone to 163, still fewer than a quarter of the sample. For the example in Sec.~\ref{sec:freq} with a separation of $1^\circ$, at the same frequency this prescription gives a maximum normalized astrometric error in Eq.~\eqref{eq:error} of $0.00392$, whereas $\epsilon_{24}=0.51684$, set by $\Zg^{BL}$. Even if $C_{BL}=0$, we still have $d^V_{\mathrm{zz}}=0.34847$.

The maximum normalized kernel error does not directly bound the relative error in the target cross spectrum. For specified spectral weights, Eq.~\eqref{eq:psd} implies that the approximate one-sided cross spectrum $\widetilde P$ satisfies
\[
 |\widetilde P_{oo',uv}-P_{oo',uv}|
 \le B_P\equiv 2\sum_{A\in\mathcal K}|S_h^A|\,\Delta_{(A,oo')}.
\]
If $|\widetilde P|>B_P$, the reverse triangle inequality bounds the relative error by $B_P/(|\widetilde P|-B_P)$. Thus $0<|\widetilde P|$ and $101B_P\le|\widetilde P|$ suffice for a relative error of at most $1\%$. To choose an approximation in advance one must replace $\Delta_i$ by independently available upper bounds. Otherwise the test applies only after evaluation. If $B_P$ is integrable against the distance posterior in Eq.~\eqref{eq:dist}, the posterior mean of $B_P$ bounds the absolute error of the averaged cross spectrum. For nearly canceling spectral contributions, we recommend evaluating the required combination directly from the full closed forms.
\section{Discussion and conclusions}\label{sec:end}
We retained both emission terms to determine how finite source distances affect timing, astrometric, and mixed correlations. Exchange symmetry reduces 24 kernels to 21 representative expressions. Polarization completeness reduces the six spectral contributions to six auxiliary contractions. Integrating the common phases over azimuth and canceling the endpoint singularities gives the first unified real-space closed forms for the astrometric and mixed ORFs at arbitrary independent positive distances and angular separation. Equation~\eqref{eq:matrix} expresses all three types of correlations in terms of ten functions, with collinear values obtained by continuity. The five nonelementary terms combine into the same $\mathcal K_0$ in the tensor and vector sectors and cancel in the breathing sector. The double curl recovers the tensor and vector timing kernels from astrometry and imposes a zero integral on the great-circle components of all four scalar terms.

The location of the longitudinal projection determines the large-distance behavior at a fixed noncollinear angle. For fixed $r=a_v/a_u>0$, the $LB$ mixed kernel retains the logarithm from the redshift response, whereas $BL$ approaches a real function. A common decaying logarithmic correction cancels in their difference. If only the pulsar recedes, the mixed and astrometric $BL$ kernels can retain the same complex amplitude. Sweeping frequency for a noncollinear pair at fixed unequal distances forces at least one sign change in each of two quantities, the real part of the difference of the ordered timing kernels and the imaginary part of the timing kernel with the longitudinal projection on the farther source. The zeros need not coincide.

Near alignment, coherence between emission terms and overlap of enhanced longitudinal responses are governed by different scales. At a given frequency and fixed transverse phase $h_\perp>0$, reversing the finite radial phase difference $\delta$ preserves the spatial separation but conjugates the limiting tensor and breathing timing and reduced mixed kernels. At equal distances the coherence width is $O(a_u^{-1})$. Omitting coherence underestimates the mixed slopes at alignment by $20\%$ and $50\%$, respectively. The combination in Eq.~\eqref{eq:tbuniform} approaches $1/4$ uniformly.

Even at separations of many wavelengths, the two regions of enhanced longitudinal response can overlap within an angle of order $a_u^{-1/2}$ at fixed distance ratio. Missing this overlap can reverse the predicted signs of both real timing and real mixed correlations. The mixed peak grows as $\sqrt{a_u}$, yet its normalized height decays as $1/\sqrt{\ln a_v}$. Near antialignment only longitudinal timing requires an oscillatory correction of order unity. Along the paths in Eq.~\eqref{eq:pdef} with $p>1/2$, the relative errors of the fixed-angle vector and ordered scalar timing kernels cannot all vanish. At fixed $r\ne1$ the two ordered timing errors decay only as $1/\ln a_u$.

Convergence of individual kernels does not guarantee accurate differences. At equal distances the breathing astrometric kernels converge uniformly, but the relative error in the separation-change spectrum of this mode vanishes only as $R\to\infty$. The fractional underestimate approaches $3/8$ as $R\to0$. Take the first variation at nonzero angular separation and then let $a_u\to\infty$ and $\tau\to\tau_0<\infty$ at fixed $r>0$ and spectral weights. The normalized longitudinal astrometric correlations approach unity. For $S_h^{LL}>0$ and $(r,\tau_0)\ne(1,0)$ the first-order spectrum nevertheless has a positive limit due entirely to the longitudinal mode. At exact alignment we compare components in a common tangent frame. At fixed unequal distance ratio the limiting difference $D_L(r)=2Y_I(r)\tan\vartheta_r$ couples the timing phase to the imaginary astrometric correlation. At fixed $\delta$ all six differences vanish in the limit. Although $\tilde h_B=\sqrt2\,\tilde h_L$ cancels the local low-frequency astrometric response, the total scalar difference spectrum for aligned sources at unequal distances is positive for every nonzero positive semidefinite scalar spectrum, even where the interference term changes sign.

In joint covariance calculations one should preserve polarization order, average complex kernels over the joint distance posterior, and then include sampling, fitting, and noise~\cite{Jimenez}. The imaginary redshift--deflection cross spectrum determines the real residual--deflection cross spectrum. Along Eq.~\eqref{eq:pdef} with $p>1/2$, fixing $r=4$ cancels the constant term in the coefficient of $C_I$ in the real part of the reduced two-sided redshift--deflection cross spectrum. The corresponding residual coefficient retains a logarithmic factor. Relative astrometry~\cite{Vaglio} calls for direct evaluation of differences and control of errors in the observable spectrum. Combining short-path and near-alignment expansions with collinear rearrangement and adaptive precision met an absolute tolerance of $10^{-10}$ in all 182 benchmark configurations. After setup the median single-thread time ratio of sky quadrature to piecewise evaluation was 6.49. Rebuilding tables and nodes for each call usually favored direct quadrature for short paths.

\section*{Acknowledgments}
This work was supported by the National Natural Science Foundation of China under Grants No. 12575072, No. 12547101, and No. 125B2102, the Fundamental Research Funds for the Central Universities under Grant No. 2024IAIS-ZD009, and the National Key Research and Development Program of China under Grant No. 2021YFC2203004.
\appendix
\renewcommand{\thesection}{\Alph{section}}
\renewcommand{\thesubsection}{\thesection.\arabic{subsection}}
\numberwithin{equation}{section}
\begingroup
\setlength{\jot}{2.2pt}
\setlength{\abovedisplayskip}{4pt plus 1pt minus 1pt}
\setlength{\belowdisplayskip}{4pt plus 1pt minus 1pt}
\setlength{\belowdisplayshortskip}{3pt plus 1pt minus 1pt}
\section{Boundary conditions along the light ray and the observer's local frame}\label{app:opt}
We derive the propagation delay in Eq.~\eqref{eq:delay} and the local projection at reception in Eq.~\eqref{eq:one}. We use $x^0=ct$ and $\p_0=c^{-1}\p_t$. Primes denote derivatives with respect to the dimensionless affine parameter $\rho$. We work to first order in the perturbation and evaluate the fields and their partial derivatives along the unperturbed ray.

\textbf{Time delay.} We fix the reception event and the spatial coordinates of both endpoints, allowing the emission time to vary. Writing $x^\alpha=\bar x^\alpha+\Delta x^\alpha$, we have
\[
\begin{aligned}
 \bar x^\alpha&=(ct_0-L_u\rho,L_u\rho\uu),\\
 \Delta x^\alpha(0)&=0,\qquad
 \Delta x^\alpha(1)=(-c\,\delta T,\bm 0).
\end{aligned}
\]
Let $h_{uu}=u^iu^j h_{ij}$ and $h_{\bm l u}=l^i u^j h_{ij}$. The null condition $g_{\alpha\beta}x'^\alpha x'^\beta=0$ gives
\begin{align}
 (\Delta x^0+\uu\cdot\Delta\bm x)'&=-\tfrac12 L_u h_{uu},\nonumber\\
 c\,\delta T&=[\uu\cdot\Delta\bm x]_0^1
 +\tfrac12 L_u\int_0^1h_{uu}\,\dd\rho .
 \label{eq:null-detail}
\end{align}
The spatial displacement vanishes at both endpoints, so Eq.~\eqref{eq:null-detail} reduces to Eq.~\eqref{eq:delay}.

\textbf{Transverse deflection.} Let $k_{\rm ray}^\alpha=x'^\alpha/L_u$, with unperturbed value $\bar k^\alpha=(-1,\uu)$. By Eq.~\eqref{eq:wave}, the first-order connection satisfies
\[
\begin{aligned}
 \Gamma^i{}_{00}&=0,\qquad \Gamma^i{}_{0j}=\tfrac12\partial_0 h_{ij},\\
 \Gamma^i{}_{jk}&=\tfrac12(\partial_j h_{ik}+\partial_k h_{ij}-\partial_i h_{jk}).
\end{aligned}
\]
Along the unperturbed ray, $\dd/\dd\rho=L_u(-\partial_0+\uu\cdot\nabla)$. With $\bm l\cdot\Delta\bm x=L_u\mathcal B_p X_{\bm l}$, the transverse geodesic equation for a single plane wave becomes
\begin{align}
 \mathcal B_p X_{\bm l}''&=-L_u l_i\Gamma^i{}_{\alpha\beta}\bar k^\alpha\bar k^\beta\nonumber\\
 &=-h_{\bm l u}'+\tfrac12 L_u(\bm l\cdot\nabla)h_{uu}\nonumber\\
 &=\ii a_u\mathcal B_p\left(UE_{\bm l}-\tfrac12\zeta_{\bm l}H_u\right)
 \e^{-\ii a_uU\rho}.
 \label{eq:geo}
\end{align}

Applying $X_{\bm l}(0)=X_{\bm l}(1)=0$ and integrating by parts gives
\begin{align}
 X_{\bm l}'(0)&=-\int_0^1(1-\rho)X_{\bm l}''\,\dd\rho\nonumber\\
 &=-\big(UE_{\bm l}-\tfrac12\zeta_{\bm l}H_u\big)K_{a_u}.
\label{eq:slope-detail}
\end{align}

\textbf{Local projection.} Write $\bm h=(h_{ij})$. We choose the observer's orthonormal spatial coframe $\vartheta$ to coincide with the coordinate axes at zeroth order and set
\[
\begin{aligned}
 \vartheta^{\hat i}{}_j&=\delta^i_j+\tfrac12h_{ij},\qquad
 \vartheta^{\mathsf T}\vartheta=\bm 1+\bm h,\\
 \nabla_0\vartheta^{\hat i}{}_j&=\tfrac12\partial_0 h_{ij}-\Gamma^i{}_{0j}=0 .
\end{aligned}
\]
The coframe is therefore parallel transported along the observer's worldline. Since $k_{\rm ray}$ is past directed, the observed direction is $N^{\hat i}=[\vartheta^{\hat i}{}_j k_{\rm ray}^j/(-k_{\rm ray}^0)]_O$. As $\bm l\cdot\uu=0$, the first-order correction to the denominator drops out after projection, giving
\begin{align}
 \bm l\cdot\delta\uu
 &=\frac{\bm l\cdot\Delta\bm x'(0)}{L_u}+\tfrac12 h_{\bm l u}(O)\nonumber\\
 &=\mathcal B_p\big[X_{\bm l}'(0)+\tfrac12 E_{\bm l}\big].
 \label{eq:proj-detail}
\end{align}
Independent proper motions of the endpoints require corresponding changes to the boundary conditions and the observer's frame.
\section{Two path integrals and their angular projections}\label{app:mom}
\subsection{Single and double denominators}
We evaluate the two integrals in Eq.~\eqref{eq:QD} for $-1<q<1$. Appendix~\ref{app:collinear} takes the collinear limits of the full expressions.
In Eq.~\eqref{eq:Qpath} set $y_0=v-a_uq,\ \rho=\sqrt{y_0^2+a_u^2 S}>0$. The expression for $\hE'$ gives
\begin{align}
 \p_{y_0}[\hE(y_0+\rho)+\hE(y_0-\rho)]
 =2\ii\e^{\ii y_0} j_0(\rho).
\end{align}
At $v=0,a_v$, the two arguments $y_0\pm\rho$ take the values $(\tau,-\nu)$ and $(k_+,k_-)$, respectively. Thus $2Q=\e^{-\ii \tau}\Delta_4\hE$. Denoting the fractional distances along the two rays by $t,w$, respectively, we obtain
\[
 D=a_u a_v\int_0^1\!\dd t\int_0^1\!\dd w\,
 \e^{\ii(a_vw-a_ut)}j_0(|a_vw\vv-a_ut\uu|).
\]
Split the continuous integral along $w=t$. For $0\le w\le t$, set $v=a_vw$ and use Eq.~\eqref{eq:Qpath} with $a_u$ replaced by $a_ut$. Integration over $0\le v\le a_vt$ scales all four endpoints by $t$. This part gives $D_1=\ii a_u\int_0^1 Q(a_ut,a_vt,q)\,\dd t$. Exchanging the endpoints and taking the complex conjugate gives the other part. Hence $D=D_1+D_1^\sharp$, with
\begin{align}
 2dD_1=\ii \tau\int_0^1\e^{-\ii \tau t}\Delta_4[\hE(t\,\cdot)]\,\dd t .
\end{align}
Here $\Delta_4$ acts on the four endpoints in Eq.~\eqref{eq:arg}. Using $t\p_t\hE(z\,t)=\e^{\ii zt}-1$ and integrating by parts gives
\begin{align}
 \ii \tau\int_0^1\e^{-\ii \tau t}\hE(z\,t)\,\dd t
   =\hE(z-\tau)-\hE(-\tau)-\e^{-\ii \tau} \hE(z).
\end{align}
The lower boundary term vanishes because $\hE(0)=0$. Applying $\Delta_4$ cancels $\hE(-\tau)$ and yields $2dD_1=\Delta_4\hE_\tau-2Q$. Adding the contribution from $D_1^\sharp$ gives Eq.~\eqref{eq:QD} for $D$.

\subsection{Single-endpoint integrals and plane-wave averages}\label{app:onepath}
For nonnegative integers $j$, let $B_j^{\mathrm w}(z)=\frac12\int_0^2 W^j\e^{-\ii z W}\dd W$. Integration by parts for $z\ne0$ and direct integration for $z=0$ give
\begin{align}
 B_j^{\mathrm w}(z)
 &=\frac{j!}{2(\ii z)^{j+1}}
 \left[1-\e^{-2\ii z}\sum_{l=0}^{j}\frac{(2\ii z)^l}{l!}\right],\nonumber\\
 B_j^{\mathrm w}(0)&=2^j/(j+1).\label{eq:bjw}
\end{align}
For a real vector $\bm k$ with $z=|\bm k|$, we use the notation of Eq.~\eqref{eq:By} for $J_n$ to write
\begin{align}
 \av{n_i\e^{\ii\nn\cdot\bm k}}&=\ii k_iJ_1(z),\nonumber\\
 \av{n_i n_j\e^{\ii\nn\cdot\bm k}}&=\delta_{ij}J_1(z)-k_ik_jJ_2(z).
 \label{eq:plane}
\end{align}

Take $\bm k$ as the polar axis. Integration by parts yields the second moment $j_0-2J_1$ parallel to the axis and $J_1$ along either perpendicular direction. Substituting $j_0-3J_1=-z^2J_2$ gives the result, extended to $z=0$ by continuity.
\subsection{Angular projections away from collinearity}\label{app:closure}
Set $\kappa=1+q,\ \lambda_u=\alpha+q\beta,\ \lambda_v=\beta+q\alpha$. The spherical Bessel recurrences and Eqs.~\eqref{eq:simple} and \eqref{eq:By} give
\begin{align}
 \Za&=(\WZ-\WC)/R^2,\quad
 \Zb=(3\Za-\WZ)/R^2,\nonumber\\
 e_u&=\frac{1-X_u}{2\alpha},\quad
 \Ju=\frac{(1+X_u)/2-e_u}{\alpha^2}.
 \label{eq:baux}
\end{align}
At the second endpoint, $e_v=e_u^\sharp,\ \Jv=\Ju^\sharp$.
At fixed $a_u,a_v$, primes denote derivatives with respect to $q$ and commute with $\sharp$. Using $R'=-a_u a_v/R$, $k_\pm'=-a_u\mp a_u a_v/R$, and $k_+k_-=-a_u^2S$, we substitute $\hE'(z)=(\e^{\ii z}-1)/z$ into Eq.~\eqref{eq:QD} to obtain
\begin{align}
 \WC'&=\AB\WZ,\qquad \WZ'=\AB\Za,\nonumber\\
 SR_Q&=-\kappa/2+dX_u/2+q\WC+\lambda_u\WZ,\nonumber\\
 Q'&=\alpha Q+R_Q .
 \label{eq:qder}
\end{align}
With $k_\pm-\tau=a_v-a_u\pm R$ and $\hE(-z)=\hE(z)^*$, combining $D_1,D_1^\sharp$ gives
\begin{align}
 dD={}&-\LI-\MI-Q-Q^\sharp\nonumber\\
 &-\hE(a_v-a_u+R)-\hE(a_v-a_u-R).
 \label{eq:Ddirect}
\end{align}
Let $L_0=\WC-(X_u+X_v)/2$. From $(a_v-a_u+R)(a_v-a_u-R)=-2{a_u}{a_v}d$ and Eq.~\eqref{eq:qder} we find
\[
\begin{aligned}
 d\,\p_q\!\sum_\pm\hE(a_v-a_u\pm R)&=1-\WC-(\alpha+\beta)\WZ,\\
 d(R_Q+R_Q^\sharp)&=\WC-1+(\alpha+\beta)\WZ-dL_0/\kappa .
\end{aligned}
\]
Differentiating Eq.~\eqref{eq:Ddirect}, substituting these identities, and using $S=d\kappa$ gives
\begin{equation}
 \boxed{SD'=\kappa(D-\alpha Q-\beta Q^\sharp)+L_0}\,.
 \label{eq:dder}
\end{equation}
\section{Finite-distance closed forms for all polarizations and observable pairs}\label{app:direct}
For $a_u,a_v>0$ and $-1<q<1$ we use the conventions of Sec.~\ref{sec:finite}, namely $\alpha=\ii a_u$, $\beta=-\ii a_v$, and $f^\sharp(a_u,a_v,q)=f(a_v,a_u,q)^*$. Combine the projections in Eq.~\eqref{eq:basis} to form the six rows of $\mathsf H$. In Eq.~\eqref{eq:matrix} multiply on the left by $\mathsf M$ and restore the column factors. Appendix~\ref{app:collinear} treats collinear and nearly collinear directions.

\subsection{Path projections and auxiliary contractions}\label{app:projections}
At removable singularities we use the continuous values in Eq.~\eqref{eq:path}. Write $\zeta=\zeta_{\bm l}$ and set
\begin{align}
 E_u&=\e^{-\alpha U},\qquad \Phi_u=1-E_u,\qquad
 h_u=\Phi_u/U,\nonumber\\
 K_u&=(1-h_u/\alpha)/U,\quad f_u=2h_u/\alpha-1,\nonumber\\
 w_u&=xh_u,\qquad p_u=2w_u/\alpha-x,\qquad c_u=1-2K_u .
 \label{eq:rayC}
\end{align}
For the conjugate response at the second endpoint, substitute $(y,W,\beta,\vv,\bm l')$ for $(x,U,\alpha,\uu,\bm l)$ and use the projection $\zeta_{\bm l'}$. Inserting the four auxiliary tensors into Eq.~\eqref{eq:one} gives
\begin{equation}
\renewcommand{\arraystretch}{1.24}
\begin{array}{c|cc}
 &2Z & 2A_{\bm l}\\ \hline
 B&(1-x)\Phi_u&\zeta(1-\Phi_u/\alpha)\\
 J&h_u&\zeta K_u\\
 \mathrm W&2w_u\uu&p_u\bm l+\zeta c_u\uu\\
 \mathrm F&h_u\uu\uu&f_u\bm l\uu+\zeta K_u\uu\uu .
\end{array}
\label{eq:raytable}
\end{equation}
In row $\mathrm W$ we suppress the dot product with $\bm e$ and contract the vectors at the two endpoints. In row $\mathrm F$ we suppress the polarization tensor and contract the endpoints with $\delta_{ik}\delta_{jl}+\delta_{il}\delta_{jk}$. The $B,J$ rows also enter cross terms in the order set by the observables.

Let $\varphi\psi$ denote the product $\varphi(x)\psi(y)$, e.g., $EK=E_uK_v$. With $A_1=x-qy$ and $A_2=y-qx$ we have $\zeta_{\mathrm t,u}=A_2/s$ and $\zeta_{\mathrm t,v}=-A_1/s$. Define
\begin{align}
 M_{\varphi\psi}&=\av{\varphi\psi},\qquad
 Y_{\varphi\psi}=\av{\zeta_{\mathrm y}^2\varphi\psi},\nonumber\\
 U_{\varphi\psi}&=\av{A_1\varphi\psi}/S,\qquad
 V_{\varphi\psi}=\av{A_2\varphi\psi}/S,\nonumber\\
 T_{\varphi\psi}&=\av{(\zeta_{\mathrm t,u})(\zeta_{\mathrm t,v})\varphi\psi}
 =-\av{A_1A_2\varphi\psi}/S .
 \label{eq:angularC}
\end{align}
Reflection symmetry gives $\av{\nn\varphi\psi}=U_{\varphi\psi}\uu+V_{\varphi\psi}\vv$. Using $\zeta_{\mathrm y}^2=1-(xA_1+yA_2)/S$ then yields
\begin{align}
 \av{(\zeta_{\mathrm t,v})\varphi\psi}&=-sU_{\varphi\psi},\nonumber\\
 Y_{\varphi\psi}&=M_{\varphi\psi}-U_{x\varphi,\psi}-V_{\varphi,y\psi}.
\end{align}
The azimuthal derivative about $\bm w$ is $L_{\bm w}=(\bm w\times\nn)\cdot\nabla_{\nn}$, hence
\[
\begin{array}{c|ccc}
 &x&y&\zeta_{\mathrm y}\\ \hline
 L_{\vv}&s\zeta_{\mathrm y}&0&-A_1/s\\
 L_{\uu}&0&-s\zeta_{\mathrm y}&A_2/s
\end{array}
\]
The path functions are smooth everywhere. For fixed $a_u,a_v$ and $q$ in a compact subinterval of $(-1,1)$, the following angular derivatives are uniformly bounded over the sky, so differentiation under the integral is justified. Rotational invariance gives $\av{L_{\vv}(\zeta_{\mathrm y} E_uK_v)}=0$, or
\[
 0=-sU_{EK}-\alpha sY_{EK}.
\]
Hold $\uu$ fixed and rotate $\vv$ along the great circle through both sight lines. Then $S\p_q y=A_1$ and $\p_q\zeta_{\mathrm y}=0$. Using $\p_yh_v=\beta(K_v-h_v)$ gives
\[
 D'=\beta(U_{hK}-U_{hh}),\quad
 Q'=\beta(U_{EK}-U_{Eh}).
\]
Rotating $\uu$ instead gives $Q'=-\alpha V_{Eh}$. Now integrate $\zeta_{\mathrm y} h_u h_v$ about $\vv,\uu$ in turn and integrate $\zeta_{\mathrm y} h_u\p_yh_v$ by parts in azimuth about $\vv$ to obtain
\[
\begin{aligned}
 \av{\zeta_{\mathrm y}^2(\p_x h_u)h_v}&=U_{hh},\quad
 \av{\zeta_{\mathrm y}^2 h_u\p_yh_v}=V_{hh},\\
 \av{\zeta_{\mathrm y}^2(\p_x h_u)\p_y h_v}
 &=\av{A_1h_u\p_y h_v}/S=D'.
\end{aligned}
\]
It remains to find the tangential projections of $E_uK_v$ and $K_uK_v$. Take $\varphi=E_u$ or $K_u$. With $L_{\uu}A_1=qs\zeta_{\mathrm y}$ and $S Y_{\varphi K}'=\av{\zeta_{\mathrm y}^2 A_1\varphi\,\p_yK_v}$, the identity $\av{L_{\uu}(\zeta_{\mathrm y} A_1\varphi K_v)}=0$ gives
\begin{equation}
 T_{\varphi K}=qY_{\varphi K}-S Y_{\varphi K}'
              =-qY_{\varphi K}-(S Y_{\varphi K})' .
 \label{eq:projrule}
\end{equation}

\subsection{Explicit angular projections}\label{app:scalars}
Let $m_u=\av{w_u}=1-e_u-\LI$, $m_v=m_u^\sharp$, and $X_{Eh}=\av{xE_u h_v}$. From $yh_v=1-E_v-h_v$ and $V_{Eh}=-Q'/\alpha$,
\[
\begin{aligned}
 qU_{Eh}+V_{Eh}&=\av{yE_uh_v}=e_u-\WZ-Q,\\
 \alpha S qU_{Eh}&=\alpha S(e_u-\WZ)+SR_Q\\
 &=q[\WC+\lambda_v\WZ-(\kappa+dX_u)/2].
\end{aligned}
\]
The last step uses Eq.~\eqref{eq:qder}. Cancel $q\ne0$ for $q$ and extend to $q=0$ by continuity. Using $X_{Eh}=U_{Eh}+qV_{Eh}$ gives
\begin{align}
 SU_{Eh}&=\big[\WC+\lambda_v\WZ-(\kappa+dX_u)/2\big]/\alpha,\nonumber\\
 X_{Eh}&=-qQ+\big[\WC+\beta\WZ-(1+X_u)/2\big]/\alpha .
 \label{eq:EhC}
\end{align}
At fixed $y$, the azimuthal mean of $x$ is $qy$, so $U_{1K}=0$. Using $w_u=1-E_u-h_u$ and the identities in Appendix~\ref{app:projections} gives
\begin{align}
 SU_{hh}&=\MI-Q-q(\LI-Q^\sharp)-dD,\nonumber\\
 U_{EK}&=U_{Eh}+Q'/\beta,\quad U_{hK}=U_{hh}+D'/\beta,\nonumber\\
 U_{wK}&=-U_{EK}-U_{hK}.
 \label{eq:UC}
\end{align}
From $\av{\zeta_{\mathrm y}^2}_{\phi|y}=(1-y^2)/2$, $(1+y)K_v=1-h_v/\beta$, and $Y_{EK}=-U_{EK}/\alpha$,
\begin{align}
 Y_{1K}&=[1-(\MI-m_v)/\beta]/2,\nonumber\\
 SY_{EK}&=-SU_{Eh}/\alpha-S(\alpha Q+R_Q)/(\AB).
 \label{eq:YC}
\end{align}
Expand $K_u=h_u+\p_x h_u/\alpha$ and its counterpart at the second endpoint. The three integrations by parts in Appendix~\ref{app:projections} give
\[
 Y_{KK}=Y_{hh}+U_{hh}/\alpha+V_{hh}/\beta+D'/(\AB).
\]
Use $U_{wh}=-U_{Eh}-U_{hh}$ and $V_{hw}=U_{wh}^\sharp$ to eliminate $Y_{hh}=D-U_{wh}-V_{hw}$. Set $\mathcal A_u=U_{Eh}+(1+1/\alpha)U_{hh}$. Equation~\eqref{eq:dder} then gives
\begin{equation}
\begin{aligned}
 SY_{KK}={}&S(D+\mathcal A_u+\mathcal A_u^\sharp)\\
 &+\big[\kappa(D-\alpha Q-\beta Q^\sharp)+L_0\big]/(\AB).
\end{aligned}
 \label{eq:KKC}
\end{equation}
Use Eqs.~\eqref{eq:EhC} and \eqref{eq:UC} for $SU_{Eh},SU_{hh}$ and Eq.~\eqref{eq:qder} for $SR_Q$. Substitute into Eqs.~\eqref{eq:YC} and \eqref{eq:KKC}, then use Eq.~\eqref{eq:projrule} for $T_{EK},T_{KK}$. Only the first angular derivatives in Eqs.~\eqref{eq:qder} and \eqref{eq:dder} and their counterparts under endpoint exchange are needed. For example,
\[
 (SR_Q)'=-(1+X_u)/2+\WC+q\WC'+\beta\WZ+\lambda_u\WZ'.
\]
At fixed $y$, $\av{x(x-qy)}_{\phi|y}=S(1-y^2)/2$, so $U_{xK}=Y_{1K}$. Also $T_{1K}=qY_{1K}$.
Since $\av{x E_u}=-\alpha\Ju$, set $\ell_u=\av{xw_u}=\alpha\Ju-m_u$ and $\ell_v=\ell_u^\sharp$ to obtain
\begin{align}
 M_{\Phi\Phi}&=1-e_u-e_v+\WZ,\nonumber\\
 M_{ww}&=M_{\Phi\Phi}-\LI-\MI+Q+Q^\sharp+D,\nonumber\\
 M_{ff}&=1-2\LI/\alpha-2\MI/\beta+4D/(\AB),\nonumber\\
 M_{pp}&=4M_{ww}/(\AB)-2q(\ell_u/\alpha+\ell_v/\beta)+q/3,\nonumber\\
 U_{pc}&=2(\ell_u-2U_{wK})/\alpha-1/3+2Y_{1K},\nonumber\\
 Y_{cc}&=1/3-2[Y_{1K}+(Y_{1K})^\sharp]+4Y_{KK},\nonumber\\
 T_{cc}&=q\{1/3-2[Y_{1K}+(Y_{1K})^\sharp]\}+4T_{KK}.
 \label{eq:restC}
\end{align}

\subsection{Six contractions and twenty-four correlation kernels}\label{app:rows}
In Eq.~\eqref{eq:matrix} denote the elements of $\mathsf M\mathsf H$ by $G^A_{oo'}$. Then
\begin{equation}
 \Gamma^A_{oo'}=\frac{\eta_{oo'}}4 G^A_{oo'},\qquad
 G^A_{oo'}=c_A^{\rm pol}(\mathcal P^A_{oo'}+\mathcal H^A_{oo'}).
 \label{eq:GC}
\end{equation}
For $\mathrm{zt}$ the first endpoint supplies the redshift and the second supplies the deflection projected with $\zeta_{\mathrm t,v}=-A_1/s$.

\paragraph{Breathing polarization}
For the breathing mode, $H_u=1-x^2$ cancels the directional denominator. Equation~\eqref{eq:one} gives
\begin{align}
 Z_B(a_u,x)&=\tfrac12(1-x)(1-\e^{-\ii a_uU}),\nonumber\\
 A_{\bm l,B}(a_u,x)&=\tfrac12\zeta_{\bm l}
       \big[c_{a_u}-\ii\e^{-\ii a_uU}/a_u\big],\quad c_{a_u}=1+\ii/a_u.
 \label{eq:bone}
\end{align}

Write $z=|\bm k|$, $k_u=\bm k\cdot\uu$, $k_v=\bm k\cdot\vv$, and $k_t=\bm k\cdot\tf_v$. Applying Eq.~\eqref{eq:plane} with weights $(1-x)(1-y)$ and $(1-x)(\nn\cdot\tf_v)$ gives the plane-wave averages
\begin{align}
 Q^B(\bm k)&=j_0(z)+[q-\ii(k_u+k_v)]J_1(z)-k_uk_vJ_2(z),\nonumber\\
 M^B(\bm k)&=(s+\ii k_t)J_1(z)+k_uk_tJ_2(z).
 \label{eq:polyB}
\end{align}
For the four pairings of the endpoint phases take
\[
 (\bm k_0,\bm k_1,\bm k_2,\bm k_3)
 =(\bm0,-a_u\uu,a_v\vv,a_v\vv-a_u\uu).
\]
Define $Q_j^B=Q^B(\bm k_j)$, $M_j^B=M^B(\bm k_j)$, $\chi_{a_u}=\e^{-\ii a_u}$, and $\chi_{a_v}=\e^{-\ii a_v}$. The four terms correspond to the observer, the first emitter, the second emitter, and both emitters, respectively. Equation~\eqref{eq:bone} yields
\begin{align}
 4\Zg^B={}&Q_0^B-\chi_{a_u}Q_1^B-\chi_{a_v}^*Q_2^B+\chi_{a_u}\chi_{a_v}^*Q_3^B,\nonumber\\
 4\Zt^B={}&c_{a_v}^*(M_0^B-\chi_{a_u}M_1^B)\nonumber\\
 &+\ii \chi_{a_v}^*(M_2^B-\chi_{a_u}M_3^B)/a_v .
 \label{eq:breath}
\end{align}
For the two astrometric components use Eqs.~\eqref{eq:bone} and \eqref{eq:plane} directly. All four wave vectors satisfy $\bm k\cdot\yf=0$. Only $\bm k_3$ has a nonzero product of projections onto the two in-plane tangents, equal to $a_u a_v\,s^2$.
For $\bm k=-\mu_1{a_u}\uu+\mu_2{a_v}\vv$ with $\mu_1,\mu_2\in\{0,1\}$ we have $k_t/s=\mu_1{a_u}$. Using Eq.~\eqref{eq:baux} to combine the phases in Eq.~\eqref{eq:breath} gives
\begin{align}
 G^B_{\mathrm{zz}}={}&M_{\Phi\Phi}-(1+q)[\alpha\Ju+\beta\Jv-(\alpha+\beta)\Za]\nonumber\\
 &+q[1/3-e_u-e_v+2(\Ju+\Jv)+\Za]\nonumber\\
 &+\lambda_u\lambda_v\Zb,\nonumber\\
 G^B_{\mathrm{zt}}={}&(1-1/\beta)[1/3-e_u+(2-\alpha)\Ju]\nonumber\\
&+[\Jv-(1+\alpha)\Za-\alpha\lambda_u\Zb]/\beta .
 \label{eq:BC}
\end{align}
Equation~\eqref{eq:By} gives both astrometric components with $G^B_{oo}=4\Gamma^B_{oo}$.
\paragraph{Ordered pairs of scalar projections}
For $BJ$ we have $G_{\mathrm{zt}}^{BJ}=-U_{(1-x)\Phi,K}$. Equation~\eqref{eq:angularC} and $(1+y)K_v=1-h_v/\beta$ give
\begin{align}
 U_{(1-x)\Phi,K}&=\kappa U_{\Phi K}+Y_{\Phi K}\nonumber\\
 &\quad-M_{\Phi,1-h_v/\beta}+V_{\Phi,1-h_v/\beta}.
\end{align}
Substitution of Eqs.~\eqref{eq:EhC}--\eqref{eq:YC} and $T_{EK}$ yields
\begin{align}
 G_{\mathrm{zz}}^{BJ}&=\MI-Q-qm_v+X_{Eh},\nonumber\\
 G_{\mathrm{zt}}^{BJ}&=(1+q)U_{EK}-Y_{1K}+Y_{EK}+1-e_u\nonumber\\
 &\quad-(\MI-Q-m_v-Q'/\alpha)/\beta,\nonumber\\
 G_{\mathrm{yy}}^{BJ}&=(1-1/\alpha)Y_{1K}+Y_{EK}/\alpha,\nonumber\\
 G_{\mathrm{tt}}^{BJ}&=q(1-1/\alpha)Y_{1K}+T_{EK}/\alpha .
 \label{eq:BJC}
\end{align}
Conjugation after endpoint exchange determines the same-component kernels for $JB$. For $\mathrm{zt}$, the azimuthal average at fixed $x$ gives $\av{(x-qy)h_u}/S=m_u$. Using $Q^\sharp=\av{h_u E_v}$ and $S\p_q y=x-qy$, we find
\[
 \av{(x-qy)h_u E_v}/S=-(Q')^\sharp/\beta .
\]
Substituting $\zeta_{\mathrm t,v}=-(x-qy)/s$ into Eq.~\eqref{eq:raytable}, row $B$, gives
\[
 G^{JB}_{\mathrm{zt}}=-\av{(x-qy)h_u[1-(1-E_v)/\beta]}/S .
\]
Then using row $J$ with $2A_{\bm l}=\zeta K_u$ yields
\begin{align}
 G_{oo}^{JB}&=(G_{oo}^{BJ})^\sharp,\qquad o=\mathrm z,\mathrm t,\mathrm y,\nonumber\\
 G_{\mathrm{zt}}^{JB}&=(1/\beta-1)m_u+(Q')^\sharp/\beta^2,\nonumber\\
 \bm G^{JJ}&=(D,-U_{hK},T_{KK},Y_{KK}).
 \label{eq:JBC}
\end{align}

\paragraph{Vector and completeness contractions}
From $\av{y}_{\phi|x}=qx$ and $U_{1K}=0$,
\[
 \begin{aligned}
 M_{wp}&=2M_{ww}/\beta-q\ell_u,\quad U_{wc}=\ell_u-2U_{wK},\\
 M_{hf}&=2D/\beta-\LI,\quad U_{fK}=2U_{hK}/\alpha .
 \end{aligned}
\]
Pair the entries of Eq.~\eqref{eq:raytable}. In the mixed term for $\mathrm W$, the contributions proportional to $\ell_u$ cancel, giving
\begin{align}
 G_{\mathrm{zz}}^{\mathrm W}&=4qM_{ww},\qquad G_{\mathrm{zt}}^{\mathrm W}=4(qU_{wK}-M_{ww}/\beta),\nonumber\\
 G_{\mathrm{tt}}^{\mathrm W}&=qM_{pp}-S[U_{pc}+(U_{pc})^\sharp]+qT_{cc},\nonumber\\
 G_{\mathrm{yy}}^{\mathrm W}&=M_{pp}+qY_{cc},\label{eq:WC}\\
 G_{\mathrm{zz}}^{\mathrm F}&=2q^2D,\qquad G_{\mathrm{zt}}^{\mathrm F}=2q(\LI-2D/\beta-qU_{hK}),\nonumber\\
 G_{\mathrm{tt}}^{\mathrm F}&=(2q^2-1)M_{ff}+2q^2T_{KK}\nonumber\\
 &\quad-4qS[U_{hK}/\alpha+(U_{hK})^\sharp/\beta],\nonumber\\
 G_{\mathrm{yy}}^{\mathrm F}&=qM_{ff}+2q^2Y_{KK}.\label{eq:FC}
\end{align}
Inserting these rows into Eq.~\eqref{eq:matrix} gives all the kernels. For example,
\begin{align}
 \Zt^L&=\tfrac{s}{2}(-U_{hK}-G_{\mathrm{zt}}^{BJ}-G_{\mathrm{zt}}^{JB}+G_{\mathrm{zt}}^B),\nonumber\\
 \Zt^{BL}-\Zt^{LB}&=\tfrac{s}{2\sqrt2}(G_{\mathrm{zt}}^{BJ}-G_{\mathrm{zt}}^{JB}).
 \label{eq:ztC}
\end{align}
At $(a_u,a_v,\gamma)=(3,5,\pi/3)$, the three mixed kernels are
\begin{align}
 \Zt^L&\simeq0.11448297+0.01638249\ii,\nonumber\\
 \Zt^{BL}&\simeq0.01313522+0.05778565\ii,\nonumber\\
 \Zt^{LB}&\simeq0.04825250+0.11556478\ii .
 \label{eq:valuesC}
\end{align}
These values test both the orientation of the tangent basis and the order of the scalar kernels.

\paragraph{Exponential-integral coefficients of the ordered scalar kernels}
For $0<\gamma<\pi$, Eq.~\eqref{eq:ten} gives $c_{BL}^{\rm pol}=c_{LB}^{\rm pol}=\sqrt2$. The exponential-integral terms in the four $BL$ columns involve only $\MI,Q$,
\begin{align}
 \mathcal H^{BL}_{\mathrm{zz}}&=\kappa (\MI-Q),\nonumber\\
 \beta\mathcal H^{BL}_{\mathrm{zt}}&=(\alpha \kappa +1)Q-\MI,\nonumber\\
 \AB\mathcal H^{BL}_{\mathrm{tt}}&=q(1-\alpha)\MI+(\alpha S-q)Q,\nonumber\\
 \AB\mathcal H^{BL}_{\mathrm{yy}}&=(1-\alpha)\MI-Q .
 \label{eq:ordH}
\end{align}
whereas the mixed $LB$ entry involves only $\LI,Q^\sharp$,
\begin{equation}
 \beta\mathcal H^{LB}_{\mathrm{zt}}=(\beta-1)\LI+Q^\sharp .
 \label{eq:ordmix}
\end{equation}

\begin{proof}[Proof of Eqs.~\eqref{eq:ordH} and \eqref{eq:ordmix}]
By the convention following Eq.~\eqref{eq:ten}, $G^{BL}/\sqrt2\doteq G^{BJ}$ and $G^{LB}/\sqrt2\doteq G^{JB}$. Equations~\eqref{eq:qder} and \eqref{eq:EhC}--\eqref{eq:YC} imply $Q'\doteq\alpha Q$, $U_{Eh}\doteq0$, and $\beta(Y_{1K},Y_{EK})\doteq(-\MI,-Q)$. Equation~\eqref{eq:projrule} thus gives $\beta T_{EK}\doteq(\alpha S-q)Q$. In the mixed column of Eq.~\eqref{eq:BJC}, $\beta Y_{EK}+Q+Q'/\alpha\doteq Q$, and the remaining two terms give $\alpha(1+q)Q-\MI$.
For the remaining components, substitute directly into Eqs.~\eqref{eq:BJC} and \eqref{eq:JBC} and extract the exponential-integral terms as in Eq.~\eqref{eq:ten}.
\end{proof}
\subsection{Continuous values at collinearity}\label{app:collinear}
Fix $a_u,a_v>0$. The integral in Eq.~\eqref{eq:eint} extends $\hE$ to an entire function. In Eqs.~\eqref{eq:QD} and \eqref{eq:Ddirect} the sum of the two terms involving $\pm R$ contains only even powers of $R$. Thus $Q,dD$ are analytic near $q=\pm1$. Boundedness of the path responses makes the singularity of $D$ at alignment removable. Equation~\eqref{eq:Ddirect} directly gives $D(-1)$. In Eq.~\eqref{eq:dder} setting $q=1$ gives $D(1)$.

Put $\varepsilon=\pm1$ and $t=1-\varepsilon q$, so $S=2t-t^2$. For $P$ analytic at the endpoint and satisfying $P(\varepsilon)=0$, let $[P]_\varepsilon$ denote half the linear coefficient of $P(\varepsilon(1-t))$, i.e., the endpoint value of $P/S$. Combining the terms on the right of Eqs.~\eqref{eq:qder}, \eqref{eq:EhC}, and \eqref{eq:UC} before extracting coefficients gives
\begin{equation}
 \boxed{\begin{aligned}
 Q'&=\alpha Q+[SR_Q]_\varepsilon,\\
 (1+3\varepsilon)D'&=\kappa[\alpha Q'+\beta (Q')^\sharp]\\
 &\quad-D+\alpha Q+\beta Q^\sharp-\AB\WZ,\\
 U_{Eh}&=[SU_{Eh}]_\varepsilon,\quad U_{hh}=[SU_{hh}]_\varepsilon .
 \end{aligned}}\label{eq:axsum}
\end{equation}
The constant terms in the numerators of $[SR_Q]_\varepsilon,[SU_{Eh}]_\varepsilon,[SU_{hh}]_\varepsilon$ cancel by Eqs.~\eqref{eq:axdef} and \eqref{eq:ax}. The second identity follows from the linear term in Eq.~\eqref{eq:dder} since $1+3\varepsilon\ne0$. Use Eq.~\eqref{eq:UC} for $U_{EK},U_{hK}$ and then use
\[
 Y_{EK}=-U_{EK}/\alpha,\qquad
 Y_{KK}=D+\mathcal A_u+\mathcal A_u^\sharp+D'/(\AB)
\]
to recover the columns of Appendix~\ref{app:rows} for $\mathrm{zz},\mathrm{yy}$ and the reduced mixed kernel. At exact collinearity $\Zt^A=0$ and $\Tg^A=\varepsilon\Yg^A$, so $T_{KK}$ is unnecessary. When $R=0$, $(\Za,\Zb)=\mathcal X_{uv}(1/3,1/15)$.

\paragraph{Three common functions at alignment}
In Eq.~\eqref{eq:alignedSix}, $h_T$ follows directly from Eq.~\eqref{eq:p}. For the common integration variable $u=U=W$ we have $\Phi(u)=\mathfrak d_{uv}(1-\e^{\ii z u})$. Using $N_V/(8u^2)=(2/u-5+4u-u^2)/2$ and denoting the single-endpoint moments in Eq.~\eqref{eq:bjw} by $B_j^{\mathrm w}$, we obtain the functions
\begin{align}
 \mathcal A_V(z)&=\tfrac12\int_0^2(2/u-5+4u-u^2)(1-\e^{\ii zu})\,\dd u
      \label{eq:AVint}\\
 &=-\hE(2z)-7/3+B_2^{\mathrm w}(-z)\nonumber\\
 &\quad-4B_1^{\mathrm w}(-z)+5B_0^{\mathrm w}(-z),\nonumber\\
 \mathcal A_\Sigma(z)&=\frac{\e^{2\ii z}-1-2\ii z}{8}-\frac{\ii z}{4}\hE(2z).\label{eq:AVform}
\end{align}
Here $\mathcal A_V$ gives $h_V=\mathfrak d_{uv}\mathcal A_V$. To derive $\mathcal A_\Sigma$, use $4N_T+N_V+N_L=2$. It follows that $4h_T+h_V+H_{\mathrm{zz}}^L=\mathcal S_2$, with
\begin{equation}
 \mathcal S_X(a_u,a_v)=\frac14\int_0^X\!\Phi(u)\frac{\dd u}{u^2}
 =\frac2X h_\Sigma(a_uX/2,a_vX/2).
 \label{eq:finiteSigma}
\end{equation}
Since $\Phi(u)=O(u^2)$, one integration by parts followed by Eq.~\eqref{eq:eint} and $-a_u+a_v-\delta=0$ gives the last equality for $X>0$. Thus $\mathcal S_2=h_\Sigma$, proving Eq.~\eqref{eq:alignedSix}.

\paragraph{Evaluation near collinearity}
For $0<\gamma<\pi$ compute $d=2\sin^2(\gamma/2)$ and $\kappa=2\cos^2(\gamma/2)$ directly, then set $S=d\kappa$ and $R^2=(a_u-a_v)^2+2{a_u}{a_v}d$. If the supplementary angle is available, compute $d$ and $\kappa$ from the cosine and sine of half that angle, respectively. For the roots of Eq.~\eqref{eq:arg} and for the shifted pair, first calculate the root of larger modulus and use
\[
 k_+ k_-=-a_u^2S,\qquad
 (a_v-a_u+R)(a_v-a_u-R)=-2{a_u}{a_v}d
\]
to recover the other. The cosine difference identity and $(a_u+a_v)^2-R^2=2{a_u}{a_v}\kappa$ give
\[
 L_0=\mathcal X_{uv}\,a_u a_v\kappa\,
 j_0\!\left(\frac{R+a_u+a_v}{2}\right)
 j_0\!\left(\frac{a_u a_v\kappa}{R+a_u+a_v}\right).
\]
For small arguments, expansion of the exponential, sine, and cosine gives
\begin{align*}
 \hE(z)&=\sum_{n\ge1}\frac{(\ii z)^n}{n\,n!},\\
 J_j(z)&=\sum_{n\ge0}\frac{(-z^2)^n}{(2n)!!(2n+2j+1)!!},
 \qquad j=1,2 .
\end{align*}
Combine the expressions in Appendix~\ref{app:scalars} for $SY_{EK},SY_{KK}$ before projecting onto the tangents. Endpoint exchange cannot detect roundoff errors common to both orderings. When increasing precision, recompute all intermediate quantities from the original distances and angle. A rounded value of $q$ cannot establish collinearity. Near alignment one may also expand in $\xi=a_u a_v d$. See Sec.~\ref{sec:cost} for the choice of method and Appendix~\ref{app:near_eval} for the expansion and its error bound.

\subsection{Exponential-integral coefficients of the longitudinal mode}\label{app:Lcoef}
Combine the contractions in Appendix~\ref{app:rows} for $JJ,BJ,JB,B$ as in Eq.~\eqref{eq:compact} and retain the terms in Eq.~\eqref{eq:basis} multiplying $\wvec_{\rm i}$. The two components involving redshift are
\begin{align}
 \mathcal H^L_{\mathrm{zz}}&=2[D-(1+q)\mathcal N],\nonumber\\
 \tfrac12\beta S\mathcal H^L_{\mathrm{zt}}
 &= [\beta(q^2+q-1)+S]\LI \nonumber\\
 &\quad+(\beta-S)(Q^\sharp-\MI)\nonumber\\
 &\quad+[\alpha q^2(1+q)+\beta-S]Q\nonumber\\
 &\quad+[\beta d-(1+q)]D .
 \label{eq:hl}
\end{align}
For $oo'=\mathrm{tt},\mathrm{yy}$, let the superscript $\leftrightarrow$ interchange only $\alpha,\beta$. Then
\begin{align}
 -\tfrac12\AB S\mathcal H^L_{oo'}
  &= l_{oo'}\LI + l_{oo'}^\leftrightarrow\MI
  + j_{oo'}Q \nonumber\\
  &\quad+j_{oo'}^\leftrightarrow Q^\sharp+k_{oo'}D .
\end{align}
Writing $\kappa =1+q$, we have
\begin{align}
 l_{\mathrm{tt}}&=-\AB d+\alpha q-\beta(qS+1)+qS,\nonumber\\
 j_{\mathrm{tt}}&=\AB d+\alpha(q^4-3q^2-3q)-\beta q-qS,\nonumber\\
 k_{\mathrm{tt}}&=\AB d^2-(\alpha+\beta)qd+\kappa (q+2),\nonumber\\
 l_{\mathrm{yy}}&=-\AB d-\alpha+\beta(q\kappa-1)+S,\nonumber\\
 j_{\mathrm{yy}}&=\AB d+\alpha+\beta-S,\nonumber\\
 k_{\mathrm{yy}}&=\AB d^2+(\alpha+\beta)d-\kappa  .
\end{align}
Equation~\eqref{eq:curl} provides a check on the $\mathrm{tt}$ row. Let $P_o=-\AB S\mathcal H^L_{oo}/2$. The vanishing scalar curl implies $\Tg^L=q\Yg^L-S(\Yg^L)'$. By the convention following Eq.~\eqref{eq:ten},
\[
 P_{\mathrm t}\doteq -qP_{\mathrm y}-SP_{\mathrm y}'.
\]
Substituting $P_{\mathrm y}$ and collecting terms with Eqs.~\eqref{eq:qder} and \eqref{eq:dder} recovers $l_{\mathrm{tt}},j_{\mathrm{tt}},k_{\mathrm{tt}}$ above. Individual terms containing $1/S$ need not have finite collinear limits. For exact alignment and antialignment use Eqs.~\eqref{eq:axsum} and \eqref{eq:col}.
\subsection{Exponential-integral coefficients of the tensor and vector kernels}\label{app:tvred}
Put $\kappa=1+q$ and $w=1/\alpha+1/\beta$. For $0<\gamma<\pi$, Eq.~\eqref{eq:compact} gives the four tensor columns
\begin{align}
 \mathcal H^T_{\mathrm{zz}}&=-d\mathcal K_0,\nonumber\\
 \mathcal H^T_{\mathrm{zt}}&=-(d/\kappa +1/\beta)\mathcal K_0,\nonumber\\
 \mathcal H^T_{\mathrm{tt}}&=\left[\frac{d^2+d(2+q)w}{\kappa }+\frac q{\AB}\right]\mathcal K_0,\nonumber\\
 \mathcal H^T_{\mathrm{yy}}&=\left[\frac{d^2+dw}{\kappa }+\frac1{\AB}\right]\mathcal K_0 .
 \label{eq:ht}
\end{align}
The corresponding vector columns are
\begin{align}
 \mathcal H^V_{\mathrm{zz}}&=4\mathcal K_0,\qquad
 \mathcal H^V_{\mathrm{zt}}=4\mathcal K_0/(1+q),\nonumber\\
 \mathcal H^V_{\mathrm{tt}}&=\mathcal H^V_{\mathrm{yy}}=
 -4(d+w)\mathcal K_0/(1+q).
 \label{eq:hv}
\end{align}
We follow Eq.~\eqref{eq:ten} in using $\doteq$. To verify Eqs.~\eqref{eq:ht} and \eqref{eq:hv}, introduce the local notation
\[
\begin{aligned}
 K&=\mathcal K_0,\quad A_0=\AB,\quad X=\alpha Q+\beta Q^\sharp,\\
 E&=\LI/\alpha+\MI/\beta,\quad Y=Y_{KK},\quad T=T_{KK}.
\end{aligned}
\]
Equations~\eqref{eq:qder} and \eqref{eq:dder} give $\mathcal N'\doteq-X$ and $dD'\doteq D-X$, so $K'\doteq0$. Combining the projections at both endpoints in Appendix~\ref{app:scalars} gives
\[
\begin{aligned}
 S U_{hh}&\doteq K-\kappa(\LI-Q^\sharp),\\
 U_{wK}&\doteq-U_{hh}-(D'+\alpha Q)/\beta,\\
 SY&\doteq(d+w)K+\kappa(D/A_0-E).
\end{aligned}
\]
By Eq.~\eqref{eq:qder}, angular derivatives of the elementary terms remain elementary. Equation~\eqref{eq:projrule} gives
\[
\begin{aligned}
 (SY)'&\doteq-K+(D+\kappa D')/A_0-E,\\
 T-Y&=-\kappa Y-(SY)'.
\end{aligned}
\]
Substitute these results and Eqs.~\eqref{eq:ordH} and \eqref{eq:ordmix} into the contractions of Appendix~\ref{app:rows}. Write $\delta G=G_{\mathrm{tt}}-G_{\mathrm{yy}}$. From $M_{ww}\doteq D-\mathcal N$, $G_{\mathrm{zz}}^L\doteq2(D-\kappa\mathcal N)$, and Eq.~\eqref{eq:compact} we find
\[
\begin{aligned}
G_{\mathrm{zt}}^V/4&\doteq d U_{hh}+\LI+(dD'+\alpha Q-D)/\beta,\\
 G_{\mathrm{zt}}^T&\doteq\kappa\LI+S U_{hh}-2K/\kappa\\
 &\quad+[\kappa(dD'+\alpha Q)-2qD-\mathcal N]/\beta,\\
 \delta G^V/4&\doteq d(X-D+dD')/A_0\doteq0,\\
 \delta G^T&\doteq dwK+[3S(X+dD')\\
 &\qquad-d\mathcal N-2d(1+2q)D]/A_0 .
\end{aligned}
\]
For the $\mathrm{tt}$ row we used $U_{pc}+U_{pc}^\sharp\doteq-4(U_{wK}/\alpha+U_{wK}^\sharp/\beta)$. Substituting $D-X$ for $dD'$ and inserting $U_{hh},Y$ gives the mixed column and the difference of the astrometric components. For $\mathrm{zz},\mathrm{yy}$, direct substitution into Eqs.~\eqref{eq:WC} and \eqref{eq:FC} completes the derivation of Eqs.~\eqref{eq:ht} and \eqref{eq:hv}.

\subsection{Double-curl identity}\label{app:curl}
\begin{proof}[Proof of Eq.~\eqref{eq:curl}]
For fixed finite distances, Eq.~\eqref{eq:path} permits differentiation with respect to the sight lines under the sky integral. Choose $\nn$ as the polar axis. Let $\varphi$ denote the azimuth of a sight line and $\nabla$ the spherical gradient, and write $\bm l\cdot\bm A_{a_u}=A_{\bm l,a_u}$. From Eq.~\eqref{eq:one} and $2E_{\bm l}=\bm l\cdot\nabla H_u$,
\[
\begin{aligned}
 2\bm A_{a_u}&=(\mathscr F_{a_u}-1/2)\nabla H_u+K_{a_u}H_u\nabla x,\\
 2\operatorname{curl}_u\bm A_{a_u}
 &=(K_{a_u}-\p_U\mathscr F_{a_u})\p_\varphi H_u
 =2\p_\varphi Z_{a_u} .
\end{aligned}
\]
The last identity uses the outward normal and Eq.~\eqref{eq:path}, which gives $K_{a_u}-\p_U\mathscr F_{a_u}=\ii a_u\mathscr F_{a_u}$.
In each of the $T,V$ sectors the redshift vector is proportional to $(\cos m\varphi,\sin m\varphi)^{\mathsf T}$. Hence $\p_\varphi$ acts at both endpoints as $mJ$, where $J$ is a positive rotation by $\pi/2$ in the plane. Since $J^{\mathsf T}J=\bm1$ and scalar redshifts are independent of $\varphi$, contracting the two curls as in Eq.~\eqref{eq:orf} gives $m^2\Zg$ in every sector.

Take tangential derivatives at the two endpoints, holding the tangent at the other endpoint fixed. The chain rule for $q=\uu\cdot\vv$ yields
\begin{equation}
 D_uD_v g(q)=(\bm l\cdot\bm l')g'
 +(\bm l\cdot\vv)(\bm l'\cdot\uu)g'' .
 \label{eq:twoder}
\end{equation}
The unit sphere has no nonzero harmonic one-forms. The Hodge decomposition along any sight line $\hat{\bm r}$ therefore gives $\bm A=\nabla\psi+\hat{\bm r}\times\nabla\varpi$. Choose zero-mean potentials and denote the respective two-point functions of $\psi,\varpi$ by $C_{\psi\psi}(q),C_{\varpi\varpi}(q)$. Even parity sets the scalar--pseudoscalar cross correlation to zero. Define $\mathcal D_q=q-S\p_q$. Equation~\eqref{eq:twoder} and the identities $\uu\times\tf_u=\yf,\ \uu\times\yf=-\tf_u$ give
\begin{equation}
\begin{aligned}
 \Tg&=\mathcal D_q C_{\psi\psi}'+C_{\varpi\varpi}',\\
 \Yg&=C_{\psi\psi}'+\mathcal D_q C_{\varpi\varpi}'.
\end{aligned}
 \label{eq:pot}
\end{equation}
For functions of $q$ alone, the spherical Laplacian at either endpoint is $\Delta_q=\p_q(S\p_q)$. Since $\operatorname{curl}(\hat{\bm r}\times\nabla\varpi)=\Delta_{\mathbb S^2}\varpi$,
\[
\begin{aligned}
 \Tg-\mathcal D_q\Yg
 &=(1-\mathcal D_q^2)C_{\varpi\varpi}'=-S(\Delta_q C_{\varpi\varpi})',\\
 (\Tg-\mathcal D_q\Yg)'&=-\Delta_q^2 C_{\varpi\varpi}=-m^2\Zg .
\end{aligned}
\]
\end{proof}
\section{Fixed-angle far-source expansion and the correction near antialignment}\label{app:far}
Fix $r=a_v/a_u>0$. We isolate the singular terms near the antipodes of the sight lines and then derive the coefficients in Table~\ref{tab:far} from the full closed forms. The first step also gives a uniform error bound near antialignment. Near alignment, the two antipodal regions can overlap. Appendix~\ref{app:cap} treats the corresponding longitudinal limit.

\subsection{Numerators for the two observables}
At endpoint $u$ let $\zeta_{\bm l}=\nn\cdot\bm l$ and define the redshift and deflection numerators by
\begin{align}
 \Pi_{\mathrm z,u}&=H_u,\qquad \Pi_{\bm l,u}=\zeta_{\bm l} H_u-U E_{\bm l},\nonumber\\
 P&=2w_A\sum_{(p,p')\in A}\Pi_{o,u}^{p}\Pi_{o',v}^{p'\,*} .
 \label{eq:farpoly}
\end{align}
At the second endpoint use $\zeta_{\bm l'}=\nn\cdot\bm l^{\prime}$ and $W$. Equation~\eqref{eq:one} gives
\begin{align}
 A_{\bm l,a_u}
 &=\frac{\Pi_{\bm l,u}}{2U}
   +\mathscr F_{a_u}\left(E_{\bm l}-\frac{\zeta_{\bm l} H_u}{2U}\right),\\
 |\mathscr F_{a_u}|&\le\min(1,2/(a_uU)),\qquad |\zeta_{\bm l}|\le\sqrt{2U}.\nonumber
\end{align}
Center spherical caps on $-\uu,-\vv$ with radius $\gamma/3$. In the first cap, $W$ stays away from zero. The angular correction $O_\gamma(a_v^{-1})$ at the second endpoint, multiplied by either response at the first, contributes at most $O_\gamma((1+\ln a_u)/a_v)$ after integration. For the angular correction at the first endpoint paired with bounded terms at the second, the integral is controlled by $\int_0^2 U^{-1/2}\min(1,2/(a_uU))\,\dd U=O(a_u^{-1/2})$. Exchange the endpoints in the other cap. Outside both caps the error is $O_{\gamma,r}(a_u^{-1})$.
Thus, with $\delta_{\mathrm z}=1$ and $\delta_{\mathrm t}=\delta_{\mathrm y}=0$,
\begin{align}
 4\Gamma^A_{oo'}&=\av{\frac P{UW}(1-\delta_o\e^{-\ii a_uU})(1-\delta_{o'}\e^{\ii a_vW})}
 \nonumber\\
 &\quad+O_{\gamma,r}(a_u^{-1/2}).\label{eq:farkernel}
\end{align}
For $-1\le q\le0$ both caps can have the fixed radius $\pi/6$, so the remainder is uniform.

\subsection{Subtraction at both poles and the finite remainder}
Write $P_u=P(-\uu)$ and $P_v=P(-\vv)$ and define
\begin{equation}
 \mathcal B[P]=\av{\frac{P}{UW}-\frac{P_u}{dU}-\frac{P_v}{dW}} .
 \label{eq:subfar}
\end{equation}
After summing over polarizations, $P$ is a polynomial in the directions and unit tangents. Near $-\uu$ we have $W=d+O(\sqrt U)$, so the singular term of the integrand $g$, namely $(P/W-P_u/d)/U$, is $O(U^{-1/2})$ and its spherical gradient is $O(U^{-1})$. The same argument applies at the other endpoint. These bounds are uniform for $-1\le q\le0$. Since the poles are distinct, $P/(UW)$ is absolutely integrable if and only if $P_u=P_v=0$. By Eq.~\eqref{eq:farpoly} the subtraction coefficient at any astrometric endpoint vanishes.

We also use the following estimate in Eq.~\eqref{eq:oneBL}. Suppose $g$ is smooth away from finitely many points and satisfies $|g|\lesssim1/\rho$ and $|\nabla g|\lesssim1/\rho^2$, where $\rho$ is the shortest chordal distance to this set. Then for every unit vector $\bm p$ and $k\ge1$,
\begin{equation}
 \left|\av{g\e^{\ii k t}}\right|\lesssim k^{-1/2},
 \qquad t=\nn\cdot\bm p .
 \label{eq:oscD}
\end{equation}
Add $\pm\bm p$ to the set and redefine $\rho$ accordingly. Multiplying smooth cutoffs around each point gives $\chi$, zero for $\rho<\epsilon$ and unity for $\rho>2\epsilon$, with $|\nabla\chi|\lesssim1/\epsilon$. The discarded part is $O(\epsilon)$. The spherical vector field $X=\nabla t/(1-t^2)$ satisfies $Xt=1$, $\operatorname{div}X=0$, and $|X|\lesssim1/\rho$. Integration by parts gives
\[
 k\left|\av{\chi g\e^{\ii k t}}\right|
 \le\av{|X(\chi g)|}\lesssim\int_{\rho>\epsilon}\rho^{-3}\dd\Omega
 =O(1/\epsilon).
\]
Partitioning by the nearest point and summing proves the last bound independently of the point separations. Choosing $\epsilon=k^{-1/2}$ gives Eq.~\eqref{eq:oscD}.

Substitute Eq.~\eqref{eq:subfar} into Eq.~\eqref{eq:farkernel}. For the three oscillatory terms multiplying $g$ take $k=a_u,a_v,R$, respectively. Since $R\asymp_{\gamma,r}{a_u}$, Eqs.~\eqref{eq:base} and \eqref{eq:oscD} imply
\[
\begin{aligned}
 4\Gamma^A_{oo'}={}&\mathcal B[P]+\frac{P_u\LI+P_v\MI}d\\
 &-\delta_o\delta_{o'}\frac{P_uQ^\sharp+P_vQ}d+O_{\gamma,r}(a_u^{-1/2}).
\end{aligned}
\]
The next subsection derives Table~\ref{tab:far} and $Q,Q^\sharp=O_{\gamma,r}(a_u^{-1})$ independently at fixed noncollinear angles. Matching the coefficients of $\ln a_u$ and the constant terms gives
\[
 4F^A_{oo'}=\mathcal B[P]+(P_u\Lambda_{a_u}+P_v\Lambda_{a_v}^*)/(2d).
\]
Uniform integrability in the two caps extends this identity continuously to $q=-1$. There it determines $F$, while the full kernel still requires $Q,Q^\sharp$.

\subsection{Expansion of the closed forms at fixed angle}\label{app:fixedmixed}
Fix $0<\gamma<\pi$ and $r=a_v/a_u>0$ and retain the column order $\mathrm{zz},\mathrm{zt},\mathrm{tt},\mathrm{yy}$. With $\lambda_r=1/r-1$,
\begin{equation}
 \Gamma^A_{oo'}-F^A_{oo'}=\frac{\ii\ln a_u}{a_u} C^A_{oo'}
              +O_{\gamma,r}(a_u^{-1}),\label{eq:logD}
\end{equation}
where $\bm C^T=\bm C^V=\bm C^B=0$ and the remaining three rows are real,
\[
 \begin{aligned}
 \bm C^L&=\left(0,\frac{s(1-d^{-2})}{2r},
      \frac{\lambda_r(1+q-q^2)}{4d},-\frac{\lambda_r q}{4d}\right),\\
 4\sqrt2\,\bm C^{BL}&=-(0,s,q,1)/r,\\
 4\sqrt2\,\bm C^{LB}&=(0,-s/r,q,1).
 \end{aligned}
\]
\begin{proof}[Proof of Eq.~\eqref{eq:logD} and Theorem~\ref{th:far}]
Write $\simeq$ for equality up to $O_{\gamma,r}(a_u^{-1})$. Let $I=\Lambda_{a_u}/2,\ J=\Lambda_{a_v}^*/2$ and $E=I/\alpha+J/\beta$.
Since $k_+k_-=-\tau\nu$ and $(a_v-a_u)^2-R^2=-2{a_u}{a_v}d$, all four arguments in Eq.~\eqref{eq:QD} for $Q$ and the two in Eq.~\eqref{eq:Ddirect} of the form $a_v-a_u\pm R$ have moduli of order $a_u$. Substituting $\hE(z)=-\eg-\ln|z|+\ii\pi\sgn(z)/2+O(1/|z|)$ gives
\[
 (\LI,\MI,Q,Q^\sharp,dD,\mathcal K_0)
 \simeq (I,J,0,0,I+J-\ell,\ell).
\]
To avoid differentiating asymptotic remainders, first use Eqs.~\eqref{eq:qder} and \eqref{eq:dder} to obtain $Q'=O(1)$, $D'=(I+J)/d^2+O(1)$, and $(SQ')',(SD')'=O(a_u)$. Equations~\eqref{eq:EhC}--\eqref{eq:YC} then give
\[
\begin{aligned}
 U_{Eh},U_{EK},Y_{EK},T_{EK}&=O(a_u^{-1}),\\
 Y_{1K}&\simeq\tfrac12-J/\beta,\\
 U_{hh}&\simeq(\ell-\kappa I)/S,\\
 U_{hK}&\simeq-U_{wK}\simeq U_{hh}+(I+J)/(\beta d^2).
\end{aligned}
\]
Here $(SU_{Eh})'=O(1)$, so $(SY_{EK})'=O(a_u^{-1})$. By Eq.~\eqref{eq:KKC},
\[
\begin{aligned}
 SY_{KK}={}&d\mathcal K_0+S(U_{Eh}+U_{Eh}^\sharp)\\
 &+S(U_{hh}/\alpha+U_{hh}^\sharp/\beta)+SD'/(\AB).
\end{aligned}
\]
First differentiate the right-hand side. Equations~\eqref{eq:Ddirect}, \eqref{eq:EhC}, and \eqref{eq:UC} together with $-R^2\Za=\WC-\WZ$ give
\[
\begin{aligned}
 d\mathcal K_0'+[S(U_{Eh}+U_{Eh}^\sharp)]'
 &=1+\WZ-e_u-e_v,\\
 (SU_{hh})'&=-I+O(1).
\end{aligned}
\]
Hence $(SY_{KK})'\simeq1-\ell-E$. Equation~\eqref{eq:projrule} yields
\[
 Y_{KK}\simeq\ell/\kappa-E/d,\qquad T_{KK}\simeq \ell/\kappa-1+E/d.
\]
Substitute into Eqs.~\eqref{eq:restC}--\eqref{eq:FC} and \eqref{eq:compact}, using $e_u,\alpha\Ju,\WZ,a_u\Za,a_u^2\Zb=O(a_u^{-1})$ and $\ell_u\simeq I-1$. Keep $I,J$, replacing both by the leading logarithm in terms already proportional to $1/\alpha,1/\beta$, where that logarithm is $(\ln a_u)/2$. Collect the terms of order unity (including logarithms) and those of order $(\ln a_u)/a_u$ to obtain Table~\ref{tab:far} and Eq.~\eqref{eq:logD}. Every $\bm C^A$ is real and has a vanishing first entry. Thus the error in all real parts and in all six timing kernels is $O_{\gamma,r}(a_u^{-1})$.
\end{proof}

\subsection{Uniformity near antialignment}
\begin{proof}[Proof of Proposition~\ref{prop:anti}]
On $-1\le q\le0$, $R\ge\sqrt{a_u^2+a_v^2}$. By Appendix~\ref{app:far}.2, the mixed and astrometric kernels have no cross phase from the subtraction terms and their remainders are $O_r(a_u^{-1/2})$. For the six timing kernels we have
\begin{equation}
 4(\Zg^A-F_{\mathrm{zz}}^A)=-\frac{P_u Q^\sharp+P_v Q}d+O_r(a_u^{-1/2}).
\end{equation}

For $q>-1$, the identity $k_+k_-=-a_ud\nu$ cancels all logarithms and sign terms in Eq.~\eqref{eq:QD}. Write
\begin{equation}
 \chi_-(q)=\frac d{r-q+\sqrt{1+r^2-2rq}},\qquad k_-=-\nu \chi_-(q).
\end{equation}
Since $a_ud,k_+\ge a_u$,
\begin{align}
 2\e^{\ii a_ud}Q={}&\mathscr W(-\nu)-\mathscr W(-\nu \chi_-(q))+O_r(a_u^{-1}).
\end{align}
Throughout this interval $\chi_-$ has a positive lower bound and $\chi_-(q)-\chi_-(-1)=O_r(\nu/a_u)$. Using $\mathscr W'(z)=\e^{\ii z}/z$ and $\mathscr W(z)=O(1/|z|)$, we see that substituting $\chi_-(-1)=1/(1+r)$ for $\chi_-(q)$ incurs an error of $O_r(\min(\nu/a_u,1/\nu))=O_r(a_u^{-1/2})$. At $\nu=0$ the difference of the two terms extends continuously to $\ln(1+r)$, giving $Q=Q_-+O_r(a_u^{-1/2})$. Also $Q_-=O_r((1+\nu)^{-1})$, so $(1+q)Q=O_r(a_u^{-1/2})$. The same holds for $Q^\sharp$. By Eq.~\eqref{eq:weights} the longitudinal timing numerator has $P_u=P_v=2q^2$, whereas both coefficients for every other timing numerator are $O(1+q)$. All remainders in the proposition are therefore uniformly $O_r(a_u^{-1/2})$.
\end{proof}

\subsection{Ordered scalar kernels with one distant source}\label{app:oneBL}
We now take only $a_u\to\infty$, allowing $a_v>0$ to vary arbitrarily.
\begin{proof}[Proof of Eq.~\eqref{eq:oneBL}]
Let $\zeta_{\mathrm t,v}=\nn\cdot\tf_v$, $\zeta_{\mathrm y}=\nn\cdot\yf$, and $E_v=\e^{\ii a_vW}$. By Eq.~\eqref{eq:scalar}, the conjugate astrometric response at the second endpoint is $(\zeta_{\mathrm t,v},\zeta_{\mathrm y})G_{a_v}^*/\sqrt2$, where
\[
 G_{a_v}^*(W)=K_{a_v}^*(W)-1+(1-E_v)/\beta .
\]
Using $W\p_W\mathscr F_{a_v}^*=E_v-\mathscr F_{a_v}^*$ gives $\p_WG_{a_v}^*=(2\mathscr F_{a_v}^*-1-E_v)/W^2+E_v$. Since $|\mathscr F_{a_v}^*|\le1$, we have $|G_{a_v}^*|\lesssim W^{-1}$ and $|\p_W G_{a_v}^*|\lesssim W^{-2}$.
As $|\zeta_{\mathrm t,v}|,|\zeta_{\mathrm y}|,|\nabla W|\le\sqrt{2W}$, this response and its spherical gradient are $O(W^{-1/2})$ and $O(W^{-1})$, respectively, uniformly in $a_v$. At the first endpoint, the angular correction in Eq.~\eqref{eq:bone} is uniformly $O(1/a_u)$. For the oscillatory part of the redshift, apply Eq.~\eqref{eq:oscD} with $g=(1-x)\zeta_{\mathrm t,v} G_{a_v}^*$ and $\rho=\sqrt{2W}$. The error is $O(a_u^{-1/2})$.

At fixed $y$, use $x=qy-s\zeta_{\mathrm t,v}$ and $\nn\cdot\tf_u=sy+q\zeta_{\mathrm t,v}$. The azimuthal means of $\zeta_{\mathrm t,v},\zeta_{\mathrm y}$ vanish and both second moments equal $W(2-W)/2$. The three terms therefore carry factors $s,q,1$, respectively. Equations~\eqref{eq:angularC}, \eqref{eq:YC}, and \eqref{eq:baux} give
\[
 2\sqrt2\,\mathcal A_{BL}
 =\av{\zeta_{\mathrm y}^2G_{a_v}^*}
 =Y_{1K}-1/3+(1/3-\Jv)/\beta .
\]
Substitution of $m_v=1-e_v-\MI$ completes the proof. The same azimuthal averages hold at collinearity.
Set $u=W$ and insert $\im G_{a_v}^*(u)=(u-u^{-1})[1-\cos(a_vu)]/(a_vu)$ above. The azimuthal second moment and Eqs.~\eqref{eq:dint} and \eqref{eq:g} then give $-2a_v\im\mathcal A_{BL}(a_v)=g_{BL}(a_v)$.
\end{proof}
\section{Longitudinal amplitude at alignment and the near-alignment limit}\label{app:cap}
\subsection{Amplitude at alignment}
As in Sec.~\ref{sec:layerL}, write $Y=\Yg^L$, $T=\Tg^L$, $a_{\min}=\min(a_u,a_v)$, $a_{\max}=\max(a_u,a_v)$, and $r=a_v/a_u$. Set $\mathscr F(z)=(1-\e^{-\ii z})/(\ii z)$ and $\mathscr F(0)=1$ and define
$B_{a_u}(u)=[1-\mathscr F(a_u u)]/u-1+u\mathscr F(a_u u)$. Equation~\eqref{eq:one} gives $\sqrt2 A_{\bm l,L}=\zeta_{\bm l}B_{a_u}(U)$. At $q=1$ the azimuthal average yields
\begin{equation}
 8Y(1)=\int_0^2 u(2-u)B_{a_u}(u)B_{a_v}(u)^*\,\dd u .
\end{equation}
Isolate the singular weight in $Y(1)$ as $H/4$, where
$H=\int_0^2[1-\mathscr F(a_u u)][1-\mathscr F(a_v u)^*]\dd u/u$. Setting $\mathscr F=0$ in the remainder gives $\int_0^2(-5+4u-u^2)\dd u/8=-7/12$. The error integrand is bounded by a constant times $\min(1,2/(a_{\min}u))$, and its integral is $O((1+\ln a_{\min})/a_{\min})$. Using $\mathscr F(z)=\int_0^1 \e^{-\ii xz}\dd x$ yields
\begin{align}
 H=\int_0^1\!\!\int_0^1&[-\hE(-2{a_u}x)-\hE(2{a_v}y)\nonumber\\
   &+\hE(2{a_v}y-2{a_u}x)]\,\dd x\,\dd y .\label{eq:hc}
\end{align}
When we substitute $-\eg-\ln|z|+\ii\pi\sgn z/2$ for $\hE(z)$, the remainder for $|z|<1$ is $O(1+|\ln|z||)$ and elsewhere it is $O(1/|z|)$. Over the unit square, the density of $a_vy-a_ux$ is at most $1/a_{\max}$. The total error is thus still $O((1+\ln a_{\min})/a_{\min})$. The mean of $\sgn(a_vy-a_ux)$ is $(a_v-a_u)/a_{\max}$. Using $G^{\prime\prime}(z)=\ln|z|$ gives the mean of $\ln|a_vy-a_ux|$ as
\begin{align}
 &\frac{G(a_u)+G(a_v)-G(a_u-a_v)}{a_u a_v},\nonumber\\
 &G(z)=\tfrac12z^2\ln|z|-\tfrac34z^2,\quad G(0)=0 .
\end{align}
Substitution into Eq.~\eqref{eq:hc} gives Eq.~\eqref{eq:h}.

\subsection{Planar integral near the antipode of a sight line}
Near $-\uu$ let $\bm p=\sqrt{a_u/2}\,\nn_\perp$, where $\nn_\perp$ consists of the components of $\nn$ along $\tf_u,\yf$. Put $\bm h=\sqrt\tau\,\bm e_1$, $P=|\bm p|^2$, and $Q_p=|\bm p+\bm h|^2$, and write $\int_p=\int\dd^2\bm p/\pi$. From $x=-\sqrt{1-2P/a_u}$ and $y=qx+s\sqrt{2/a_u}\,p_1$ we obtain $a_uU\to P$, $a_uW\to Q_p$, and $\dd\Omega/(4\pi)=\dd^2\bm p/(2\pi a_u|x|)$. Hence
\begin{align}
 Z_L/a_u&\to\ii \mathscr F(P)/\sqrt2,\quad
 \bm A_{L,a_v}/\sqrt {a_u}\to\bm R_r(\bm p+\bm h),\nonumber\\
 \bm R_r(\bm p)&=\bm p[1-\mathscr F(rP)]/P.
\end{align}
The corresponding far-source astrometric term is $\bm p/P$. Take $a_u,a_v\ge1$ and let $\vartheta$ denote the angular distance from the antipode of the respective sight line. From $U\asymp\vartheta^2$, $|1-\mathscr F(z)|\lesssim\min(1,|z|)$, and the expression for $B_{a_u}$,
\begin{align}
 |Z_L|&\lesssim \min(a_u,\vartheta^{-2}),\nonumber\\
 |\bm A_{L,a_u}|&\lesssim\min(a_u\vartheta,\vartheta^{-1}),\nonumber\\
 |\bm A_{L,a_u}-\bm A_{L,\infty}|&\lesssim1/(a_u\vartheta^3).\label{eq:capbound}
\end{align}
At the second endpoint replace $a_v$ by $a_u$. Take $\tau\in[0,T_0]$ and $K\gg1+\sqrt{T_0}$. At angular distances from $-\uu$ exceeding $K/\sqrt {a_u}$, the distances to the two antipodes are comparable. Integrating Eq.~\eqref{eq:capbound} term by term bounds the tails of the timing kernel divided by $a_u$, the mixed kernel divided by $\sqrt {a_u}$, and the astrometric kernel minus its far-source value by $O_r(K^{-2}),O_r(K^{-1}),O_r(K^{-2})$, respectively. On bounded planar regions the scaled responses converge uniformly in $\bm p,\tau$. Hence the first two kernels converge uniformly over $[0,T_0]$, with $r$ in any compact subset of the positive real axis. For the astrometric difference, $\tau$ must also be bounded away from zero. Then the two poles of the far-source product are separated. The integral over a disk of radius $\epsilon$ around either pole is $O(\epsilon)$, and convergence outside the disks is uniform. Let $\epsilon\downarrow0$ and $K\to\infty$ to conclude.

\subsection{Timing and mixed components}
Fix $r>0$. The following estimates hold uniformly for $0<\tau_1\le\tau\le\tau_2<\infty$, with constants that may depend on the interval. Write $L,M,C$ for the three functions in Eq.~\eqref{eq:lc}. Using $k_\pm=\delta+\tau\pm R$, $k_+k_-=-\tau\nu$, and $(\delta+R)(\delta-R)=-2{a_v}\tau$ in Eqs.~\eqref{eq:QD} and \eqref{eq:Ddirect} gives
\begin{align*}
 2Q&=\e^{-\ii\tau}\Delta_4\mathscr W,\\
 dD+Q+Q^\sharp&=\eg+\ln(\tau\sqrt r)-\sum_\pm\mathscr W(\delta\pm R)\\
 &\quad+O_r(a_u^{-1}).
\end{align*}
For $r\ne1$, $R=|\delta|+a_v\tau/|\delta|+O_r(a_u^{-1})$. In the pairs $k_\pm,\delta\pm R$, the smaller roots in modulus differ from $\tau/(1-r),z_*$, respectively, by $O_r(a_u^{-1})$. Both larger roots have modulus of order $a_u$. For $r=1$ we have $R=\sqrt{2{a_u}\tau}$. Integration by parts gives $\mathscr W(z)=\e^{\ii z}/(\ii z)+O(|z|^{-2})$, so at equal distances
\[
 \sum_\pm\mathscr W(u\pm R)=2\e^{\ii u}j_0(R)+O(a_u^{-1}),\quad u=0,\tau .
\]
Since $\mathscr W^{\prime}(z)=\e^{\ii z}/z$, substituting the small roots into $\mathscr W$ incurs an error of $O_r(a_u^{-1})$. With $c_R=\bm1_{r=1}j_0(R)$,
\[
 \begin{aligned}
 2Q&=L-2c_R+O_r(a_u^{-1}),\\
 2Q^\sharp&=M-2c_R+O_r(a_u^{-1}),\\
 dD+Q+Q^\sharp&=C-2c_R+O_r(a_u^{-1}).
 \end{aligned}
\]
Thus in both $dD$ and $Q-rQ^\sharp$ the terms in $c_R$ cancel exactly. Write $D_q=\p_qD$. From Eqs.~\eqref{eq:dder} and \eqref{eq:li} and the relation $a_uS=2\tau+O(a_u^{-1})$,
\begin{equation}
 D=a_urI/2+O_r(1),\quad D_q/(a_u a_v)=-I'/2+O_r(a_u^{-1}).
\end{equation}
Here $I'$ denotes differentiation with respect to $\tau$. Since $2(\LI,\MI)=(\Lambda_{a_u},\Lambda_{a_v}^*)+O_r(a_u^{-1})$, we have $\MI-\LI=(\ln r-\ii\pi)/2+O_r(a_u^{-1})$. Set $H_\pm=\ln r-\ii\pi-L+M\pm r\tau I$. In Eq.~\eqref{eq:UC}, the combination $-Q+qQ^\sharp$ contains a term in $dc_R$ of order $O(a_u^{-1})$. In contrast, the last term in $\MI-q\LI=\MI-\LI+d\LI$ gives, after division by $S$, a contribution $(\ln a_u)/4+O_r(1)$. Exchanging endpoints gives the companion expression, hence
\begin{equation}
 (U_{hh},V_{hh})=\frac {a_u}{4\tau}(H_-,-H_+)
 +\frac{\ln a_u}4(1,1)+O_r(1).
 \label{eq:disk}
\end{equation}

Since $|\lambda_{u,v}|\le R$ and $|\WZ|\le1/R$, Eqs.~\eqref{eq:qder}, \eqref{eq:EhC}, and \eqref{eq:UC} imply $Q'=O_r(a_u)$ and $U_{Eh},X_{Eh},U_{EK}=O_r(1)$. Using $m_u=-\LI+O(1)$, its counterpart under endpoint exchange, and Eqs.~\eqref{eq:BC}--\eqref{eq:JBC} gives
\[
 \begin{aligned}
 (G_{\mathrm{zz}}^{BJ},G_{\mathrm{zz}}^{JB})&=(1,1)\ln a_u+O_r(1),\\
 (G_{\mathrm{zt}}^{BJ},G_{\mathrm{zt}}^{JB})&=(0,1)\tfrac12\ln a_u+O_r(1),\\
 G_{\mathrm{zz}}^B,G_{\mathrm{zt}}^B&=O_r(1).
 \end{aligned}
\]
Substitute $U_{hK}=U_{hh}+D_q/\beta$ into Eqs.~\eqref{eq:compact} and \eqref{eq:ztC}. With $s/\sqrt {a_u}=\sqrt{2\tau}/a_u+O(a_u^{-2})$ and $-H_-/2+\ii\tau I'=2\sqrt{2\tau}\,\mathscr Z_r$ this gives
\[
 \begin{aligned}
 \Zg^L&=a_urI/4-\ln a_u+O_r(1),\\
 \Zt^L/\sqrt {a_u}&=\mathscr Z_r(\tau)
 -\frac{3\sqrt{2\tau}}8\frac{\ln a_u}{a_u}+O_r(a_u^{-1}).
 \end{aligned}
\]
These formulas do not extend to $\tau=0$. For example, at equal distances and exact alignment Eq.~\eqref{eq:coincide} gives the coefficient of $\ln a_u$ in the timing autocorrelation as $-2$.

For $D$, however, the local limit and timing tail bound of the preceding subsection give $I=\int_p\mathscr F(P)\mathscr F(rQ_p)^*$. When $0\le\tau\le1$, the integrand is bounded in modulus by $C(r)(1+P)^{-2}$. Let $\tau\downarrow0$. Dominated convergence and the half-line integral in the proof of Eq.~\eqref{eq:coincide} give
\begin{align}
 I_r(0)&=\int_0^\infty\mathscr F(z)\mathscr F(rz)^*\,\dd z
 =\tfrac4r\mathcal S_\infty(1,r)\nonumber\\
 &=\frac{\pi}{\max(1,r)}+\ii[\ln r+\lambda_r\ln|1-r|],
\end{align}
with the value at $r=1$ defined by continuity.

\subsection{Astrometric components and the peak limit}
Put $t_{uv}=\alpha+\beta$ and $\kappa=1+q$. Adding Eq.~\eqref{eq:EhC} to its counterpart under endpoint exchange yields
\begin{align*}
 U_{Eh}+V_{hE}
 &=\frac{t_{uv}(\WC+t_{uv}\WZ-1)}{a_u a_vS}
   +\frac{e_u+e_v-2\WZ}{\kappa}\\
 &\longrightarrow -\frac{\ii\lambda_r\zeta_*}{2\tau}.
\end{align*}
For $r\ne1$, the limit $R-|a_v-a_u|\to r\tau/|1-r|$ implies $\WC+t_{uv}\WZ\to\e^{\ii z_*}$. At equal distances $t_{uv}=0$.

Equation~\eqref{eq:UC} gives exactly
\[
 D+U_{hh}+V_{hh}
 =\frac{\LI+\MI-Q-Q^\sharp-dD}{\kappa}.
\]
Since $\LI+\MI-\ell\to\eg+\ln(\tau\sqrt r)$, the numerator minus $\ell$ tends to $\mathscr W(z_*)$. Moreover, by Eqs.~\eqref{eq:YC} and \eqref{eq:BJC},
$G_{\mathrm{yy}}^{BJ},G_{\mathrm{yy}}^{JB}\to1/2$ and $G_{\mathrm{yy}}^B\to1/3$. Hence $2(Y-Y_\infty)=Y_{KK}-\ell/\kappa+o(1)$. Substituting Eqs.~\eqref{eq:KKC} and \eqref{eq:disk} yields
\begin{align*}
 4\tau\Delta_{\mathrm y}={}&\tau\mathscr W(z_*)-\ii\lambda_r\zeta_*
 -\tfrac{\ii}2(H_-+H_+/r)-\tau I'.
\end{align*}
Simplification with Eq.~\eqref{eq:li} gives the first identity in Eq.~\eqref{eq:layera}.

By Eq.~\eqref{eq:curl} and the boundary condition at alignment, the integration constant in the longitudinal double-curl identity vanishes. Direct substitution from Table~\ref{tab:far} verifies that both the full and the far-source kernels satisfy $T=(q-S\p_q)Y$. Set $Y_d=Y-Y_\infty$, $T_d=T-T_\infty$, and $w_{a_u}=\sqrt{2\tau-\tau^2/a_u}$. Then
\[
 \p_\tau(w_{a_u}Y_d)=T_d/w_{a_u} .
\]
Integrate between $0<\tau_1<\tau_2$, take the limit using uniform convergence from Appendix~\ref{app:cap}.2, and differentiate with respect to the upper limit to obtain $\Delta_{\mathrm t}+\Delta_{\mathrm y}=2(\tau\Delta_{\mathrm y})'$. Simplifying with $C'=\zeta_*/\tau$ and $\mathscr W'(z)=\e^{\ii z}/z$ gives the second identity in Eq.~\eqref{eq:layera}. At equal distances use $\mathscr W(z_*)=0$ and $\zeta_*=1$.

The differential identity also implies $\Delta_{\mathrm t}-\Delta_{\mathrm y}=2\tau\Delta_{\mathrm y}'$. For $r\ne1$, the series in the next subsection shows that $4\Delta_{\mathrm y}-\mathscr W(\tau/\lambda_r)$ is analytic at $\tau=0$, and $\tau\p_\tau\mathscr W(\tau/\lambda_r)=\e^{\ii\tau/\lambda_r}$. For $r=1$, $4\Delta_{\mathrm y}=(I-\pi)/\tau$, with expansion
\[
 4\Delta_{\mathrm y}=\ln\tau+\eg-\tfrac32-\pi\tau/6
 +O(\tau^2|\ln\tau|).
\]
This expansion follows term by term from convergent power series and their products with $\ln\tau$. Differentiation term by term is valid for $\tau>0$. Thus in both cases as $\tau\downarrow0$ we have $4\tau\Delta_{\mathrm y}'=1+O_r(\tau)$.

Finally set $h_\gamma=\sqrt {a_u}\,\gamma$. Since $\tau=h_\gamma^2/2+O(h_\gamma^4/a_u)$, Appendix~\ref{app:cap}.2 shows that $\Zt^L/\sqrt {a_u}-\mathscr Z_r(h_\gamma^2/2)\to0$ uniformly on every bounded interval, including $h_\gamma=0$. For $h_\gamma\ge1$, divide the sky into two caps of radius $\gamma/2$ centered on the antipodes, the region outside both caps whose distance from $-\uu$ is at most $2\gamma$, and the remaining region. This gives
\begin{equation}
 |\Zt^L|/\sqrt {a_u}\lesssim_r[1+\ln(1+h_\gamma^2)]/h_\gamma .
\end{equation}
The first cap contributes at most a constant times $\int_0^{\gamma/2}\min(a_u,\vartheta^{-2})\vartheta\dd\vartheta/h_\gamma$. In the second cap the redshift is $O(\gamma^{-2})$ and the integral of the absolute angular response is $O(\gamma)$. The third region has area $O(\gamma^2)$ and the product is $O_r(\gamma^{-3})$. The outer region is bounded using $\int_{2\gamma}^\pi\vartheta^{-2}\dd\vartheta$, interpreted as zero for an empty region. After division by $\sqrt {a_u}$ the last three contributions are each $O_r(1/h_\gamma)$, proving the uniform tail bound needed in Eq.~\eqref{eq:max}.
\subsection{Stable evaluation of the critical functions at small arguments}
The two successive divisions in Eqs.~\eqref{eq:li} and \eqref{eq:layera} by $\tau$ can amplify absolute errors in the numerator by $O_r(\tau^{-2})$. First suppose $r\ne1$ and use the subscript $[j]$ for the coefficient of $\tau^j$. Write $\sigma_r=\sgn(1-r)$ and $w=\ln|1-r|$. The logarithmic term of $\mathscr W$ and the one-sided limits of its imaginary part give
\begin{align}
 L_{[0]}&=w-\ii\pi(1-\sigma_r)/2,\nonumber\\
 M_{[0]}&=w-\ln r+\ii\pi(1+\sigma_r)/2,\nonumber\\
 C_{[0]}&=(L_{[0]}+M_{[0]})/2 .
\end{align}
Since $\mathscr W'(z)=\e^{\ii z}/z$,
\begin{align}
 L'+\ii L=M'-\ii r M=C'&=\zeta_*/\tau,\nonumber\\
 (r\tau I)'&=\ii(L-rM).
\end{align}
Thus for $j\ge1$,
\begin{align}
 \zeta_{[j]}&=-(\ii/\lambda_r)^j/j!,\quad C_{[j]}=\zeta_{[j]}/j,\nonumber\\
 jL_{[j]}&=\zeta_{[j]}-\ii L_{[j-1]},\quad jM_{[j]}=\zeta_{[j]}+\ii r M_{[j-1]},\nonumber\\
 I_{[j]}&=\ii(L_{[j]}-rM_{[j]})/[r(j+1)] .
\end{align}
The last identity holds also at $j=0$. The numerator of $\mathscr Z_r$ and the combination $4\tau\Delta_{\mathrm y}-\tau\mathscr W(z_*)$ both have zero constant term. After cancellation we evaluate
\begin{align}
 2\sqrt{2\tau}\,\mathscr Z_r&=\sum_{j\ge1}\left(C_{[j]}-L_{[j]}/r-\ii I_{[j]}\right)\tau^j,\nonumber\\
 4\Delta_{\mathrm y}-\mathscr W(z_*)&=\sum_{j\ge1}
 [I_{[j]}-\ii\lambda_r(\zeta_{[j]}+C_{[j]})]\tau^{j-1}.
\end{align}
For $r\ne1$, $\zeta_*/\tau$ is analytic at zero. The differential equations above thus permit termwise differentiation of the series for $L,M,C,I$. At equal distances, put $H_j=\sum_{k=1}^j1/k$ and $H_0=0$. Separate the logarithm in $\mathscr W(\tau)$, multiply by $\e^{-\ii\tau}$, and collect powers to obtain
\begin{align}
 L_{[j]}&=\frac{(-\ii)^j}{j!}
 (\eg+\ln\tau-\ii\pi/2-H_j),\nonumber\\
 M_{[j]}&=L_{[j]}^*,\qquad I_{[j]}=-2\re L_{[j+1]}.
\end{align}
Here the coefficient indexed by $[j]$ may contain $\ln\tau$. For $j\ge1$, set $C_{[j]}=\zeta_{[j]}=0$ and take $\lambda_r=0$. Both series with the constant terms removed remain valid. Equation~\eqref{eq:li} gives
$I'=\sum_{j\ge1}(-2\im L_{[j]}-I_{[j]})\tau^{j-1}$.
For $\max(\tau,r\tau,|\tau/\lambda_r|)\le0.1$ we retain terms through $j=12$, omitting the last argument of the maximum at equal distances. This truncation applies only to the critical approximation.
\section{Coherence between emitters, normalized correlations, and astrometric differences}\label{app:pair}
\subsection{Emission phases for tensor and breathing modes}\label{app:trans}
Let $a_u,a_v\to\infty$ and $\gamma\to0$. By Eq.~\eqref{eq:weights} and $|q-xy|^2\le(1-x^2)(1-y^2)$, the $T,B$ timing weights $N_A/(4UW)$ are bounded and converge almost everywhere to $(1-x)^2/8$ and twice that value, respectively. Dominated convergence permits replacement by the limiting weights in $L^1$. Single-emitter terms vanish by Eq.~\eqref{eq:plane}. For fixed finite $\delta,h_\perp$, Eq.~\eqref{eq:rad} gives
\[
 a_vW-a_uU\to\delta(1+x)+h_\perp(\nn\cdot\tf_u).
\]
Applying Eq.~\eqref{eq:plane} again gives the two-emitter contributions $P_\perp/8,P_\perp/4$, including $h_\perp=0$. If $R\to\infty$, the integral with the limiting weight and the original phase is $O(R^{-1})$. Corollary~\ref{cor:slope} with $d\ell\to0$ yields the mixed kernels in the second line of Eq.~\eqref{eq:pair-detail}.

\subsection{Uniform bounds for the tensor and breathing combination}\label{app:tbuniform}
For $a_u,a_v\ge1$ and $-1<q<1$ write $\kappa=1+q$ and $L_{TB}=d\ell/(2\kappa)$. Proposition~\ref{prop:tbuniform} and Corollary~\ref{cor:slope} use the bounds
\begin{align}
 \left|\Delta_{\mathrm{zz}}^{TB}-L_{TB}\right|
 &\le\frac1{2{a_u}}+\frac1{2{a_v}}+\frac1{a_u+a_v+R},\nonumber\\
 \left|\widehat\Delta_{\mathrm{zt}}^{TB}-\tfrac14+L_{TB}\right|
 &\le\frac1{a_u}+\frac{8+2|q|(1+\ln a_v)}{a_v} .
 \label{eq:tbounds}
\end{align}

\begin{proof}
Write $\zeta_{\mathrm y}=\nn\cdot\yf$, $\zeta_{\mathrm t,v}=\nn\cdot\tf_v$, and $F_{a_v}=\mathscr F_{a_v}^*$. By Eq.~\eqref{eq:weights},
\begin{align*}
 N_B-2N_T&=2[(1-x^2)(1-y^2)-(q-xy)^2]\\
 &=2s^2\zeta_{\mathrm y}^2 .
\end{align*}
Differentiating along $\tf_v$ leaves $\yf$ unchanged, giving $4sq\zeta_{\mathrm y}^2$ on the right. Using $qW-s\zeta_{\mathrm t,v}=U-d$ and substituting Eq.~\eqref{eq:one} into Eq.~\eqref{eq:orf} gives
\begin{align}
 \Delta_{\mathrm{zz}}^{TB}&=\tfrac d2\av{h_u h_v\zeta_{\mathrm y}^2},\nonumber\\
 \widehat\Delta_{\mathrm{zt}}^{TB}
 &=\tfrac12\av{h_u\zeta_{\mathrm y}^2(U-d)/W}\nonumber\\
 &\quad+\av{h_u\zeta_{\mathrm y}^2 F_{a_v}[-q+s\zeta_{\mathrm t,v}/(2W)]}.
 \label{eq:tbintegrals}
\end{align}
At fixed $x$ set $y=qx+s\sqrt{1-x^2}\cos\phi$. Using $\av{1/(A+B\cos\phi)}_\phi=(A^2-B^2)^{-1/2}$ for $A>|B|$ and $\zeta_{\mathrm y}^2=(1-x^2)\sin^2\phi$ gives
\begin{align}
 K(U)&=\av{\zeta_{\mathrm y}^2/W}_{\phi|x}
       =\frac{1+qx-|x+q|}{s^2}\nonumber\\
 &=\begin{cases}U/d,&0\le U\le d,\\
 (2-U)/\kappa,&d\le U\le2.\end{cases}
 \label{eq:tbaz}
\end{align}
Take the continuous value at $x=-q$. Thus $\int_0^2 K\,\dd U=1$ and $\av{\zeta_{\mathrm y}^2/(UW)}=\ell/\kappa$. The reception terms in the two lines of Eq.~\eqref{eq:tbintegrals} give $L_{TB}$ and $1/4-L_{TB}$, respectively.

For the timing term set $P=d\zeta_{\mathrm y}^2/(UW)$. With either sight line as polar axis, the azimuthal mean of $P$ is $dK(U)/U$ or its exchanged counterpart. Both decrease monotonically from unity to zero. Integration by parts gives
\[
 |\av{P\e^{-\ii a_uU}}|\le1/a_u,\qquad
 |\av{P\e^{\ii a_vW}}|\le1/a_v .
\]
For the product of emission terms take $\hat k=(a_v\vv-a_u\uu)/R$ and set $t=\nn\cdot\hat k$, $c_u=(a_vq-a_u)/R$, and $c_v=(a_v-a_uq)/R$. Write
\[
 g_c(t)=\frac{1+ct-|t+c|}{1-c^2}.
\]
Writing $1/(UW)$ as $(a_v/U-a_u/W)/(\delta+Rt)$ and using Eq.~\eqref{eq:tbaz} gives
\[
 \av{P}_{\phi|t}=d\,\frac{a_v g_{c_u}(t)-a_u g_{c_v}(t)}{\delta+Rt}.
\]
Since $c_vR-\delta=a_ud$ and $\delta-c_uR=a_vd$, we have $-c_v<-\delta/R<-c_u$. For $-c_v\le t\le-c_u$, $g_{c_u}=(1+t)/(1-c_u)$ and $g_{c_v}=(1-t)/(1+c_v)$. Canceling the denominator and extending continuously at $t=-\delta/R$ gives the constant $M=2R/(a_u+a_v+R)$ throughout this interval. On each side the expression is a linear fractional function without poles, vanishing at $t=\pm1$. It increases on the left and decreases on the right. Its total variation is therefore $2M$, giving
\[
 |\av{P\e^{\ii(a_vW-a_uU)}}|\le M/R .
\]
Combining the three oscillatory terms gives the first bound in Eq.~\eqref{eq:tbounds}.

For the mixed kernel the oscillatory part of the second line of Eq.~\eqref{eq:tbintegrals} is
\[
 -\tfrac14\int_0^2 G(U)\e^{-\ii a_uU}\dd U,\qquad
 G(U)=K(U)(1-d/U).
\]
On $[0,d]$, $G$ increases from $-1$ to zero. On $[d,2]$, $G$ attains its maximum at $\sqrt{2d}$, with $0\le G\le1$. The total variation is at most 3. Including the endpoints bounds the magnitude of this oscillatory part by $1/a_u$. Taking the azimuthal average at fixed $y$ and exchanging endpoints in Eq.~\eqref{eq:tbaz} gives
\[
 \av{|h_u|\zeta_{\mathrm y}^2}_{\phi|y}\le2K(W)\le2 .
\]
Using $|F_{a_v}|\le\min(1,2/(a_vW))$ and splitting the integral at $W=2/a_v$ gives
\[
 |q\av{h_u\zeta_{\mathrm y}^2 F_{a_v}}|\le2|q|(1+\ln a_v)/a_v .
\]
Using also $K(W)\le\min(W/d,1)$ and $|\zeta_{\mathrm t,v}|\le\sqrt{2W}$ yields
\begin{align*}
 \tfrac s2\left|\av{h_u\zeta_{\mathrm y}^2\zeta_{\mathrm t,v} F_{a_v}/W}\right|
 &\le\frac{\sqrt2 s}{a_v}\int_0^2
 \frac{\min(W/d,1)}{W^{3/2}}\dd W\\
 &\le\frac{4\sqrt2 s}{a_v\sqrt d}\le\frac8{a_v} .
\end{align*}
Combining the three terms gives the second bound in Eq.~\eqref{eq:tbounds}.
\end{proof}

\begin{proof}[Proof of Corollary~\ref{cor:slope}]
Write $m_j=M_j^B/s$. Since $\uu\cdot\tf_v=-s$ and $\vv\cdot\tf_v=0$, Eq.~\eqref{eq:polyB} gives
\begin{align*}
 m_0&=1/3,\qquad m_2=J_1(a_v),\\
 m_1&=(1+\ii a_u)J_1(a_u)-a_u^2J_2(a_u),\\
 m_3&=(1+\ii a_u)J_1(R)+a_u(a_vq-a_u)J_2(R).
\end{align*}
Substituting $a_vq-a_u=\delta-a_vd$ in the product of emission terms gives
\begin{align}
 4\varepsilon_B={}&-\frac{\ii}{3{a_v}}
 -(1-\ii/a_v)\e^{-\ii a_u}m_1+\frac{\ii\e^{\ii a_v}}{a_v} m_2\nonumber\\
 &+\frac{\e^{\ii\delta}}{a_v}
 \big[-(\delta+\ii)J_1(R)
       +\ii(\delta^2+a_u a_vd)J_2(R)\big].
 \label{eq:Berror}
\end{align}
The representation $J_1(z)=\tfrac14\int_{-1}^1(1-x^2)\e^{\ii zx}\dd x$ and the Legendre integral give $|J_1|\le1/3$ and $|j_1|,|j_2|\le1$. Since $|\delta|\le R$ and $\delta^2+a_u a_vd\le R^2$, the magnitude of the bracket is at most $7/3$. Using $j_2=3J_1-j_0$ gives
\[
 a_u m_1=-\ii\e^{\ii a_u}+
 \frac{\ii\sin a_u+2\cos a_u}{a_u}-\frac{2\sin a_u}{a_u^2}.
\]
Hence $|a_u m_1|\le 1+2/a_u+2/a_u^2\le5$ and $4|\varepsilon_B|\le5\sqrt2/a_u+3/a_v$.
The second bound follows from $2\varepsilon_T-\varepsilon_B=\widehat\Delta_{\mathrm{zt}}^{TB}-1/4+L_{TB}$ and Eq.~\eqref{eq:tbounds}. Equation~\eqref{eq:local} gives the extension to alignment. At antialignment the mixed kernel likewise has a smooth odd extension and $d\ell/(1+q)\to1$.
\end{proof}

\subsection{Bounded remainders for vector and ordered scalar kernels}\label{app:peel}
Set $t_{uv}=\alpha+\beta=-\ii\delta$ and $\kappa=1+q$ and define
\begin{align}
 \psi_0&=\frac{\WC+t_{uv}\WZ-1}{R^2-\delta^2},\;
 X_0=\frac{\WC+\beta\WZ-(1+X_u)/2}{\alpha},\nonumber\\
 U_0&=(1-1/\alpha)X_0 .
\end{align}
At fixed $\delta$, $\WC+t_{uv}\WZ$ equals unity at $R=|\delta|$. For $R\le1$ its derivative with respect to $R^2$ is bounded. For $R\ge1$, $|\delta|\le R$ and $|j_0^\prime(R)|\lesssim R^{-1}$ imply a bounded derivative with respect to $R$. The mean value theorem and $R^2-\delta^2=(R-|\delta|)(R+|\delta|)$ then give $\psi_0=O((1+R)^{-1})$.
Using $R^2-\delta^2=2\AB d$ in Eqs.~\eqref{eq:qder} and~\eqref{eq:EhC} together with $U_{EK}=U_{Eh}+Q'/\beta$ gives
\begin{align}
 \kappa R_Q&=2\AB\psi_0-\alpha X_0,\quad
 U_{Eh}=X_0+qR_Q/\alpha,\nonumber\\
 U_{EK}&=X_0+\frac{\alpha}{\beta}Q+
 \frac{\lambda_u}{\AB}R_Q .
\end{align}
The sum of remainders in Appendix~\ref{app:closure} reads $R_Q+R_Q^\sharp+L_0/\kappa=2\AB\psi_0$. Substituting $U_{wK}=-U_{EK}-U_{hK}$ into Eq.~\eqref{eq:WC}, eliminating $D'$ with Eq.~\eqref{eq:dder}, and combining terms as in Eq.~\eqref{eq:compact} gives
\begin{align}
 \Zg^V&=\mathcal K_0+q(\WZ-1)+X_0+X_0^\sharp-G_{\mathrm{zz}}^B,\nonumber\\
 \frac{\Zt^V}{s}&=\frac{\mathcal K_0}{\kappa}-\frac12-G_{\mathrm{zt}}^B
    +\frac{1-2\WZ+e_v}{2\beta}\nonumber\\
 &\quad+\frac{U_0+U_0^\sharp}{\kappa}
    +\frac{2(qt_{uv}-q\beta/\alpha+\alpha/\beta)}{\kappa}\psi_0 .
\end{align}
With $a_v/a_u$ in a compact positive interval and $q\to1$, we have $X_0=O(1)$. By $|t_{uv}|,|\lambda_{u,v}|\le R$, $\psi_0=O((1+R)^{-1})$, and Eq.~\eqref{eq:BC}, all terms on the right except those involving $\mathcal K_0$ are bounded.
Also $R_Q=O(a_u^2/(1+R)+a_u)$, so
$U_{EK}=(\alpha/\beta)Q+O(1)$. Equations~\eqref{eq:BJC} and~\eqref{eq:JBC} give
\begin{align}
 G_{\mathrm{zz}}^{BJ}&=\kappa(\MI-Q)-q(1-e_v)+X_0,\nonumber\\
 G_{\mathrm{zt}}^{BJ}&=\kappa(\alpha/\beta)Q+O(1),\quad
 G_{\mathrm{zt}}^{JB}=\LI+O(1).
\end{align}
Substituting into Eq.~\eqref{eq:compact} and using $\alpha/\beta=-1/r$ and Eq.~\eqref{eq:log} gives Table~\ref{tab:log}. Only when $w_p>0$ must we replace $r$ by $1$ in the logarithmic coefficient, and then $|r-1|\ln a_u=o(1)$.

\paragraph{Difference of ordered timing kernels at equal distances}
Let $a_v=a_u\ge1$ and $0\le q<1$. By Eq.~\eqref{eq:matrix} and endpoint exchange in the expression for $G_{\mathrm{zz}}^{BJ}$ above,
\begin{align*}
 \Delta_{\mathrm z}
 &=G_{\mathrm{zz}}^{BJ}-(G_{\mathrm{zz}}^{BJ})^\sharp\\
 &=-\ii\kappa[\operatorname{Si}(2a_u)+2\im Q]\\
 &\quad+q(e_v-e_u)+X_0-X_0^\sharp .
\end{align*}
By Eq.~\eqref{eq:simple}, $e_u,e_v=O(a_u^{-1})$ and $X_0=-j_0(R)+O(a_u^{-1})$, so the last line is uniformly $O(a_u^{-1})$.

Set $b(x)=\e^{-\ii x}\mathscr W(x)$. For $x>0$,
\[
 b(x)=-\int_0^\infty\frac{\e^{-xt}}{t-\ii}\,\dd t .
\]
Both sides satisfy $b'+\ii b=1/x$ and vanish at positive infinity. Their difference is a constant times $\e^{-\ii x}$ and must vanish. Since $|t-\ii|\ge1$ and $b(-x)=b(x)^*$, we obtain $|b'(x)|\le|x|^{-2}$. Here $k_\pm=\tau\pm R$, $R^2=2a_u\tau$, and $\tau/R\le1/\sqrt2$. Thus
\begin{align*}
 \e^{-\ii\tau}\sum_\pm\mathscr W(k_\pm)
 &=\sum_\pm\e^{\pm\ii R}b(\tau\pm R)\\
 &=2\re\mathscr W(R)+O(\tau/R^2).
\end{align*}
Since $k_+k_-=-\tau\nu$, the logarithms and sign terms in Eq.~\eqref{eq:QD} cancel, allowing $\hE$ to be replaced by $\mathscr W$. Using $\tau/R^2=1/(2a_u)$ and $\nu\ge a_u$ gives $2\im Q=\im L_1(\tau)+O(a_u^{-1})$. Together with $\operatorname{Si}(2a_u)=\pi/2+O(a_u^{-1})$ this proves the uniform expansion in the main text. The integral representation gives $\pi/2+\im L_1(\tau)$ as $\int_0^\infty(1-\e^{-\tau t})/(1+t^2)\,\dd t$, a strictly increasing function. Dominated convergence gives the endpoint limits $0,\pi/2$.

\paragraph{Residual phase at unequal distances}
Let $\delta\ne0$. Since $\WC+t_{uv}\WZ=\e^{-\ii z_\delta}+\ii z_\delta\WZ$,
\begin{equation}
 t_{uv}\psi_0=\frac{|\delta|}{R+|\delta|}
 [\WZ-\mathscr F(z_\delta)]=-\tfrac12\mathscr F(z_\delta)+O(R^{-1}).
 \label{eq:strengthpsi}
\end{equation}
The last estimate as $R\to\infty$ uses $R-|\delta|=|z_\delta|$ and $|z\mathscr F(z)|\le2$. Along Eq.~\eqref{eq:pdef} let $|\delta|\to\infty$. Then $X_0\to0$, $G_{\mathrm{zz}}^B\to4/3$, and $G_{\mathrm{zt}}^B\to1/3$. Eliminating $\mathcal K_0$ gives Eq.~\eqref{eq:vecfin}.

\paragraph{Common remainder for the two polarization orderings}
Fix $r>0$ with $r\ne1$. For $A=BL,LB$ subtract the fixed-angle expressions $F^A_{oo'}$ of Table~\ref{tab:far} from the exact kernels and remove the decaying logarithmic term common to the reduced mixed kernels. With $\ell_{uv}=(\ln a_u)/(2\beta)$, the quantities
\begin{align*}
 \mathfrak z_A&=2\sqrt2(\Zg^A-F^A_{\mathrm{zz}}),\\
 \mathfrak p_A&=2\sqrt2(\Zt^A-F^A_{\mathrm{zt}})/s+\ell_{uv}
\end{align*}
satisfy, uniformly over $0\le q<1$,
\begin{equation}
 \begin{pmatrix}\mathfrak z_{BL}&\mathfrak z_{LB}\\\mathfrak p_{BL}&\mathfrak p_{LB}\end{pmatrix}
 =-\begin{pmatrix}\kappa Q&\kappa Q^\sharp\\
 \kappa Q/r+\mathscr F(z_\delta)&0\end{pmatrix}
 +O_r(a_u^{-1}).
 \label{eq:strengthdiff}
\end{equation}
\begin{proof}
Appendix~\ref{app:cap}.3 holds $\tau$ fixed. Here we need estimates over the entire range of $\tau=a_ud$. Since $k_+k_-=-a_u^2S$, logarithms and sign terms cancel in Eq.~\eqref{eq:QD}, allowing $\mathscr W$ to replace $\hE$. For sufficiently small $d$ the smaller of $k_\pm$ in magnitude is $\tau[1+O_r(d)]/(1-r)$, and the other has magnitude of order $a_u$. Using $\mathscr W(x)=O(1/|x|)$ and, for arguments of the same sign, $|\mathscr W(x)-\mathscr W(y)|\le\big|\ln(|x|/|y|)\big|$ gives
\[
 2(Q,Q^\sharp)=(L_r,M_r)(\tau)+O_r(d+a_u^{-1}).
\]
For $d$ bounded away from zero all arguments have magnitude of order $a_u$. The logarithmic singularities cancel within $L_r,M_r$ at zero, so $Q,Q^\sharp=O_r(1)$ uniformly over $0\le q<1$.

Since $R\asymp_r a_u$ and $J_n(R)=O_r(a_u^{-n-1})$, Eqs.~\eqref{eq:BC} and~\eqref{eq:breath} give
$X_0,e_u,e_v,\WZ=O_r(a_u^{-1})$ and
$(G^B_{\mathrm{zz}},G^B_{\mathrm{zt}})=(1+q/3,1/3)+O_r(a_u^{-1})$. Combining $\kappa\ge1$ and $\kappa R_Q=2\AB\psi_0-\alpha X_0$ with Eq.~\eqref{eq:qder} yields $R_Q,Q',(Q')^\sharp=O_r(a_u)$. Also $2\AB d\psi_0=\WC+t_{uv}\WZ-1=O(1)$, so $\lambda_u=t_{uv}-\beta d$ gives
\begin{align}
 \kappa U_{EK}&=(1+1/r)X_0-\kappa Q/r+2\lambda_u\psi_0\nonumber\\
 &=-\kappa Q/r-\mathscr F(z_\delta)+O_r(a_u^{-1}).
 \label{eq:strengthU}
\end{align}
Substituting $m_v=1-e_v-\MI$ into Eqs.~\eqref{eq:YC}, \eqref{eq:BJC}, and~\eqref{eq:JBC} gives
\begin{align*}
 G_{\mathrm{zt}}^{BJ}&=\kappa U_{EK}+1/2-\MI/\beta+O_r(a_u^{-1}),\\
 G_{\mathrm{zt}}^{JB}&=\LI-1-\LI/\beta+O_r(a_u^{-1}).
\end{align*}
Since $2(\LI,\MI)=(\Lambda_{a_u},\Lambda_{a_v}^*)+O_r(a_u^{-1})$, both $-\MI/\beta,-\LI/\beta$ are $-\ell_{uv}+O_r(a_u^{-1})$. Combining the formula above for $G_{\mathrm{zz}}^{BJ}$ with its exchanged counterpart and subtracting the breathing terms as in Eq.~\eqref{eq:compact} proves the result.
\end{proof}

Since $z_\delta=-(\tau/\lambda_r)2|\delta|/(R+|\delta|)$ and $z\mathscr F'(z)=\e^{-\ii z}-\mathscr F(z)$ has magnitude at most 2, integration over an interval of constant sign gives $\mathscr F(z_\delta)=\mathscr F(-\tau/\lambda_r)+O_r(d)$. Taking $d\to0$ proves Eq.~\eqref{eq:ordert}. For $p>1/2$,
$(\mathfrak z_{BL},\mathfrak z_{LB})=-(L_r(0),M_r(0))+O_r(\tau+a_u^{-1})$,
where $M_r(0)=L_{1/r}(0)^*$ and $L_r(0)=\ln|1-r|-\ii\pi\bm1_{r>1}$ (Appendix~\ref{app:cap}.5). Since $|2\sqrt2\,\Zg^A|=\ln a_u+O_r(1)$ and $\tau\asymp a_u^{1-2p}$, division gives the $O_{r,p,C_\gamma}((\ln a_u)^{-2})$ remainder in Eq.~\eqref{eq:slow}. Uniformity as $r\to1$ is not guaranteed.

\paragraph{Relative bias of the fixed-angle expressions}
Along Eq.~\eqref{eq:pdef}, $\ell=2p\ln a_u+O(1)$. By Table~\ref{tab:far} the logarithmic coefficients of $(F^V_{\mathrm{zz}},F^V_{\mathrm{zt}}/s)$ are $(2p,p)$, both ordered timing kernels have coefficient $1/(2\sqrt2)$, and those of $(F^{BL}_{\mathrm{zt}},F^{LB}_{\mathrm{zt}})/s$ are $(0,1/(4\sqrt2))$. Taking ratios with Table~\ref{tab:log} gives Eq.~\eqref{eq:bias} and both mixed biases for $w_p>0$.

For fixed $r\ne1$ and $0\le q<1$, the lower right entry of Eq.~\eqref{eq:strengthdiff} and $|\beta|=a_v$ give
\[
 \begin{aligned}
 2\sqrt2\,|\Zt^{LB}-F_{\mathrm{zt}}^{LB}|/s
 &=\frac{\ln a_u}{2{a_v}}+O_r(a_u^{-1}),\\
 2\sqrt2\,|\widehat\Gamma_{\mathrm{zt}}^{LB}|&=\tfrac12\ln a_u+O_r(1).
 \end{aligned}
\]
The second line is uniformly positive for sufficiently large $a_u$. Division gives the second line of Eq.~\eqref{eq:mixbias}.

\subsection{Normalized limits and the inner mixed kernel}\label{app:norm}
\paragraph{Equality for the breathing mode}
For finite $a_u,a_v>0$, $|\varrho^B_{\mathrm{yy}}|\le1$ with equality only at alignment and equal distances. By Eq.~\eqref{eq:bone} write $2A_{\yf,B}=(\nn\cdot\yf)\mathfrak f_{a_u}(x)$, where $\mathfrak f_{a_u}(x)=1-U\mathscr F_{a_u}$ and $(\mathfrak f_{a_u})'=-\e^{-\ii a_uU}\ne0$, so the autocorrelation is positive. Equality in Cauchy--Schwarz and continuity imply $\mathfrak f_{a_u}(x)=c_0\mathfrak f_{a_v}(y)$ after cancellation of $\nn\cdot\yf$. For $|q|<1$ the pair $(x,y)$ covers the open ellipse $x^2-2qxy+y^2<S$, contradicting this identity when $y$ is fixed and $x$ varies. For $q=\pm1$ substitute $y=qx$, differentiate, and compare frequencies to get $a_u=qa_v$. Conversely, at alignment and equal distances the responses coincide.

\paragraph{Normalized limits}
Along Eq.~\eqref{eq:pdef} parallel transport the frames along the great circle. The $T,V,B$ astrometric responses are uniformly bounded by Eq.~\eqref{eq:one} and converge almost everywhere at both endpoints to the same distant-source response for each mode. By dominated convergence their mean-square differences vanish and their autocorrelations have positive limits, so the normalized astrometric correlations approach unity. Since $|\delta|\le R$ and $J_j$ is continuous at the origin and $O(R^{-j-1})$ at infinity, $D_\perp=O(1)$. Also $d\ell/(1+q)\to0$, so Eqs.~\eqref{eq:slope} and~\eqref{eq:slopebound} give mixed kernels of order $O(s)$ for $T,B$. Table~\ref{tab:log} gives a mixed kernel of order $O(s(1+\ln a_u))$ for $V$. Since $p>0$, all three are $o(1)$.

The $BL,LB$ astrometric kernels are bounded because the longitudinal responses are $O(U^{-1/2})$ or $O(W^{-1/2})$, both uniformly integrable. Their timing kernels are $O(\ln a_u)$ and mixed kernels $o(1)$. By Eqs.~\eqref{eq:coincide} and~\eqref{eq:h} all normalized components vanish for both orderings.

For the longitudinal mode we use Eq.~\eqref{eq:planeD} and the outer bound below it. Both follow from response estimates with constants uniform for $r$ in compact positive intervals. If $p\ge1/2$ then $\tau$ stays bounded and $\mathcal D_o^L=O(1)$. Since $N_{a_u},N_{a_v}\sim(\ln a_u)/4$, Eq.~\eqref{eq:decomp} implies $\re\varrho_{oo}^L\to1$ and the bound $|\varrho_{oo}^L|\le1$ then gives $\varrho_{oo}^L\to1$. If $p<1/2$ the outer estimate gives $\Gamma_{oo}^L=F^L_{oo}+o(1)=(p/2)\ln a_u+O(1)$, hence $\varrho_{oo}^L\to2p$.

For $p\ge1/2$, the planar limit of $\Zg^L/a_u$ in Appendix~\ref{app:cap}.2 allows $\tau\to0$ and $r\to r_0$. For $p<1/2$, any sky direction lies at least $\gamma/2$ from at least one of the two antipodal directions. By Eq.~\eqref{eq:capbound} the corresponding redshift is $O(\gamma^{-2})$ and the integral of the magnitude of the other redshift is $O(1+\ln a_u)$. Hence $|\Zg^L|/a_u=O((1+\ln a_u)/(a_u\gamma^2))\to0$, proving Eq.~\eqref{eq:Lrho}. The global angular bound in Appendix~\ref{app:cap}.4 yields $|\Zt^L|=O(\sqrt {a_u})$, so $\varrho^L_{\mathrm{zt}}\to0$.

\paragraph{Inner mixed kernel}
Along the great circle set $\uu_\theta=\uu\cos\theta+\tf_u\sin\theta$ and $\bm e_{\mathrm t}=\dot{\uu}_\theta$, where dots denote derivatives with respect to $\theta$. Set $\theta=h/\sqrt {a_u}$, with $h$ the scaled angle here, and $U_{a_u}(h)=\Zt^L(a_u,a_v;\cos\theta)/\sqrt {a_u}$. Denote the longitudinal redshift at the first endpoint by $Z_{L,a_u}(0)$ and the longitudinal deflection response at the second by $A_{\mathrm t,a_v}(\theta)$. Differentiating at finite distances gives $U'_{a_u}(h)=\av{Z_{L,a_u}(0)\dot A_{\mathrm t,a_v}(\theta)^*}/a_u$. Take bounded $h\ge0$ and $r$ in a compact positive interval.
Set $u_\theta=1+\nn\cdot\uu_\theta$, $\zeta_{\mathrm t,\theta}=\nn\cdot\bm e_{\mathrm t}$, and $\mathscr J_r(z)=[1-\mathscr F(rz)]/z$, using the continuous value at zero. By $z\mathscr F'(z)=\e^{-\ii z}-\mathscr F(z)$ and analyticity at zero, $|\mathscr J_r^{(j)}(z)|\lesssim(1+z)^{-1-j}$ for $j=0,1$. Using $B_{a_v}(u)=a_u\mathscr J_r(a_u u)-1+u\mathscr F(a_v u)$, $\p_u[u\mathscr F(a_v u)]=\e^{-\ii a_v u}$, and $|\zeta_{\mathrm t,\theta}|\le\sqrt{2u_\theta}$ gives
\begin{align*}
 \sqrt2\,\dot A_{\mathrm t,a_v}/a_u
 &=\dot\zeta_{\mathrm t,\theta}\mathscr J_r(a_u u_\theta)
   +a_u\zeta_{\mathrm t,\theta}^2\mathscr J_r'(a_u u_\theta)
   \\&\quad+O(a_u^{-1}),\\
 |\dot A_{\mathrm t,a_v}|/a_u&\lesssim (1+a_u u_\theta)^{-1}.
\end{align*}
Choose $\uu$ as polar axis and $\tf_u$ as the azimuthal origin. For $z=a_u u_0$ we have $|\sqrt{a_u u_\theta}-\sqrt z|\le h/\sqrt2$. On bounded intervals of $z$ the rotation formulas give uniform convergence of $a_u u_\theta,\sqrt {a_u}\,\zeta_{\mathrm t,\theta},\dot\zeta_{\mathrm t,\theta}$, and $Z_{L,a_u}(0)/a_u$ also converges uniformly. Since $\dd\Omega=\dd z\,\dd\phi/a_u$, the comparison $1+a_u u_\theta\asymp1+z$ and Eq.~\eqref{eq:capbound} bound the derivative integrand, extended by zero for $z>2{a_u}$, by $C(1+z)^{-2}$. Thus $U'_{a_u}$ converges locally uniformly. Using $U_{a_u}(0)=0$ and Eq.~\eqref{eq:layerz}, integrate over $[0,h]$ and take the limit to identify the limit of $U_{a_u}^\prime$ as the derivative of $\mathscr Z_r(h^2/2)$ with respect to $h$.

As $h\to0^+$ and $a_u\to\infty$, average $U_{a_u}'$ over $[0,h]$. For $r\ne1$ use the linear terms in Appendix~\ref{app:cap}.5 to obtain
\begin{align*}
 \frac{U_{a_u}(h)}h&\longrightarrow\lim_{x\downarrow0}\frac{\mathscr Z_r(x^2/2)}x
 =\tfrac14(C_{[1]}-L_{[1]}/r-\ii I_{[1]})\\
 &=\frac{\ii}{8r}\big(r+L_{[0]}-r^2M_{[0]}\big).
\end{align*}
Substitution of the constant terms gives Eq.~\eqref{eq:Linner}, which extends continuously to $r=1$ by uniformity.

\subsection{Deflection differences and scalar interference}\label{app:diff}
\paragraph{Differences at alignment and the exchange relation}
In a common tangent frame set $u=1+x$, $\mathscr T_{a_u,a_v}(u)=\mathscr F(a_v u)-\mathscr F(a_u u)$, and $\mathcal Q_{a_u,a_v}=|\mathscr T_{a_u,a_v}|^2$. The local terms cancel by Eqs.~\eqref{eq:one} and~\eqref{eq:diffdef}, giving
\begin{equation}
A_{\bm l,a_v}-A_{\bm l,a_u}=\mathscr T_{a_u,a_v}
 \left(E_{\bm l}-\frac{\zeta_{\bm l} H_u}{2u}\right).
\end{equation}
Contracting the second factor as in Eq.~\eqref{eq:orf} and averaging over azimuth with $\av{\zeta_{\bm l}^2}_{\phi|x}=u(2-u)/2$ gives
\begin{align}
\mathcal D^A&=\tfrac12\int_0^2 W_A(u)\mathcal Q_{a_u,a_v}(u)\,\dd u,\label{eq:dint}\\
 W_B&=u^3(2-u)/8,\quad W_V=1-4W_B,\nonumber\\
 W_L&=(2-u)(1-u^2)^2/(4u),\nonumber\\
 W_{BL}&=W_{LB}=u(2-u)(1-u^2)/(4\sqrt2),\nonumber\\
 W_T&=\tfrac52W_B+\sqrt2 W_{BL}.
\end{align}
Thus $\mathcal D^{BL}=\mathcal D^{LB}\in\mathbb R$ and $\mathcal D^T=\tfrac52\mathcal D^B+\sqrt2\mathcal D^{BL}$. If $a_v>a_u$, interchanging the nearer path phase $a_u$ and the radial phase difference $\delta=a_v-a_u$ gives, for all $A\in\mathcal K$,
\begin{equation}
 \boxed{a_u^2\mathcal D^A(a_u,a_v;1)=\delta^2\mathcal D^A(\delta,a_v;1).}
 \label{eq:exchange}
\end{equation}
Indeed, since $\delta=a_v-a_u$,
\begin{align}
 \ii a_u u\mathscr T_{a_u,a_v}
 &=\e^{-\ii a_u u}-\delta/a_v-(a_u/a_v)\e^{-\ii a_v u}\nonumber\\
 &=-\ii\delta u\,\e^{-\ii a_v u}\mathscr T_{\delta,a_v}^* .
 \label{eq:Fdiff}
\end{align}
Hence $a_u^2\mathcal Q_{a_u,a_v}=\delta^2\mathcal Q_{\delta,a_v}$. Since $\mathcal Q_{a_u,a_v}\sim\delta^2u^2/4$ at the origin, the product remains integrable even for $W_L\sim1/(2u)$. Integrating against each weight proves Eq.~\eqref{eq:exchange}.

\paragraph{Strict positive definiteness of the scalar difference matrix}\label{app:gram}
For $a_u\ne a_v$ set $\dd\mu=W_B\mathcal Q_{a_u,a_v}\dd u/2$ and $\ell_s=W_{BL}/W_B=\sqrt2(u^{-2}-1)$. Since $W_L=W_B\ell_s^2$,
\[
 \bm D_s=\begin{pmatrix}\mathcal D^B&\mathcal D^{BL}\\
 \mathcal D^{BL}&\mathcal D^L\end{pmatrix}
 =\int_0^2\begin{pmatrix}1&\ell_s\\ \ell_s&\ell_s^2\end{pmatrix}\dd\mu .
\]
All entries are integrable because $\dd\mu/\dd u\sim\delta^2u^5/32$ and $\ell_s^2=O(u^{-4})$. For $\bm v\ne0$, $\bm v^\dagger\bm D_s\bm v=\int|v_1+v_2\ell_s|^2\dd\mu>0$ since the density is positive immediately to the right of zero and $\ell_s$ is strictly decreasing. This proves Eq.~\eqref{eq:gram} and $\operatorname{tr}(\boldsymbol S_h\bm D_s)\ge\lambda_{\min}(\bm D_s)\operatorname{tr}\boldsymbol S_h$.

\paragraph{Longitudinal deficit at alignment}
Write $\chi=a_{\min}/a_{\max}$ and $\Delta=|\delta|$. Define
\[
 J_{\rm ax}(r)=\tfrac14\int_0^\infty\mathcal Q_{a_u,a_v}(u)\,\frac{\dd u}u .
\]
The integral converges since $\mathcal Q_{a_u,a_v}=O_{a_u,a_v}(u^2)$ as $u\to0$ and the same function is $O_{a_u,a_v}(u^{-2})$ as $u\to\infty$. Setting $z=a_u u$ shows it depends only on $r$. Combining the weight identity
\[
 W_L+W_V/4+2(W_T-W_B)=1/(2u)
\]
with Eq.~\eqref{eq:dint} gives
\begin{equation}
 \begin{aligned}
 J_{\rm ax}(r)-\mathcal D^L
 &=\mathcal D^V/4+2(\mathcal D^T-\mathcal D^B)+E_{a_u,a_v},\\
 E_{a_u,a_v}&=\tfrac14\int_2^\infty\mathcal Q_{a_u,a_v}\,\frac{\dd u}u .
 \end{aligned}
 \label{eq:gap}
\end{equation}
Scale both path lengths by a common factor tending to infinity. The $V,T,B$ weights are bounded, $\mathcal Q_{a_u,a_v}\le4$, and the latter function tends pointwise to zero for $u>0$, so all three differences vanish. Also $|\mathscr F(z)|\le2/|z|$ gives $E_{a_u,a_v}\le(a_u^{-1}+a_v^{-1})^2/8$. Subtracting twice the real part of the cross correlation from the sum of the autocorrelations in Eq.~\eqref{eq:h} therefore gives
\[
 \begin{aligned}J_{\rm ax}(r)&=\lim_{a_u\to\infty}\mathcal D^L(a_u,ra_u;1)\\&
 =-\tfrac14[\ln\chi+2\phi(\chi)]=D_L(r).\end{aligned}
\]
Substitute this value into Eq.~\eqref{eq:gap}. For $a_u\ne a_v$, $W_V\ge5/32$ and $W_T-W_B=u(2-u)(4-u^2)/16$, with the latter difference and $W_L$ positive immediately to the right of zero. Since $\mathscr T_{a_u,a_v}$ is analytic and does not vanish identically, all three terms on the right and $\mathcal D^L$ are strictly positive, proving Eq.~\eqref{eq:sharpdiff}.
\paragraph{Common representation of all six differences}
Extend $W_A$ by zero for $u>2$, let $\lambda_A=\bm1_{\{A=L\}}$, and define
\begin{equation}
 \widetilde W_A=W_A-\frac{\lambda_A}{2u},\quad
 g_A(x)=\int_0^\infty \widetilde W_A(u)\frac{1-\cos(xu)}{u^2}\dd u .
 \label{eq:g}
\end{equation}
Set $\mathfrak c_z=1-\cos(zu)$. Expanding the squared modulus gives
\begin{equation}
 \tfrac12 a_u a_v u^2\mathcal Q_{a_u,a_v}
 =\mathfrak c_\delta+\delta(\mathfrak c_{a_u}/a_u-\mathfrak c_{a_v}/a_v).
 \label{eq:phaseB}
\end{equation}
Since $\widetilde W_L(0+)=-1/4$, all six modified weights are bounded. Multiplying Eq.~\eqref{eq:phaseB} by $\widetilde W_A/u^2$ makes each term on the right absolutely integrable. Integrating term by term with $J_{\rm ax}(r)=D_L(r)$ and $g_A(-x)=g_A(x)$ gives Eq.~\eqref{eq:finiteBL}, including $a_u=a_v$.

Equation~\eqref{eq:g} requires no quadrature. For $0<u<2$ write $\widetilde W_A=\sum_{j=0}^4 w_{Aj}u^j$. Let $M_n^{c}(x)=\int_0^2u^n(1-\cos xu)\dd u$ for $x>0$. Equation~\eqref{eq:bjw} and integration by parts give
\begin{align*}
 g_A(x)&=\sum_{j=0}^4w_{Aj}M_{j-2}^{c}(x)-\lambda_A T_3(x)/2,\\
 M_{-2}^{c}&=x\operatorname{Si}(2x)-(1-\cos 2x)/2,\\
 M_{-1}^{c}&=-\re\hE(2x),\\
 M_n^{c}&=2[B_n^{\rm w}(0)-\re B_n^{\rm w}(x)],\quad 0\le n\le2,\\
 T_3&=\int_2^\infty(1-\cos xu)\,\dd u/u^3\\
 &=\tfrac{1-\cos 2x}{8}+\tfrac{x\sin 2x}{4}-\tfrac{x^2}2\operatorname{Ci}(2x).
\end{align*}
Use the continuous value at $x=0$. For small $x$ expand the cosine and integrate term by term only in the finite-interval moments $M_n^c$. Retain the expression above for the tail $T_3$.

\paragraph{Fixed ratio and fixed radial separation}
Set $w_0=\widetilde W_A(0+)$ and $w_1=\widetilde W_A'(0+)$. The function $j_A=(\widetilde W_A-w_0-w_1u\bm1_{(0,1)})/u^2$ is integrable and of bounded variation. Using $\int_0^\infty(1-\cos z)\dd z/z^2=\pi/2$ and $\int_0^x(1-\cos z)\dd z/z=\ln x+\eg+O(1/x)$ and integrating the cosine transform of $j_A$ by parts gives
\[
 g_A(x)=\tfrac\pi2 w_0x+w_1(\ln x+\eg)
 +\int_0^\infty j_A(u)\dd u+O(1/x).
\]
For fixed $r\ne1$ substitute this expansion into Eq.~\eqref{eq:finiteBL}. Since $1+\delta(1/a_u-1/a_v)=rc_r/2$,
\[
 a_u a_v[\mathcal D^A-\lambda_A D_L(r)]
 =\tfrac\pi2w_0\Delta+\tfrac12w_1rc_r\ln a_u+O_r(1).
\]
For $B$, $w_0=w_1=0$, and the constant term is $(rc_r/2)\int_0^2 W_B(u)\dd u/u^2=rc_r/12$. Substitution for each sector gives Eq.~\eqref{eq:diffreg}. For $L$, $(w_0,w_1)=(-1/4,-1)$, so after multiplication by $a_u a_v$ the deficit has linear term $\pi\Delta/8$ and logarithmic coefficient $rc_r/2$. The three terms on the right of Eq.~\eqref{eq:gap} are of orders $a_u^{-1}$ and $a_u^{-2}\ln a_u$ and of size $O_r(a_u^{-2})$, respectively. The deficit divided by $\mathcal D^V$ thus tends to $1/4$. Subtracting $\mathcal D^V/4$ and dividing by $\mathcal D^T-\mathcal D^B$ gives the limit $2$. Hence the coefficient $1/4$ in Eq.~\eqref{eq:sharpdiff} is optimal and, with this coefficient fixed, so is $2$.

For fixed $\Delta>0$ the constant terms in $g_A(a_u)/a_u$ and $g_A(a_v)/a_v$ in Eq.~\eqref{eq:finiteBL} cancel. The mean value theorem applied to $(\ln x)/x$ and $1/x$, together with the $O(x^{-2})$ remainder, bounds their difference by $O_\Delta(\ln a_u/a_u^2)$. By Eq.~\eqref{eq:diffL},
\[
 4{a_u}{a_v}D_L(r)=\Delta\int_{a_{\min}}^{a_{\max}}[1+\ln(t/\Delta)]\dd t .
\]
The second derivative of the logarithm is bounded in magnitude by $a_{\min}^{-2}$. The trapezoidal rule thus gives $\Delta^2[1+\ln(\sqrt{a_u a_v}/\Delta)]+O(\Delta^4/a_{\min}^2)$ on the right, proving Eq.~\eqref{eq:fixedgap}.

\paragraph{Near-alignment limit}

By Eq.~\eqref{eq:orf}, $\mathcal D_o^L$ is the sky average of the squared modulus of the difference between the parallel-transported longitudinal astrometric responses. Take $0\le\tau\le T_0$ and use the planar variables and $\bm R_r$ of Appendix~\ref{app:cap}. Then
\begin{align}
 \mathcal D_{o,\infty}^L(r,\tau)
 &=\tfrac12\int_p|R_{1,o}(\bm p)-R_{r,o}(\bm p+\bm h)|^2 ,
 \label{eq:planeD}
\end{align}
where $o=\mathrm t,\mathrm y$ select the first and second components, respectively. To prove this, take $K$ much larger than $1+\sqrt{T_0}$. Within angular distance $K/\sqrt {a_u}$ of $-\uu$, the rescaled exact responses converge uniformly in $\tau$ since $(1-\mathscr F(z))/z$ is continuous at zero. Outside this region let $\vartheta$ denote the angle from $-\uu$. Replace both responses by their distant-source limits and rotate the second along the great circle. The difference satisfies
\[
 |A_{o,a_u}-A_{o,a_v}|\lesssim_r(a_u\vartheta^3)^{-1}+\gamma/\vartheta^2 .
\]
The first term follows from Eq.~\eqref{eq:capbound}. The second follows from the distant-source longitudinal response $\zeta_{\bm l}(1/U-1)/\sqrt2$, whose great-circle derivative is $O(\vartheta^{-2})$ since the angular distance stays comparable to $\vartheta$ throughout the rotation. The spherical tail integral of the squared modulus is therefore $O_r(K^{-4}+T_0 K^{-2})$. The planar tail obeys the same bound by $\bm R_r(\bm p)=\bm p/P+O_r(|\bm p|^{-3})$. Letting $K\to\infty$ proves Eq.~\eqref{eq:planeD} uniformly on $[0,T_0]$.

Continuity at finite distances implies continuity of the limit in $\tau$, with the aligned value at zero. Exchanging endpoints gives $\mathcal D_{o,\infty}^L(r,\tau)=\mathcal D_{o,\infty}^L(1/r,r\tau)$. For $\tau>0$ the first components differ at $\bm p=0$ since $1-\sin(r\tau)/(r\tau)>0$. For $\bm p=(0,v)$, divide the difference of the second components by $v$. Its real part tends to $-[1-\sin(r\tau)/(r\tau)]/\tau$ as $v\to0$. Continuity therefore makes both integrals strictly positive.

If $\tau\to\infty$ while $\gamma\to0$, replace each astrometric response in turn by its distant-source limit. When replacing the first response, within angular distance $\gamma/2$ of $-\vv$ its error is $O(1/(a_u\gamma^3))$ and the integral of the magnitude of the second response is $O(\gamma)$. Outside this region the second response is $O(1/\gamma)$. Integrating the magnitude of the first error using Eq.~\eqref{eq:capbound} and splitting at $\vartheta=a_u^{-1/2}$ gives $O(a_u^{-1/2})$. The same argument applies with endpoints exchanged. Thus both astrometric kernels differ from their distant-source limits by $O_r(\tau^{-1}+\tau^{-1/2})$ in absolute value, completing the proof of Eq.~\eqref{eq:outerdiff}.

For bounded $\tau$ both astrometric responses converge in mean square to a common distant-source response for each of $T,V,B$. Since $|\mathcal D_o^{BL}|=|\mathcal D_o^{LB}|\le\sqrt{\mathcal D_o^B\mathcal D_o^L}$, all differences except that for $L$ vanish.

\subsection{Angular separation differences for the breathing mode at equal distances}\label{app:bdr}
Let $a_u=a_v>0$ and $0<\gamma<\pi$. Both astrometric kernels are real by Eqs.~\eqref{eq:By} and~\eqref{eq:bscale}. Writing $Y_0=\Yg^B(a_u,a_u;1)$, we have
\[
 \begin{aligned}
 Y_0&=\frac1{12}+\frac1{6a_u^2}
        -\frac{J_1(a_u)}{2{a_u}}\im(c_{a_u}\e^{\ii a_u}),\\
 X_{\mathrm y}^B&=\frac{1/3-J_1(R)}{2R^2},\\
 X_{\mathrm t}^B&=Y_0+q X_{\mathrm y}^B+\frac{1+q}4 J_2(R).
 \end{aligned}
\]
Since $j_2=3J_1-j_0$ and $J_1(R)=\tfrac12\int_0^1(1-x^2)\cos(Rx)\dd x$,
\[
 X_{\mathrm y}^B+\tfrac12J_2(R)
 =\frac{1/3+2J_1(R)-j_0(R)}{2R^2}=\mathscr B(R).
\]
Substitution of $q=1-R^2/(2a_u^2)$ gives Eq.~\eqref{eq:bdiff} with
\[
 \begin{aligned}
 \rho_{B,\Delta}(a_u,R)
 &=\frac1{a_u^2}\left[\frac1{12}+\frac{j_0(R)-J_1(R)}8\right]\\
 &\quad-\frac{J_1(a_u)}{2{a_u}}\im(c_{a_u}\e^{\ii a_u}).
 \end{aligned}
\]
By $j_0(R)-J_1(R)=\tfrac12\int_0^1(1+x^2)\cos(Rx)\dd x$ the bracket lies between $0$ and $1/6$. Also $a_u^3|J_1(a_u)|=|\sin a_u-a_u\cos a_u|\le\sqrt{1+a_u^2}$ and $|c_{a_u}|=\sqrt{1+a_u^{-2}}$, so $|\rho_{B,\Delta}|\le\eta_B(a_u)$.

At $\nn=-\uu$, Eq.~\eqref{eq:bone} gives $s[1-d\mathscr F(a_ud)]/2$ for the second tangential response minus the first. A vanishing difference would require $\cos(a_ud)=1$ from the imaginary part, implying $\mathscr F(a_ud)=0$, a contradiction. By continuity the squared difference is positive on a set of positive measure, hence $X_{\mathrm t}^B>0$. For sufficiently large $a_u$, $X_{\mathrm t}^B\ge1/12-\eta_B(a_u)\ge1/24$. Set $x_0=1/12+\mathscr B(R)$. By the reverse triangle inequality the leading terms on the two sides of Eq.~\eqref{eq:berr} differ by at most $|1/X_{\mathrm t}^B-1/x_0|/12\le24\eta_B(a_u)$, independently of angle.

\paragraph{Direct truncation bound for the scaled difference}
For $a_u=a_v\ge10$ and $0\le R\le2$ set $\xi=R^2/2$ and substitute $\Tg^B=\sum_{n\ge0}c_n\xi^n$ into Eq.~\eqref{eq:diffdef}. Since $c_0=Y_0$ and $d=\xi/a_u^2$, the degree-13 Taylor polynomial of $X_{\mathrm t}^B$ is $X_{\mathrm t}^{B,[13]}=-a_u^2\sum_{n=1}^{14}c_n\xi^{n-1}$. From the preceding expression,
\[
 X_{\mathrm t}^B=Y_0-\frac1{12a_u^2}+\mathscr B(R)
 +\frac1{16a_u^2}\int_0^1(1+x^2)\cos(Rx)\,\dd x .
\]
Expand the cosines in $\mathscr B$ and in the last term through degrees 28 and 26, respectively. Since odd coefficients vanish, the absolute remainders are bounded by $(Rx)^{30}/30!$ and $(Rx)^{28}/28!$, respectively. Integration gives
\begin{equation}
 \begin{aligned}
 |X_{\mathrm t}^B-X_{\mathrm t}^{B,[13]}|
 &\le R^{28}\!\left[\frac{1}{66\cdot30!}
 +\frac{1/29+1/31}{16a_u^2\cdot28!}\right]\\
 &<5.21\times10^{-26}.
 \end{aligned}
 \label{eq:BdiffTail}
\end{equation}
At $R=0$ use the continuous value. This bound covers truncation error only and excludes roundoff.
\section{Sky quadrature and piecewise evaluation}\label{app:sky}
\subsection{Truncation error and quadrature order}
As an independent check of the closed forms, we evaluate Eq.~\eqref{eq:orf} by $n$-point Gauss--Legendre quadrature in the polar cosine and an equally spaced $2n$-point average in azimuth, with normalized weights.
\begin{proposition}[Sufficient quadrature order]
Let $K_{\max}=\max(a_u,a_v,R)>0$, $m=2n-6>K_{\max}$, and
$C(x)=\max(x/2,3/2+x/4)$. In exact arithmetic, for any $h>0$,
\begin{equation}
 \begin{aligned}\max_{A,oo'}|\Gamma^A_{oo',n}-\Gamma^A_{oo'}|&\\[-2pt]
 {} \le 8 C(a_u)C(a_v)\frac{\exp(K_{\max}\sinh h-mh)}{1-\e^{-h}} .&\end{aligned}
 \label{eq:skybound}
\end{equation}
\end{proposition}
\begin{proof}
From Eqs.~\eqref{eq:path} and \eqref{eq:one},
\begin{equation}
 \frac{1-\mathscr F_{a_u}}{U}
 =\ii a_u\int_0^1 (1-t)\e^{-\ii a_utU}\dd t .
\end{equation}
The directional phase of a two-path product is $\nn\cdot\bm k$, where $\bm k=a_vt'\vv-a_ut\uu$ and $t,t'\in[0,1]$. The norm is convex and takes values $0,a_u,a_v,R$ at the four vertices of the square. Thus $|\bm k|\le K_{\max}$. The integrals of the absolute coefficients, including constant terms, are at most $a_u/2$ for the redshift and $1+1/2+a_u/4$ for the deflection. For arbitrary unit vectors $\bm x,\bm y$, orthonormality of $e^p/\sqrt2$ gives
\[
 \sum_p|e^p(\bm x,\bm y)|^2\le2.
\]
By Cauchy--Schwarz and $2w_A\le1$ the polarization contraction has modulus at most 2. The expressions in Eq.~\eqref{eq:weights} and their sight-line derivatives have degree at most four in $\nn$. Two factors of $\zeta_{\bm l}$ increase the degree by at most two.

Set $\cos\psi=\nn\cdot\bm k/|\bm k|$. Expand $\e^{\ii |\bm k|\cos\psi}$ in a cosine series, shifting the contour by $\psi\mapsto\psi-\ii h$ for positive Fourier frequencies. For $j\ge1$ the cosine coefficient has modulus at most $2\exp(K_{\max}\sinh h-jh)$. Retain $j<m$. Each term is a polynomial in $\cos\psi$, and for $\bm k=0$ only the constant remains. Including directional factors gives total degree at most $2n-1$. The azimuthal sum is exact for all such harmonics. The remaining polynomial in the polar cosine is integrated exactly by Gauss--Legendre quadrature. Both the normalized integral and the quadrature rule have norm one. Summing the discarded tail gives Eq.~\eqref{eq:skybound}.
\end{proof}

The choice $h=\operatorname{arcosh}(m/K_{\max})$ minimizes the exponent. Denote the smallest admissible order for which the right-hand side of Eq.~\eqref{eq:skybound} falls below a given positive tolerance by $n_G$. For fixed tolerance, as $K_{\max}\to\infty$ we have $2n_G^2\sim K_{\max}^2/2$.
\begin{proof}
By construction $2n_G-6>K_{\max}$. For any $\eta>0$, take $n=\lceil[(1+\eta)K_{\max}+6]/2\rceil$ and $h_0=\operatorname{arcosh}(1+\eta)$. Since $h_0\cosh h_0-\sinh h_0>0$, the right-hand side of Eq.~\eqref{eq:skybound} decays exponentially. Choosing $h=\operatorname{arcosh}(m/K_{\max})$ only decreases the exponent and increases the denominator, so eventually $n_G\le n$. Let $\eta\downarrow0$ to conclude.
\end{proof}
When $R\le\max(a_u,a_v)$, the truncation bound at fixed distances is independent of the angle. Roundoff near alignment requires separate control.

\subsection{Single-path expansion for short paths}
Take the wave direction as polar axis. Evaluate Eq.~\eqref{eq:one} for $e^++\ii e^\times,e^X+\ii e^Y,e^B,e^L$, of azimuthal orders $m=2,1,0,0$, respectively. With measure $\dd\Omega/(4\pi)$, project redshift onto orthonormal $Y_{\ell m}$ and deflection onto $\nabla_S Y_{\ell m}/\sqrt{\lambda_\ell}$ and $\uu\times\nabla_S Y_{\ell m}/\sqrt{\lambda_\ell}$, where $\lambda_\ell=\ell(\ell+1)$. Call the coefficients $z_\ell,e_\ell,\ii o_\ell$, with $e_0=o_0=0$. 
Write $P=P_\ell(q)$ and $P'=\dd P/\dd q$. For $\ell\ge1$ let $W_\ell=P'/\lambda_\ell$ and $G_\ell=-sP'/\sqrt{\lambda_\ell}$, and set $W_0=G_0=0$ and $H_\ell=P-qW_\ell$. Denote ordered products by $[ze]_\ell=z_{\ell,u}e_{\ell,v}^*$ and similarly for the other products specified by sector $A$. Then
\begin{equation}
 \begin{pmatrix}\Zg^A\\ \Zt^A\\ \Tg^A\\ \Yg^A\end{pmatrix}
 =2w_A\!\sum_{\ell\ge m}
 \begin{pmatrix}
 P[zz]_\ell\\
 G_\ell[ze]_\ell\\
 H_\ell[ee]_\ell+W_\ell[oo]_\ell\\
 W_\ell[ee]_\ell+H_\ell[oo]_\ell
 \end{pmatrix}.
 \label{eq:band}
\end{equation}
Averaging both helicities for $T,V$ cancels the cross terms between gradient and rotated gradient. Scalars have $o_\ell=0$. The rotational average gives $P$ by the addition theorem. Differentiating at the second endpoint gives $-sP'$. The two in-plane and two normal derivatives give $qP'-SP''=\lambda_\ell P-qP'$ and $P'$, respectively. Rotating both tangents by a right angle interchanges these factors, proving Eq.~\eqref{eq:band}.

Choose the smallest $A_0=1.2,12,36$ covering $a_{\max}$. Use $\ell_{\max}=25,44,81$, respectively, and $\ell_{\max}+2$ Gauss nodes in the polar cosine. For the first range expand the phase exponential in Eq.~\eqref{eq:path} through degree 22 and tabulate polynomial coefficients in path length. For the other ranges interpolate $z_\ell/a,e_\ell,o_\ell$ at 48 and 85 first-kind Chebyshev zeros mapped to $[0,A_0]$, respectively, with $a$ the individual path length. Restore the factor $a$ for redshift.

\subsection{Expansion near alignment and truncation bound}\label{app:near_eval}
In the near-alignment branch of Sec.~\ref{sec:cost}, set $p_{uv}=a_u a_v$, $q=1-\xi/p_{uv}$, and $R^2=\delta^2+2\xi$. Starting from Eq.~\eqref{eq:axdef}, use $\p_q=-p_{uv}\p_\xi$ in Eqs.~\eqref{eq:qder} and \eqref{eq:dder}, clear denominators, and equate coefficients. Cancel the constant numerator before dividing by $S=\kappa\xi/p_{uv}$. Division by $S$ and differentiation each cost one order and are performed separately. Since $S\p_q$ in Eq.~\eqref{eq:projrule} preserves order, degree 15 suffices for the common functions.

Perform conjugation on the real axis first. Equation~\eqref{eq:path} gives analytic responses uniformly bounded on compact sets of complex angles. The mixed kernel is odd, so after division by $s$ all columns are even $2\pi$-periodic entire functions. Even expansions about $\gamma=k\pi$ remove the inverse cosine branches, yielding entire functions of $\xi$. Set $b=a_{\min},\,c_*=a_{\max}$, with $10\le b\le c_*\le12000$. On $|\xi|=100$ write $t=100/p_{uv}$ and $\cosh h=1+t$. Then $|1-\cos\gamma|=\cosh(\im\gamma)-\cos(\re\gamma)$ gives $|\im\gamma|\le h$, and $|s|\ge s_0=\sqrt{t(2-t)}$.

Fix the longer path and continue the shorter one. The directional variable $U$ on the longer path is uniform on $[0,2]$. Bounds on the sums of absolute coefficients for redshift and deflection are $\min(c_*/2,1/U)$ and $3/2+\sqrt{(2-U)/U}$. Their means $(1+\ln c_*)/2$ and $3/2+\pi/2$ are below 6. The shorter sight line and its tangents have Hermitian norm at most $\sqrt{\cosh(2h)}$ and projections on real unit vectors of modulus at most $\cosh h$. Polarization orthogonality and Eq.~\eqref{eq:one} bound each original kernel on the circle by
\[
 M=12C(b)\cosh(2h)\cosh h\,\exp(b\sinh h).
\]
Since $b^2\sinh^2h=100(b/c_*)(2+t)$, the Cauchy coefficient bound gives a degree-14 truncation error at most $M(0.02)^{15}/0.98<1.13\times10^{-12}$ for the original kernels on $0\le\xi\le2$, restoring $s\le s_0$ in the mixed column. For the reduced mixed column replace $M$ by $M/s_0$. If $p_{uv}\le10^4$, then $b\le100$ and $1/s_0\le10$. Otherwise $t\le0.01$ and $1/s_0\le1200/\sqrt{1.99}$. Both bounds are below $3.10\times10^{-12}$. They cover truncation alone.
\endgroup
\begingroup
\raggedright

\endgroup
\end{document}